\documentclass[aps,prev,onecolumn,preprintnumbers,floatfix,nofootinbib]{revtex4-1}
\pdfoutput=1
\usepackage{geometry,amsmath,amsfonts}
\usepackage{slashed}
\usepackage{epsfig}
\usepackage{latexsym}
\usepackage{graphicx}
\usepackage[justification=RaggedRight]{caption}
\usepackage{amssymb}
\usepackage{subfig}
\usepackage{color}
\usepackage{multirow}
\usepackage{color}
\usepackage{rotating}
\usepackage{ifthen}
\usepackage{epsfig}

\newcommand{\Tr}{\mathrm Tr}

\begin{document}

\title{SuperWIMP Baryogenesis in the MSSM}
\author{Giorgio Arcadi$^{a,b}$}
\email{giorgio.arcadi@unime.it}
\author{Laura Covi$^{c}$}
\email{covi@theorie.physik.uni-goettingen.de}
\author{Sarif Khan $^{d}$}
\email{skhan.phys@aliah.ac.in}

\vspace{0.1cm}
 \affiliation{
${}^a$ 
 Dipartimento di Scienze Matematiche e Informatiche, Scienze Fisiche e Scienze della Terra, Universita degli Studi di Messina, Viale Ferdinando Stagno d'Alcontres 31, I-98166 Messina, Italy
}

\vspace{0.1cm}
 \affiliation{
${}^b$ 
INFN Sezione di Catania, Via Santa Sofia 64, I-95123 Catania, Italy
}

\vspace{0.1cm}
 \affiliation{
${}^c$ 
 Institute for Theoretical Physics, Georg-August University Gottingen, Friedrich-Hund-Platz 1,
 Gottingen, D-37077 Germany
}

\vspace{0.1cm}
\affiliation{${}^d$ Department of Physics, Aliah University,
	Kolkata 700160, India}

\begin{abstract} 
Apart for many other advantages, supersymmetry also allows the inclusion of Baryon number violating couplings at renormalisable level that can be exploited to generate the baryon asymmetry of the Universe from the out-of-equilibrium decay of a superpartner,
e.g. the Bino neutralino.
In this paper we extend the computation of the CP violation
in the Bino decay into quarks to include intermediate up-type squarks and to account for the full flavour mixing in the squark sector. We provide analytical formulas for the CP violating
rates in the Boltzmann equation and explore the dependence on
the three different sources of CP phases: the gaugino
mass parameters, the squark mixing matrices and the RPV couplings.
Our full numerical study for optimal combination of phases, including the effects of wash-out diagrams, show that the 
correct BAU can be obtained and confirms that the squarks must
be sufficiently heavy. This goes in the direction of a mini-split SUSY preferred from flavour observables as well. 
We identify the parameter space compatible with the BAU and 
find that in these regions also gravitino DM can
be produced in the correct amount from the same source as the BAU.
We discuss possible signatures in future experiments.

\end{abstract}

\maketitle

\section{Introduction}

The most fascinating puzzles in cosmology are the origins of the three main components in the energy budget of the Universe, 
visible (baryonic) matter, Dark Matter and Dark Energy. In this regard, a very appealing perspective is represented by a common 
dynamical origin of the dark and visible matter components of the Universe, which could also help to understand why their density
is only a factor 5 apart. 

A popular proposal to achieve this result are the so-called asymmetric dark matter models (see e.g. \cite{Zurek:2013wia} for a review). 
In the simplest incarnation of this setup the same mechanism for the dynamical generation of baryon-antibaryon asymmetry relying on 
the so called Sakharov conditions, namely violation of Baryon number, violation of CP and departure from thermal equilibrium, 
is also responsible of the generation of dark particle-antiparticle asymmetry leading the observed DM relic density. 
A similarly interesting and somehow orthogonal approach consists, instead, in relating the DM and baryon abundances to the 
freeze-out paradigm, namely one of the most popular scenarios for the DM relic density, see e.g. \cite{Cui:2012jh} for early proposals. 
Following the latter philosophy, we have proposed and studied in \cite{Arcadi:2013jza,Arcadi:2015ffa} a scenario for the contemporary 
production of the DM and of the baryon asymmetry from the out-of-equilibrium decay of a metastable weakly interacting particle and 
applied it to the MSSM with gravitino LSP and DM. This scenario has the advantage that the baryon and the DM abundances are 
determined, if a standard cosmological history is assumed for the Universe, only by particle physics parameters, thus resulting very 
predictive. Indeed requiring successful baryogenesis fixes a very particular mass spectrum for the supersymmetric particles
with a small hierarchy between gauginos and squarks masses and avoiding low energy supersymmetry.
In this work we provide a reappraisal of this scenario introducing the following improvements with respect to the existing literature:
\begin{itemize}
    \item We compute new contributions to the CP asymmetry in the decay and consider the influence on the generation of the 
    baryon asymmetry, of both right-handed up type and down type squarks including the effect of full flavor mixing;
    \item We investigate if CP violation might emerge not only from the gaugino sector, as done in \cite{Arcadi:2013jza,Arcadi:2015ffa}, 
               but also from the squark sector and the R-parity violating couplings;
    \item We consider optimised parameters in the mixing matrices to determine the lowest still viable masses for the
             gauginos able to give the correct baryon density;
    \item We perform a more systematic exploration of the parameter space compatible with the correct DM relic density,
              including also the effects of thermal production of the gravitino.
\end{itemize}

The paper is organized as follows: we shortly review the model in section II, present analytical approximate formulas for the baryon 
and DM densities in section III, and then show the full numerical results for the baryon asymmetry and the DM densities in
the sections IV and V respectively. Section VI gives a few prospects for detection and finally we conclude in section VII.


\section{The model}

The Supersymmetric model has been already described in detail in \cite{Arcadi:2015ffa}. Hence we recall here just its main features. 
We consider an R-parity violating supersymmetric MSSM, ensuring the presence of only B-violating interactions, with the gravitino as 
lightest superparticle and DM candidate. As already pointed in the pioneering work \cite{Claudson:1983js}, a non zero baryon asymmetry 
requires a metastable superparticle decaying out-of-equilibrium and, at least one lighter superpartner, ensuring the presence of B-conserving 
decays allowing in turn to comply with Weinberg's theorem \cite{Rompineve:2013grm}. We choose both particles to be gauginos focussing 
on the case in which the mother particle is a Bino and the lighter state to be a gluino. 
Other combinations are possible, see e.g. \cite{Cui:2013bta,Rompineve:2013grm,Pierce:2019ozl}. Despite Supersymmetric models provide rather straightforward realizations of the baryogenesis mechanism under scrutiny, non-supersymmetric scenarios can nevertheless represent viable alternatives, see e.g.\cite{Cui:2012jh,Baldes:2014rda,Cui:2020dly,Chu:2021qwk}

Notice that we use here on purpose the term Bino rather than neutralino; indeed, as will be evident in the following, the generation of the 
baryon asymmetry occurs preferably before the EW phase transition, hence with no mixing between EW gauginos and higgsinos. 

We are assuming that the only source of B-number violation is the R-parity violating operator:
\begin{equation}
    W_{\rm RPV}=\frac{1}{2}\lambda_{ijk}\bar{D}_i \bar{D}_j \bar{U}_k+\mbox{h.c.}
\end{equation}
with $U,D$ being the superfields containing the right-handed up-type and d-type quark/squarks.  
Here the R-parity violating coupling $ \lambda_{ijk} $ is antisymmetric in the $ ij $ indices and can be complex.
The presence of pure B-violation without any lepton number violation allows to evade bounds from proton decay as well as 
from flavour violating processes, assuming the gravitino to be heavier than the proton (for a review see e.g. \cite{Barbier:2004ez}). 

As most of the supersymmetric particles need to be much heavier than the two light gauginos, as already found in \cite{Arcadi:2015ffa},
we will integrate out all those heavy states and work with the effective lagrangian with only the gauginos $ \tilde B, \tilde G $ as given in \cite{Baltz:1997gd}:
\begin{align}
\label{eq:asymmetry_lagrangian}
& \mathcal{L}=-2 \epsilon^{a b c}\left\{\lambda_{lij}\left[\overline{\tilde{B}}\left(G^{RL}_{u_{l,k}}P_L+G^{RR}_{u_{l,k}}P_R\right)u_{ka}\overline{d}_{ib}^c P_R d_{jc}+h.c.\right] \right. \nonumber \\
&\left. + \lambda_{klj}\left[  \overline{\tilde{B}}\left(G^{RL}_{d_{l,i}}P_L+G^{RR}_{d_{l,i}}P_R\right)d_{ia}\overline{u}_{kb}^c P_R d_{jc}+h.c.\right] \right. \nonumber\\
& \left. + \lambda_{kil}\left[ \overline{\tilde{B}}\left(G^{RL}_{d_{l,j}}P_L+G^{RR}_{d_{l,j}}P_R\right)d_{ja}\overline{u}_{kb}^c P_R d_{ic}+h.c. \right] \right \}\nonumber\\
& -2 \epsilon^{abc}\left\{\lambda_{lij}\left[\overline{\tilde{G}}\left(G^{'\,RL}_{u_{l,k}}P_L+G^{'\,RR}_{u_{l,k}}P_R\right)u_{ka}\overline{d}_{ib}^c P_R d_{jc}+h.c.\right] \right. \nonumber \\
&\left. + \lambda_{klj}\left[  \overline{\tilde{G}}\left(G^{'\,RL}_{d_{l,i}}P_L+G^{'\,RR}_{d_{l,i}}P_R\right)d_{ia}\overline{u}_{kb}^c P_R d_{jc}+h.c.\right] \right. \nonumber\\
& \left. + \lambda_{kil}\left[ \overline{\tilde{G}}\left(G^{'\,RL}_{d_{l,j}}P_L+G^{'\,RR}_{d_{l,j}}P_R\right)d_{ja}\overline{u}_{kb}^c P_R d_{ic}+h.c. \right] \right \}\nonumber\\
& -\frac{1}{m_{\tilde{q}_{\alpha}}^2}\overline{\tilde{B}}\left(g^{LL}_{\tilde{B}}{\mathcal{V}}^{U}_{L\alpha k}P_L+g^{RR}_{\tilde{B}}{\mathcal{V}}^{U}_{R\alpha k}P_R\right)u_{ka}\overline{u_{pa}}\left(g^{LL\,*}_{\tilde{G}}{\mathcal{V}}^{U\,*}_{L\alpha p}P_R+g^{RR\,*}_{\tilde{G}}{\mathcal{V}}^{U\,*}_{R\alpha p}P_L\right)\tilde{G}+h.c.\nonumber\\
&  -\frac{1}{m_{\tilde{q}_{\alpha}}^2}\overline{\tilde{B}}\left(g^{LL}_{\tilde{B}}{\mathcal{V}}^{D}_{L\alpha k}P_L+g^{RR}_{\tilde{B}}{\mathcal{V}}^{D}_{R\alpha k}P_R\right)d_{ia}\overline{d_{ja}}\left(g^{LL\,*}_{\tilde{G}}{\mathcal{V}}^{D\,*}_{L\alpha p}P_R+g^{RR\,*}_{\tilde{G}}{\mathcal{V}}^{D\,*}_{R\alpha p}P_L\right)\tilde{G}+h.c.\nonumber\\
& - \frac{1}{2}\frac{g_1}{\mu}\cos\beta \sin\beta\overline{\tilde{B}}\tilde{B}HH^{*}
\end{align}
where:
\begin{align}
& G^{RL}_{f_{l,i}}={\mathcal{V}}^{F\,*}_{R\,l \alpha}\frac{1}{m_{\tilde{q}_\alpha}^2}{\mathcal{V}}^{F}_{L\,\alpha i}g_{\tilde{B}}^{LL},\,\,\,\,\,\,G^{RR}_{f_{l,i}}={\mathcal{V}}^{F\,*}_{R\,l \alpha}\frac{1}{m_{\tilde{q}_\alpha}^2}{\mathcal{V}}^{F}_{R\,\alpha i}g_{\tilde{B}}^{RR} \nonumber \\
& G^{RL\,'}_{f_{l,i}}={\mathcal{V}}^{F\,*}_{R\,l \alpha}\frac{1}{m_{\tilde{q}_\alpha}^2}{\mathcal{V}}^{F}_{L\,\alpha i}g_{\tilde{G}}^{LL},\,\,\,\,\,\,G^{RR}_{f_{l,i}}={\mathcal{V}}^{F\,*}_{R\,l \alpha}\frac{1}{m_{\tilde{q}_\alpha}^2}{\mathcal{V}}^{F}_{R\,\alpha i}g_{\tilde{G}}^{RR}
\end{align}
where ${\mathcal{V}}^F_{R,L\,\alpha i}$ are $6 \times 3$ matrices defined by:
\begin{equation}
\tilde{q}_{\alpha}=\mathcal{V}^Q_{L \alpha i} \tilde{q}_{Li}+\mathcal{V}^Q_{R \alpha i} \tilde{q}_{Ri}
\end{equation}

where $\tilde{q}_{\alpha},\,\,\alpha=1,\cdots,6$ are the squark mass eigenstates while $\tilde{q}_{L,R\,i},\,\,i=1,\cdots,3$ are left-handed and right-handed squarks. The two L/R mixing matrices
together form the $6\times 6$ unitary matrix that diagonalises the squark
mass matrices for each type of squark. In general they contain
many CP-violating phases, apart for flavour and LR mixing.
In the limit of no mixing $\mathcal{V}^F_{R \alpha i} = \delta_{\alpha i},
\mathcal{V}^F_{L \alpha i} = 0 $, since the R-parity breaking coupling
selects the RH squarks only.
The quantities $g_{\tilde{B},\tilde{G}}^{LL(RR)}$ are instead defined as:
\begin{align}
& g^{\rm LL}_{\tilde{B}}=-\sqrt{2} g_1 \left(Q_{f}-T_3\right)e^{i \phi_{\tilde{B}}}\,\,\,\,g^{\rm RR}_{\tilde{B}}=-\sqrt{2} g_1Q_{f}e^{i \phi_{\tilde{B}}}\nonumber\\
& g^{\rm LL}_{\tilde{G}}=-\sqrt{2} g_3 e^{i \phi_{\tilde{G}}}\,\,\,\,g^{\rm RR}_{\tilde{G}}=-\sqrt{2} g_3 e^{i \phi_{\tilde{G}}}
\end{align}
where $\phi_{\tilde{B}}$ and $\phi_{\tilde{G}}$ are $CP$-violating phases originally contained in the gaugino mass parameters. 
Indeed, absorbing the phase contained into a complex Majorana mass parameter in the gaugino fields, the relative phase
difference between two different types of gauginos remains physical and a source of CP violation, similar to the Majorana phases
 in the neutrino mixing matrix.


\section{Analytic approximation for Baryon and DM densities}

\begin{figure}
\centering
\includegraphics[width=0.7\linewidth]{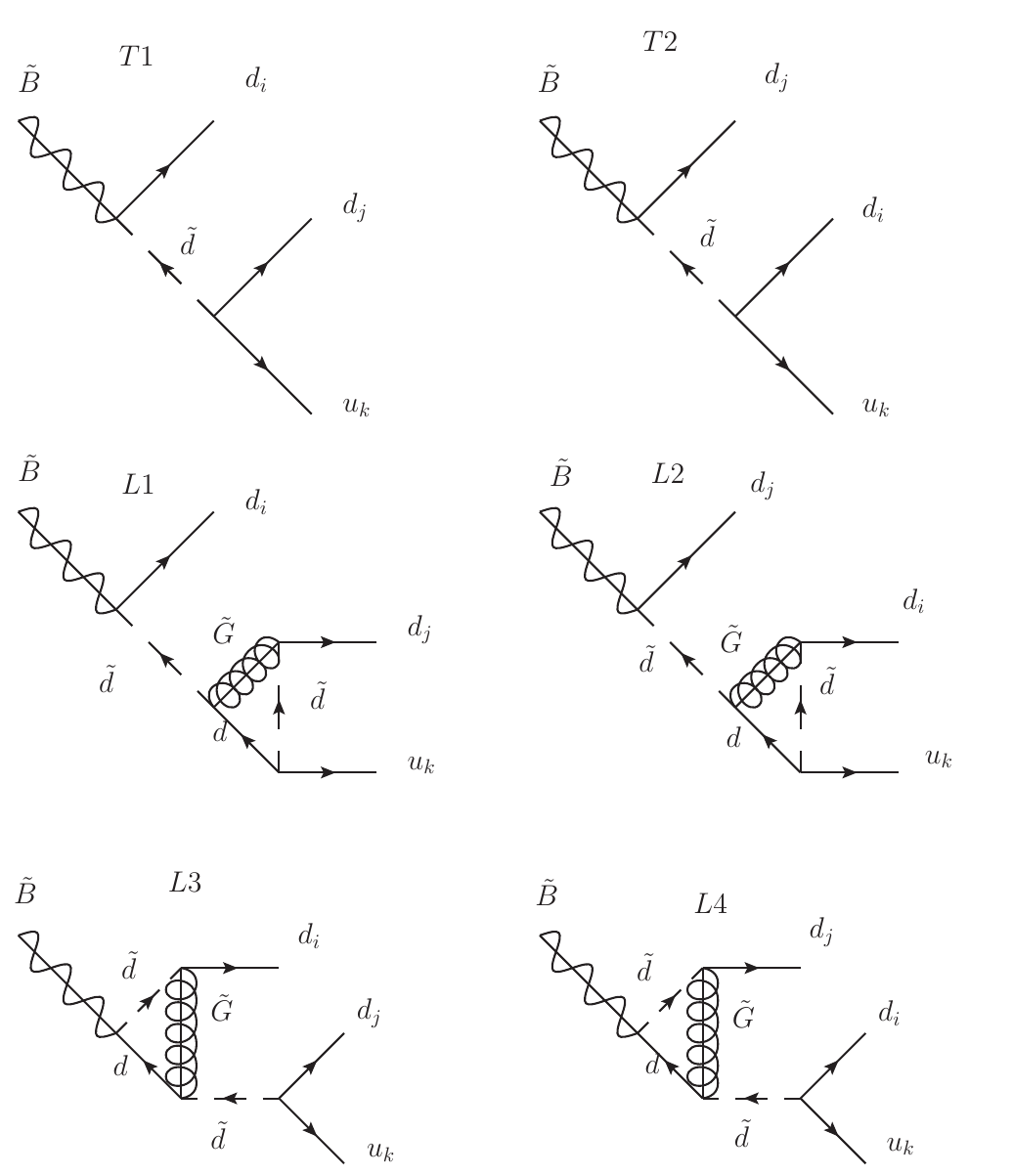}
\caption{Diagrams contributing to baryon asymmetry coming from an intermediate $\tilde{d}$.}      
\label{n-nbar_d}
\end{figure}

\begin{figure}
\centering
\includegraphics[width=0.7\linewidth]{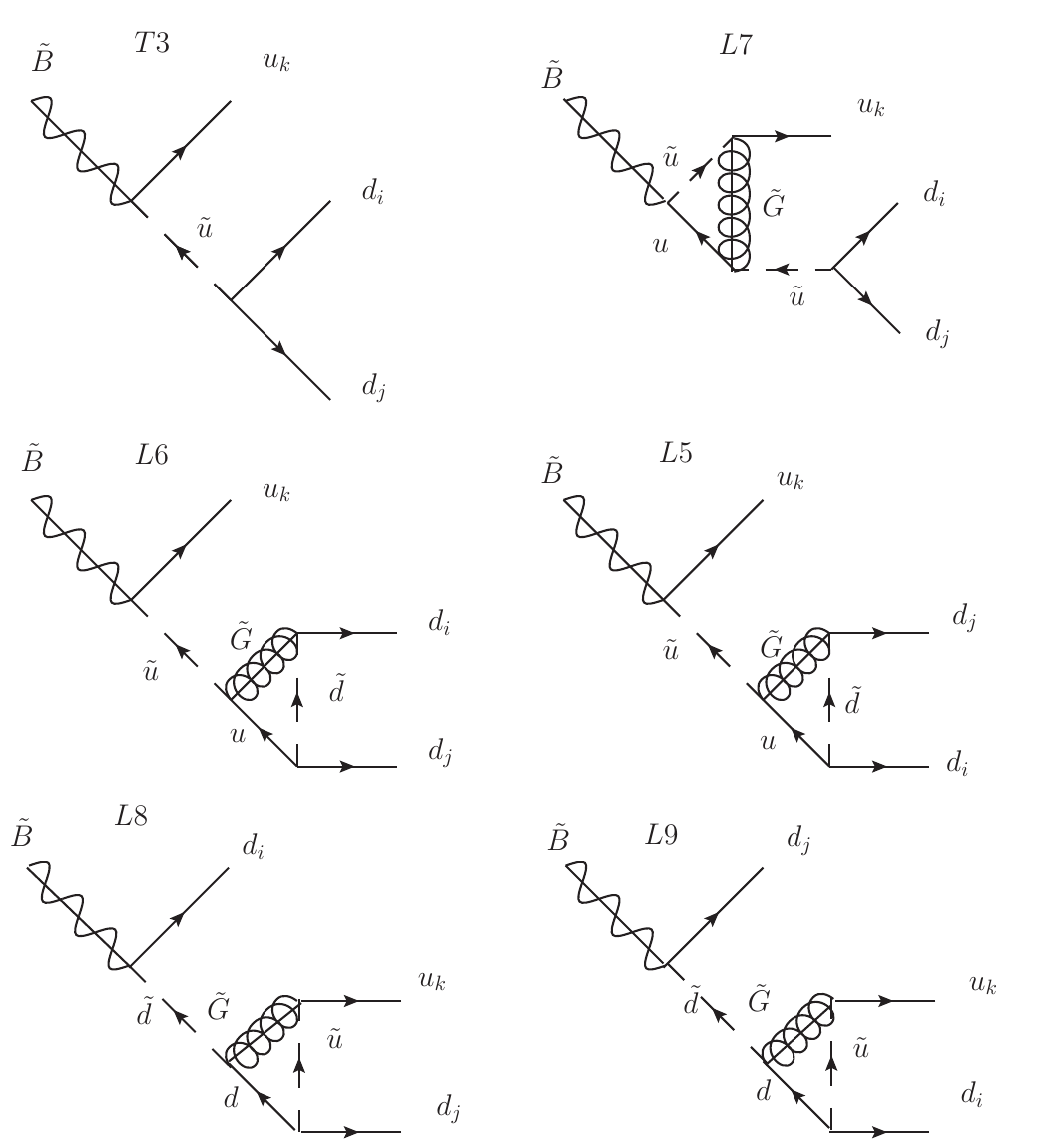}
\caption{Diagrams contributing to baryon asymmetry coming from an intermediate $\tilde{u}$ and the mixed diagrams with 
both intermediate $\tilde{d}$ and $\tilde{u}$.}      
\label{n-nbar_u}
\end{figure}

A proper assessment about the DM and baryon densities needs an extensive numerical treatment, which will be covered in the next section. 
There are nevertheless useful semi-analytical approximations which will be summarized in the following. 
Let's consider first the baryon abundance. It can be schematically written as:
\begin{equation}
    \Omega_{\Delta B}=\xi_{\Delta B}\frac{m_p}{M_{\tilde{B}}}\epsilon_{\rm CP}\Omega_{\tilde{B}}
    \label{eq:DeltaB} 
\end{equation}
$\epsilon_{\rm CP}$ is the CP asymmetry, mostly generated by CP-violating decays of the Bino and hence defined as: 
\begin{equation}
\epsilon_{\rm CP} \equiv \frac{\Gamma\left(\tilde B \rightarrow u_k d_i d_k\right)-\Gamma\left(\tilde B \rightarrow \overline{u}_k \overline{d}_i \overline{d}_k\right)}{\Gamma\left(\tilde B \rightarrow u_k d_i d_k\right)+\Gamma\left(\tilde B \rightarrow \overline{u}_k \overline{d}_i \overline{d}_k\right)}
\end{equation}
By writing this expression we implicitly assume a sum over the single CP asymmetries in the different channels, weighted by the corresponding branching ratios.
As is well known, a non-zero CP asymmetry requires the interference of tree and loop level contributions. Parametrizing the loop amplitude as $A_{\rm loop} F_{\rm loop}$ where $A$ is a numerical coefficient depending on the coupling and the effective CP-phase while $F$ is a suitable loop integral, we have that:
\begin{equation}
\Delta \Gamma \equiv \Gamma\left(\tilde{B}\rightarrow u_k d_i d_k\right)-\Gamma\left(\tilde{B}\rightarrow \overline{u}_k \overline{d}_i \overline{d}_k\right)= 4 Im(A^{*}_{\rm tree} A_{\rm loop})Im(F_{\rm loop})
\end{equation}
For each decay channel, the CP asymmetry is generated by the combination of several tree-level and loop-diagrams, as shown in figs.~\ref{n-nbar_d}-\ref{n-nbar_u}. 
Being particular involved, the full expression of $\Delta \Gamma$, including flavour violation effects for both up-type and down-type squarks, is reported in the appendix. Simpler expressions, valid in some limit cases, will be shown below. 

\noindent

\noindent
 In eq.~  \ref{eq:DeltaB},   $\xi_{\Delta B}=\xi_{\rm sw}\xi_{\rm w.o.}/d_s$ is the combination of three factors. $\xi_{\rm sw}$ represents the effect of sphaleron processes. It is equal to $28/79(1)$ in case the Bino decays before (after) the time of onset of the EW phase transition, corresponding to a temperature of the order of 140 GeV. $\xi_{\rm w.o.}\leq 1$ accounts for the wash-out effects. It can be determined only by numerically solving the system of Boltzmann's equations. Finally $d_s \geq 1$ is a dilution factor which accounts for the possibility that the Bino dominates the energy budget of the Universe and injects, with its decays, entropy in the primordial plasma. Again, a precise determination can be obtained only through a rigorous numerical treatment. Nevertheless a useful analytical approximation is provided by \cite{Baldes:2014rda}:
\begin{equation}
    d_S=\mbox{Max} \left[1,1.8 h_{\rm eff}^{1/4}\frac{Y_{\tilde{B}}(x_{f.o.}) M_{\tilde{B}}}{\sqrt{\Gamma_{\tilde{B}} M_{\rm pl}}}\right]
\end{equation}
Finally, $\Omega_{\tilde{B}}$ is the abundance of the Bino in the limit of infinite lifetime (we are implicitly assuming that the timescale of freeze-out of the Bino is much shorter with respect to its lifetime so that its freeze-out process in the Early Universe is not influenced by the decay). Even if our main results will rely on its fully numerical determination, their understanding is helped by considering two semi-analytic approximations valid in the opposite limiting regimes 
of relativistic and non-relativistic freeze-out of the mother particle. 
In the case of decoupling of the Bino from the primordial plasma in the non-relativistic regime we can write: 
\begin{align}
    & \Omega_{\tilde{B}}=\frac{M_{\tilde{B}}Y_{\tilde{B}}}{s(x_f)\rho_c}\nonumber\\
    & Y_{\tilde{B}}(x_f)={\left[\frac{M(x_i)}{Y_{\tilde{B}}(x_i)}+\frac{\langle \sigma v \rangle_p}{\langle \sigma v \rangle_l Y_{q,eq}}\left(M(x_i)-M(x_f)\right)\right]}^{-1}\nonumber\\
    & M(x)=\exp\left[\frac{a}{x}\langle \sigma v \rangle_l Y_{q,eq}\right]\nonumber\\
    & a=\sqrt{\frac{\pi}{45}}M_{\tilde{B}}M_{\rm pl}
\end{align}
where $\langle \sigma v \rangle_l$ and $\langle \sigma v \rangle_p$ represent, respectively, the total single and pair annihilation cross-sections of the Bino. $Y_{q,\rm eq}$ represents the (equilibrium) yield of the quarks, $\rho_c$ the critical energy density parameter, while, finally, $x_i$ and $x_f$ are suitable initial and final times. 
In the limit in which one can neglect single annihilations, namely $a \langle \sigma v \rangle_l/x \ll 1$ one recovers the conventional expression \cite{Gondolo:1990dk}:
\begin{equation}
    \Omega_{\tilde{B}}^{\tau \rightarrow \infty} \simeq \frac{3.9\times 10^8 x_{\rm f.o.}{\mbox{GeV}}^{-1}}{g_{*}^{1/2}M_{\rm Pl}\langle \sigma v (x_{\rm f.o.})\rangle_p}
\end{equation}

As already discussed in \cite{Arcadi:2015ffa}, in this regime, the dominant pair annihilation channel is the one into $H H^{*}$ whose thermally averaged cross-section is given by:

\begin{align}
    & \langle \sigma v \rangle (\tilde{B}\tilde{B}\rightarrow H H^*)=\frac{\pi \alpha_1^2}{32 \mu^2}A\left(\frac{M_{\tilde{B}}}{T}\right) \nonumber\\
    & A(x)=\frac{1}{x^4 K_2(x)^2}\int_{2x}^{\infty}dz z{(z^2-4x^2)}^{3/2}K_1(z)
\end{align}

leading to the following estimate for the Bino relic density, prior to the late time decay:
\begin{equation}
    \Omega^{\tau \rightarrow \infty}_{\tilde{B}_{\rm non-rel}}\approx 4.1 \times 10^9 {\left(\frac{\mu}{10^8\,\mbox{GeV}}\right)^2}\frac{x_{f.o.}}{A(x_{f.o.})}
\end{equation}
where $x_{f.o.}=M_{\Tilde{B}}/T_{\rm f.o.}$ with $T_{\rm f.o.}$ being the freeze-out temperature. Notice that the value of $x_{\rm f.o.}$ does not necessarily coincide with the typical value, namely $20-30$, for WIMP DM candidate but it is a free parameter. It has been shown in \cite{Arcadi:2015ffa} that viable values of the baryon asymmetry are typically achieved for $x_{f.o.}=3-5$.

In the opposite regime, i.e. decoupling of the Bino from the thermal bath in the relativistic regime, its relic density is simply approximated by:
\begin{equation}
    \Omega_{\tilde{B}}^{\tau \rightarrow \infty}\simeq 7\times 10^{10}\frac{g_{\tilde{B}}}{g_{*}(x_{\rm f.o.})}\left(\frac{M_{\tilde{B}}}{1\,\mbox{TeV}}\right)\; .
\end{equation}
This corresponds also to the maximal possible density of the Bino before decay and limits the lower value of the CP violation required for
sufficient baryogenesis.

\noindent
Let's move to the gravitino as DM candidate. We can identify three main production channels and in case one of them dominates over the other two, 
we can obtain simple analytical estimates for the DM abundance.
The first channel is represented by thermal scattering processes in the plasma especially involving the gauginos, 
The corresponding contribution to the DM relic density can be written as:
\begin{equation}
\label{eq:thermal_relic}
    \Omega_{3/2}^{\rm th}h^2=\frac{1}{d_S}\left(\frac{M_{\tilde{\Psi}_{3/2}}}{100\,\mbox{GeV}}\right)\left(\frac{T_R}{10^{10}\,\mbox{GeV}}\right)\sum_{r=1,3}\omega_r g_r^2 \left(1+\frac{M_r^2}{3 M_{\tilde{{\Psi}}_{3/2}}^2}\right)\log \left(\frac{k_r}{g_r}\right) 
\end{equation}
where $T_R$ is the reheating temperature at the end of the inflationary epoch. The coefficients $\omega_r,k_r$ depend on the rate of the processes responsible for the generation of the gravitino relic density. For our analysis we have adopted the sets $(0.006,0.017,0.056)$ and $(2.193,2.212,2.078)$ for $\omega_r$ and $k_r$ respectively. Notice that these values differ from the one customarily quoted, see e.g. \cite{Pradler:2006qh}. This is due to the fact that conventional computations assume that the squarks are present in the primordial plasma and, moreover, their masses are dominated by the thermal contributions. In our case instead, the latter are heavier than the reheating temperature and contribute to the rates of gravitino production to a negligible extent. Notice that all the parameters, namely masses and couplings, in equation \ref{eq:thermal_relic}, are computed at the energy scale corresponding to the reheating temperature. We have also included the dilution factor $d_S$ since an eventual entropy release from the Bino decay would reduce the DM abundance as well.
Notice that eq. \ref{eq:thermal_relic} takes into account production processes involving Supersymmetric particles. The possibility of thermal production of gravitino from only SM states has been pointed out, see e.g. \cite{Ellis:2015jpg,Benakli:2017whb}. An analytical estimate of the contribution to the relic density reads:
\begin{equation}
    \Omega_{3/2}^{th,SM}h^2 \simeq 0.11 \frac{1}{d_S} {\left(\frac{100\,\mbox{GeV}}{M_{\tilde{\Psi}_{3/2}}}\right)}^3 {\left(\frac{T_R}{5.4 \times 10^7\,\mbox{GeV}}\right)}^7
\end{equation}
showing a very strong dependence on the reheating temperature.

The second production channel is dubbed freeze-in and corresponds to the DM production from decays of the superpartners while the latter are 
still in thermal equilibrium. As already discussed in \cite{Arcadi:2015ffa}, all the particles of the MSSM can produce gravitinos via freeze-in with the dominant contribution typically from the heaviest decaying particles as the gravitino couplings are proportional to the SUSY breaking masses. The possible overproduction of gravitinos from decay of very heavy squarks in nevertheless prevented by the assumption, already pointed out, that their masses are sensitively above the reheating temperature so that heavy squarks were actually not present in the primordial plasma. Notice that this hypothesis further justifies
the adoption of an effective lagrangian to describe the interactions relevant for baryogenesis. The freeze-in contribution to the gravitino relic density 
is then limited just to the three gauginos and can, consequently, be written as:
\begin{equation}
    \Omega_{3/2}^{\rm FI}h^2 \approx 0.7 \times 10^{-3}\frac{1}{d_S} \left(\frac{1\,\mbox{TeV}}{M_{\tilde{\Psi}_{3/2}}}\right){\left(\frac{M_{\tilde{B}}}{10\,\mbox{TeV}}\right)}^3 \left[1+3{\left(\frac{M_{\tilde{W}}}{M_{\tilde{B}}}\right)}^3+8{\left(\frac{M_{\tilde{G}}}{M_{\tilde{B}}}\right)}^3 \right]
    \label{freeze-in-contribution}
\end{equation}
where, again, the very late decay of the Bino can reduce, through the dilution factor $d_S$, the DM abundance. 
The last production channel, called SuperWIMP, is represented by the out-of-equilibrium decay of the Bino:
\begin{equation}
    \Omega_{3/2}^{\rm SW}=\frac{1}{d_S}\frac{M_{\tilde{\Psi}_{3/2}}}{M_{\tilde{B}}}\mbox{Br}(\tilde{B}\rightarrow \tilde{\psi}_{3/2}+X)\Omega_{\tilde{B}}^{\tau \rightarrow +\infty}
    \label{superWimp-contribution}
\end{equation}
This contribution to the relic density depends on the abundance $\Omega_{\tilde{B}}^{\tau \rightarrow +\infty}$ of the Bino after freeze-out and long before 
its decay time as well as on its decay branching fraction into gravitinos. The latter for our case can be approximately written as:
\begin{equation}
    \mbox{Br}(\tilde{B}\rightarrow \tilde{\psi}_{3/2}+X) \approx 5.7 \times 10^{-10}{\left(1+\frac{6 \lambda^2}{\pi \alpha_s}\right)}^{-1}{\left(\frac{M_{\tilde{\Psi}_{3/2}}}{1\,\mbox{GeV}}\right)}^{-2}{\left(\frac{m_0}{10^6\,\mbox{GeV}}\right)}^4
\end{equation}
Using the approximations for $\Omega_{\tilde{B}}^{\tau \rightarrow +\infty}$ shown above, we can write the SuperWIMP contribution to the DM as:
\begin{equation}
    \Omega_{3/2}^{\rm SW} \approx 2.34 \times 10^{-3}\frac{1}{d_S}{\left(\frac{\mu}{10^{3/2}m_0}\right)}^2 {\left(\frac{m_0}{10^6\,\mbox{GeV}}\right)}^6 {\left(\frac{M_{\tilde{B}}}{1\,\mbox{TeV}}\right)}^{-1}{\left(\frac{M_{\tilde{\Psi}_{3/2}}}{1\,\mbox{GeV}}\right)}^{-1}\frac{x_{f.o}}{A(x_{f.o})}{\left(1+\frac{6\lambda^2}{\pi \alpha_s}\right)}^{-1}
       \label{superWimp-contribution-NR}
\end{equation}
and
\begin{equation}
   \Omega_{3/2}^{\rm SW} \approx 4.45 \times 10^{-2}\frac{1}{d_S}\frac{g_{\tilde{B}}}{g_{*}(x_{f.o.})}{\left(\frac{M_{\tilde{\Psi}_{3/2}}}{1\,\mbox{GeV}}\right)}^{-1}{\left(1+\frac{6\lambda^2}{\pi \alpha_s}\right)}^{-1}{\left(\frac{m_0}{10^6 \,\mbox{GeV}}\right)}^4
      \label{superWimp-contribution-R}
\end{equation}
in the scenarios of non-relativistic and relativistic freeze-out respectively.
We see that in both cases the density is independent of the reheating temperature, inversely proportional to the gravitino mass and enhanced by the squark mass
to a high power. It will therefore be dominant for most of the parameter space.

\begin{figure}
    \centering
    \subfloat{\includegraphics[width=0.5\linewidth]{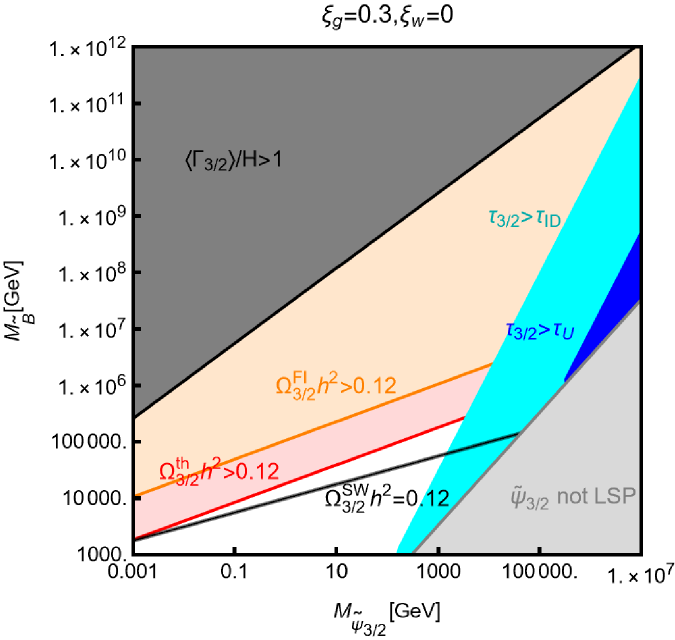}}
    \subfloat{\includegraphics[width=0.5\linewidth]{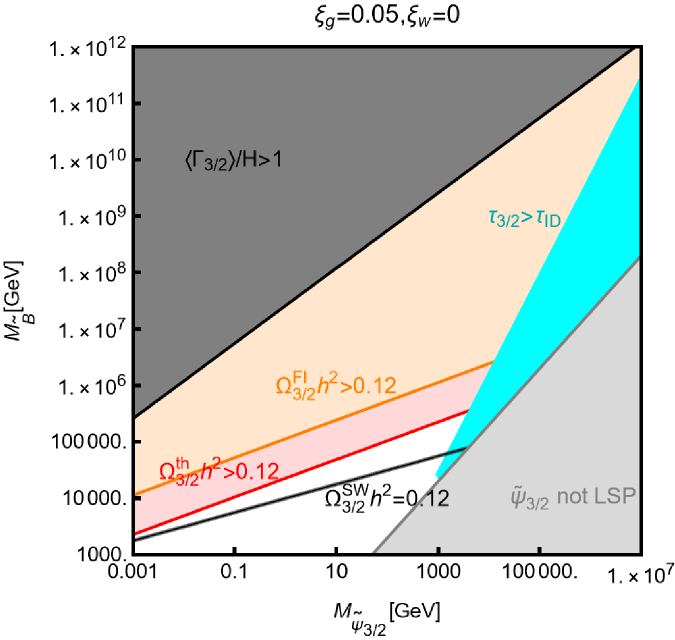}}\\
    \subfloat{\includegraphics[width=0.5\linewidth]{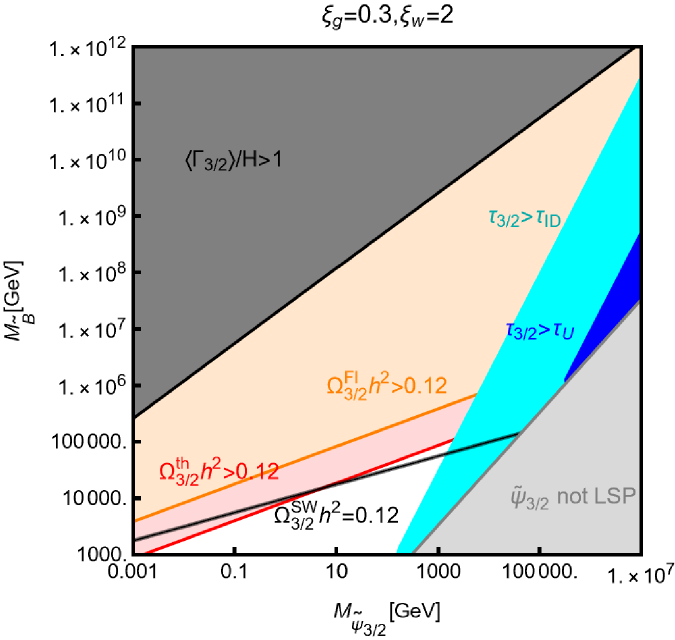}}
    \subfloat{\includegraphics[width=0.5\linewidth]{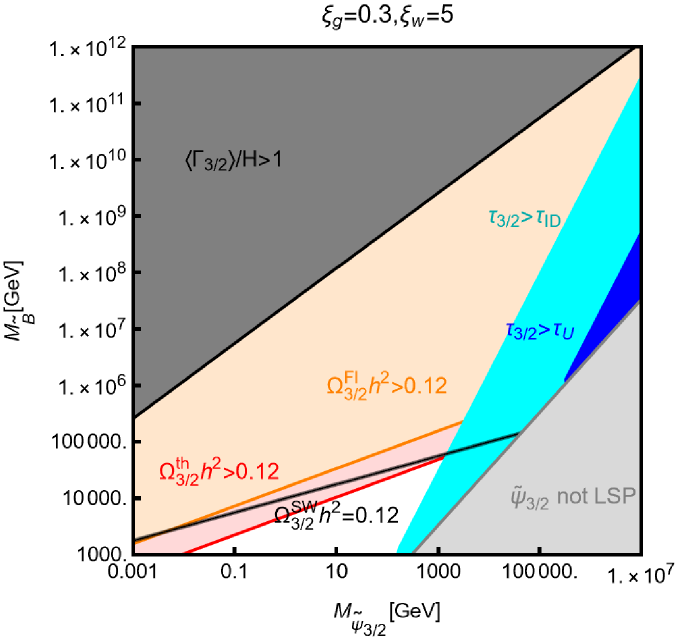}}
    \caption{\footnotesize{DM constraints in the $(M_{\tilde{\Psi}_{3/2}},M_{\tilde{B}})$} bidimensional plane for fixed values of $\xi_{\tilde{G}}=M_{\tilde{G}}/M_{\tilde{B}}$ and $\xi_{\tilde{W}}=M_{\tilde{W}}/M_{\tilde{B}}$, reported on top of each panel, and $m_0/M_{\tilde{B}}=1000$. In each panel, the regions in which the thermal and freeze-in contribution to the DM relic density exceed the thermally favored value are colored in red and orange, respectively. In the blue regions, the lifetime of the gravitino is shorter of the age of the Universe, while in the cyan regions the DM lifetime is below $10^{28}\,\mbox{s}$, namely the reference limit from ID. The dark gray region corresponds to the scenario in which gravitinos are in thermal equilibrium in the Early Universe, while in the light gray regions the gravitino is not the LSP. Finally, the black lines correspond to $\Omega_{3/2}^{\rm SW}h^2=0.12$ assuming that the Bino decoupled from the primordial plasma while still in the relativistic regime.}
    \label{fig:plot_DM_gen}
\end{figure}

A first overview of the parameter space allowed by DM is provided by 
fig.~\ref{fig:plot_DM_gen} where several constraints have been compared in 
the $(M_{\tilde{\Psi}_{3/2}},M_{\tilde{B}})$ bidimensional plane for some assignations of $\xi_{\tilde{G}}=M_{\tilde{G}}/M_{\tilde{B}}$ and 
$\xi_{\tilde{W}}=M_{\tilde{W}}/M_{\tilde{B}}$. First of all, the figure shows, in red and orange respectively, the regions in which the thermal, eq.~\ref{eq:thermal_relic}, and the freeze-in, eq.~\ref{freeze-in-contribution}, contributions exceed the experimentally favoured value of the DM relic density. Given the previously stated assumptions, the latter contributions do not depend on the mass of the squarks, hence they are loosely related to the baryon asymmetry. 
For reference we have also shown, as solid black line, the isocontour corresponding to the correct DM relic density, assuming the out-of-equilibrium decay 
of the Bino as unique contribution and that the latter decouples from the thermal bath in the relativistic regime. 
This setup, corresponds to the maximal amount of DM production and provides, again, a relic density independent on the value of $m_0$. 
As further constraint, fig.~\ref{fig:plot_DM_gen}, shows, in blue and cyan, respectively, the regions in which the DM lifetime is shorter than the age of the Universe $\tau_U \sim 10^{17}\,\mbox{s}$ and of a reference lifetime $\tau_{\rm ID}=10^{28}\,\mbox{s}$, corresponding to constraints from DM ID \cite{Arcadi:2015ffa}.
To draw the latter regions we had to set $m_0=1000 M_{\tilde{B}}$. However, a different assignation would correspond to a marginal variation in size of the blue/cyan regions as consequence of the much stronger dependence on $M_{\tilde{\Psi}_{3/2}}$ of the DM lifetime. Finally, the gray regions should be considered as not viable. In the light gray regions, indeed, the gravitino would not be the LSP while in the dark gray regions its interactions would maintain the DM in thermal equilibrium until 
the Bino decay, again leading to a substantial overabundance.
From the figure we notice that the window of viable DM is actually rather limited and, in particular, substantially shrinks in the case a heavy Wino (i.e. $\xi_{\tilde{W}}>1$) is present in the primordial plasma. Notice anyway that the results shown in fig.~\ref{fig:plot_DM_gen} are based on analytical approximations. More precise results based on a numerical treatment will be discussed later on in the text.


\section{Numerical results}

\subsection{Boltzmann's equations}

In order to properly account for the generation of the baryon and DM abundances one has to solve a system of coupled Boltzmann equations tracking the abundances of the gauginos, the gravitino, i.e. the DM candidate, as well as the asymmetry in $B-L$ (this allows to avoid accounting explicitly for the rate of sphaleron processes). Adopting the conventional yield variable: $Y=n/s$ the equations for the three gauginos take the form:

\begin{align}
\label{eq:system_Wino}
& \frac{dY_{\tilde{W}}}{dx}=-\frac{1}{H x} \Gamma_{\tilde{W},\Delta B \neq 0} \left(Y_{\tilde{W}}
-Y^{\rm eq}_{\tilde{W}}\right)-\frac{s}{H x}\langle \sigma v \rangle_{\tilde{W},\Delta B \neq 0} Y_q^{\rm eq} \left(Y_{\tilde{W}}-Y_{\tilde{W}}^{\rm eq}\right) \nonumber\\
& -\frac{s}{Hx}\langle \sigma v \rangle \left(\tilde{W}\tilde{G} \rightarrow \bar f f\right) \left(Y_{\tilde{W}}Y_{\tilde{G}}-Y_{\tilde{W}}^{\rm eq} Y_{\tilde{G}}^{\rm eq}\right)-\frac{s}{H x}\left(\langle \sigma v \rangle \left(\tilde{B}\tilde{W} \rightarrow \bar f f\right)
\right. \nonumber\\
& \left. +\langle \sigma v \rangle \left(\tilde{B}\tilde{W} \rightarrow H H^{*}\right)\right) \left(Y_{\tilde{B}}Y_{\tilde{W}}-Y_{\tilde{B}}^{\rm eq} Y_{\tilde{W}}^{\rm eq}\right) - 2 \frac{s}{H x}\langle \sigma v \rangle_{\tilde{W}\tilde{W}} \left(Y_{\tilde{W}}^2-Y_{\tilde{W}}^{\rm eq \, 2}\right) \nonumber\\ 
& -\frac{1}{H x} \Gamma_{\Delta B = 0} \left(Y_{\tilde{W}}-Y^{\rm eq}_{\tilde{W}}\frac{Y_{\tilde{G}}}{Y_{\tilde{G}}^{\rm eq}}\right)-\frac{s}{H x}\langle \sigma v \rangle \left(\tilde{W}f \rightarrow \tilde{G}f\right) Y_q^{\rm eq} \left(Y_{\tilde{W}}-Y_{\tilde{W}}^{\rm eq}\right) \nonumber\\
& -\frac{1}{H x} \Gamma_{\Delta B = 0} \left(Y_{\tilde{W}}-Y^{\rm eq}_{\tilde{W}}\frac{Y_{\tilde{B}}}{Y_{\tilde{B}}^{\rm eq}}\right)-\frac{s}{H x}\langle \sigma v \rangle \left(\tilde{W}f \rightarrow \tilde{B}f\right) Y_q^{\rm eq} \left(Y_{\tilde{W}}-Y_{\tilde{W}}^{\rm eq}\right) \nonumber\\
& -\frac{1}{H x} \left(\Gamma\left(\tilde{W}\rightarrow \tilde{B}\bar f f\right)+\Gamma\left(\tilde{W}\rightarrow \tilde{B}H H^{*}\right)\right)\left(Y_{\tilde{W}}-\frac{Y_{\tilde{W}}^{\rm eq}}{Y_{\tilde{B}}^{\rm eq}}Y_{\tilde{B}}\right)\nonumber\\
&-\frac{s}{H x}\left(\langle \sigma v \rangle \left(\tilde{W}f \rightarrow \tilde{B} f\right)Y_q^{\rm eq}+\langle \sigma v \rangle \left(\tilde{W}H \rightarrow \tilde{B} H\right)Y_h^{\rm eq}\right)\left(Y_{\tilde{W}}-\frac{Y_{\tilde{W}}^{\rm eq}}{Y_{\tilde{B}}^{\rm eq}}Y_{\tilde{B}}\right)\nonumber\\
& -\frac{1}{H x} \Gamma \left(\tilde{W} \rightarrow \tilde{\psi}_{3/2}+SM\right) Y_{\tilde{W}}
\end{align}
\begin{align}
\label{eq:system_Bino}
& \frac{dY_{\tilde{B}}}{dx}=-\frac{1}{H x} \Gamma_{\tilde{B},\Delta B \neq 0} \left(Y_{\tilde{B}}
-Y^{\rm eq}_{\tilde{B}}\right)-\frac{s}{H x}\langle \sigma v \rangle_{\tilde{B},\Delta B \neq 0} Y_q^{\rm eq} \left(Y_{\tilde{B}}-Y_{\tilde{B}}^{\rm eq}\right) \nonumber\\
& -\frac{s}{H x}\langle \sigma v \rangle \left(\tilde{B}\tilde{G} \rightarrow \bar f f\right) \left(Y_{\tilde{B}}Y_{\tilde{G}}-Y_{\tilde{B}}^{\rm eq} Y_{\tilde{G}}^{\rm eq}\right)-\frac{s}{H x}\left(\langle \sigma v \rangle \left(\tilde{B}\tilde{W} \rightarrow \bar f f\right) \right. \nonumber\\
& \left. +\langle \sigma v \rangle \left(\tilde{B}\tilde{W} \rightarrow H H^{*}\right)\right) \left(Y_{\tilde{B}}Y_{\tilde{W}}-Y_{\tilde{B}}^{\rm eq} Y_{\tilde{W}}^{\rm eq}\right)
- 2 \frac{s}{H x}\langle \sigma v \rangle_{\tilde{B}\tilde{B}} \left(Y_{\tilde{B}}^2-Y_{\tilde{B}}^{\rm eq \, 2}\right) \nonumber\\ 
& -\frac{1}{H x} \Gamma_{\Delta B = 0} \left(Y_{\tilde{B}}-Y^{\rm eq}_{\tilde{B}}\frac{Y_{\tilde{G}}}{Y_{\tilde{G}}^{\rm eq}}\right)-\frac{s}{H x}\langle \sigma v \rangle \left(\tilde{B}f \rightarrow \tilde{G}f\right) Y_q^{\rm eq} \left(Y_{\tilde{B}}-Y_{\tilde{B}}^{\rm eq}\right) \nonumber\\
& +\frac{1}{H x} \left(\Gamma\left(\tilde{W}\rightarrow \tilde{B}\bar f f\right)+\Gamma\left(\tilde{W}\rightarrow \tilde{B}H H^{*}\right)\right)\left(Y_{\tilde{W}}-\frac{Y_{\tilde{W}}^{\rm eq}}{Y_{\tilde{B}}^{\rm eq}}Y_{\tilde{B}}\right)\nonumber\\
&+\frac{s}{H x}\left(\langle \sigma v \rangle \left(\tilde{W}f \rightarrow \tilde{B} f\right)Y_q^{\rm eq}+\langle \sigma v \rangle \left(\tilde{W}H \rightarrow \tilde{B} H\right)Y_h^{\rm eq}\right)\left(Y_{\tilde{W}}-\frac{Y_{\tilde{W}}^{\rm eq}}{Y_{\tilde{B}}^{\rm eq}}Y_{\tilde{B}}\right)\nonumber\\
& -\frac{1}{H x} \Gamma \left(\tilde{B} \rightarrow \tilde{\psi}_{3/2}+SM\right) Y_{\tilde{B}}
\end{align}

\begin{align}
\label{eq:system_gluino}
& \frac{dY_{\tilde{G}}}{dx}=-\frac{1}{H x} \Gamma_{\tilde{G},\Delta B \neq 0} \left(Y_{\tilde{G}}-Y^{\rm eq}_{\tilde{G}}\right)-\frac{s}{H x}\langle \sigma v \rangle_{\tilde{G},\Delta B \neq 0} Y_q^{\rm eq} \left(Y_{\tilde{G}}-Y_{\tilde{G}}^{\rm eq}\right) \nonumber\\
& -\frac{s}{H x}\langle \sigma v \rangle \left(\tilde{B}\tilde{G} \rightarrow \bar f f\right) \left(Y_{\tilde{B}}Y_{\tilde{G}}-Y_{\tilde{B}}^{\rm eq} Y_{\tilde{G}}^{\rm eq}\right)- 2 \frac{s}{H x}\langle \sigma v \rangle_{\tilde{G}\tilde{G}} \left(Y_{\tilde{G}}^2-Y_{\tilde{G}}^{\rm eq \, 2}\right) \nonumber\\ 
& -\frac{s}{H x}\langle \sigma v \rangle \left(\tilde{W}\tilde{G} \rightarrow \bar f f\right) \left(Y_{\tilde{W}}Y_{\tilde{G}}-Y_{\tilde{W}}^{\rm eq} Y_{\tilde{G}}^{\rm eq}\right)\nonumber\\
& +\frac{1}{H x} \Gamma_{\Delta B = 0} \left(Y_{\tilde{B}}-Y^{\rm eq}_{\tilde{B}}\frac{Y_{\tilde{G}}}{Y_{\tilde{G}}^{\rm eq}}\right)+\frac{s}{H x}\langle \sigma v \rangle \left(\tilde{B}f \rightarrow \tilde{G}f\right) Y_q^{\rm eq} \left(Y_{\tilde{B}}-Y_{\tilde{B}}^{\rm eq}\right)\nonumber\\
& +\frac{1}{H x} \Gamma_{\Delta B = 0} \left(Y_{\tilde{W}}-Y^{\rm eq}_{\tilde{W}}\frac{Y_{\tilde{G}}}{Y_{\tilde{G}}^{\rm eq}}\right)+\frac{s}{H x}\langle \sigma v \rangle \left(\tilde{W}f \rightarrow \tilde{G}f\right) Y_q^{\rm eq} \left(Y_{\tilde{W}}-Y_{\tilde{W}}^{\rm eq}\right)\nonumber\\
& -\frac{1}{H x} \Gamma \left(\tilde{B} \rightarrow \tilde{\psi}_{3/2}+SM\right) Y_{\tilde{B}}
\end{align}

\noindent
In each equation the first row represents B-violating decay and single annihilation processes. The second and third lines represent the coannihilation and pair annihilation processes. The remaining lines, apart the last, represent transition processes, either decays or scatterings, between gauginos. 

\noindent
We have finally the equation for the baryon asymmetry. On general grounds we have to write two different equations corresponding to two different time/temperature steps. At temperatures above the EW phase transitions, sphaleron processes are active. To avoid considering their rate explicitly, we write, as customary, an equation for the asymmetry into $B-L$ which, for the scenario under consideration, takes the form:

\begin{align}
\label{eq:system_BL}
& \frac{dY_{\Delta B-L}}{dx}=\frac{1}{H x} \Delta \Gamma_{\tilde{B},\Delta B \neq 0} \left(Y_{\tilde{B}}-Y_{\tilde{B}}^{\rm eq}\right)+\frac{s}{H x} \langle \Delta \sigma v \rangle_{\tilde{B}} \left(Y_{\tilde{B}}-\frac{Y_{\tilde{B}}^{\rm eq}}{Y_{\tilde{G}}^{\rm eq}}Y_{\tilde{G}}\right) \nonumber\\
&- \frac{3}{H x} \left(\langle \Gamma\left(\tilde{B} \rightarrow udd+\bar u \bar d \bar d\right) \rangle Y_{\tilde{B}}^{\rm eq}+\langle \Gamma\left(\tilde{G} \rightarrow udd+\bar u \bar d \bar d\right) \rangle Y_{\tilde{G}}^{\rm eq}\right.\nonumber\\
&\left.+\langle \Gamma\left(\tilde{W} \rightarrow udd+\bar u \bar d \bar d\right) \rangle Y_{\tilde{G}}^{\rm eq}\right) \frac{m_{\tilde{B}}}{x}\left[\mu_u+\mu_c+\mu_t+2 \left(\mu_d+\mu_s+\mu_b\right)\right] \nonumber\\
& -\frac{6 s}{H x}\{\langle \sigma v \left(u\tilde{B} \rightarrow \bar d \bar d\right) \rangle \left[\left(\mu_u+\mu_c+\mu_t\right) Y_{\tilde{B}}+2 \left(\mu_d+\mu_s+\mu_b\right)Y_{\tilde{B}}^{\rm eq}\right]\nonumber\\
& +\langle \sigma v \left(u\tilde{W} \rightarrow \bar d \bar d\right) \rangle \left[\left(\mu_u+\mu_c+\mu_t\right) Y_{\tilde{W}}+2 \left(\mu_d+\mu_s+\mu_b\right)Y_{\tilde{W}}^{\rm eq}\right]\nonumber\\
& +\langle \sigma v \left(u\tilde{G} \rightarrow \bar d \bar d\right) \rangle \left[\left(\mu_u+\mu_c+\mu_t\right) Y_{\tilde{G}}+2 \left(\mu_d+\mu_s+\mu_b\right)Y_{\tilde{G}}^{\rm eq}\right]\} Y_q^{\rm eq} \frac{m_{\tilde{B}}}{x}\nonumber\\
&-\frac{12 s}{H x}\{\langle \sigma v \left(d\tilde{B} \rightarrow \bar u \bar d\right) \rangle \left[\left(\mu_d+\mu_s+\mu_b\right) Y_{\tilde{B}}+2 \left(\mu_d+\mu_s+\mu_b+\frac{1}{2}\mu_u+\frac{1}{2}\mu_c+\frac{1}{2}\mu_t\right)Y_{\tilde{B}}^{\rm eq}\right]\nonumber\\
& +\langle \sigma v \left(d\tilde{W} \rightarrow \bar u \bar d\right) \rangle \left[\left(\mu_d+\mu_s+\mu_b\right) Y_{\tilde{W}}+2 \left(\mu_d+\mu_s+\mu_b+\frac{1}{2}\mu_u+\frac{1}{2}\mu_c+\frac{1}{2}\mu_t\right)Y_{\tilde{W}}^{\rm eq}\right]\nonumber\\
& +\langle \sigma v \left(d\tilde{G} \rightarrow \bar u \bar d\right) \rangle \left[\left(\mu_d+\mu_s+\mu_b\right) Y_{\tilde{G}}+2 \left(\mu_d+\mu_s+\mu_b+\frac{1}{2}\mu_u+\frac{1}{2}\mu_c+\frac{1}{2}\mu_t\right)Y_{\tilde{G}}^{\rm eq}\right]\} Y_q^{\rm eq} \frac{m_{\tilde{B}}}{x}
\end{align}

\noindent
The first row represents the source terms associated to the B-violating decays of the Bino and, as already mentioned, to the scatterings of both Binos and gluinos. $\Delta \Gamma_{\tilde{B},\Delta B \neq 0} \equiv \Gamma(\tilde{B}\rightarrow u_k d_i d_j)-\Gamma(\tilde{B}\rightarrow \bar u_k \bar d_i \bar d_j)$ represents the asymmetry in particle-antiparticle decays of the Bino and $\langle \Delta \sigma v \rangle_{\tilde{B}}$ is the analogous term for single annihilation processes. A possible contribution from B-violating annihilations of the gluino is also incorporated as CPT invariance enforces the following relation \cite{Claudson:1983js,Baldes:2014gca,Baldes:2014rda}:  
\begin{equation}
\langle \Delta\sigma v \rangle_{\tilde{B}} Y_{\tilde{B}}^{\rm eq}=-\langle \Delta \sigma v \rangle_{\tilde{G}} Y_{\tilde{G}}^{\rm eq}
\end{equation}
We hence notice that, on general grounds, the baryon asymmetry can be generated both by B-violating decays and annihilations. It has been nevertheless already found in \cite{Arcadi:2015ffa} that decay processes play a prominent role. We will hence just focus on the latter in the analytical treatment provided in the remainder of the main text and in the appendices.
Finally $\mu_{i=u,d,s,c,b,t}$ are chemical potentials which can be written, in terms of the dependent variable, as:
\begin{equation}
    \mu_u=\mu_c=\mu_t=-\frac{10}{79}\frac{Y_{\Delta B-L}s}{T^2},\,\,\,\,\mu_d=\mu_s=\mu_b=\frac{38}{79}\frac{Y_{\Delta B-L}s}{T^2}
\end{equation}
Below the EW phase transition, sphaleron processes freeze-out; consequently, we can replace eq. \ref{eq:system_BL} with a similar equation but with $Y_{\Delta B}=\frac{28}{79}Y_{B-L}$ as dependent variable. Also the chemical potential gets redefined as:
\begin{align}
    & \mu_u=\left \{L+B \left[\frac{1}{3}+\frac{1}{2N_d}+\frac{1}{2N_e}\right]\right\}\times {\left[1+\frac{3N_u}{N_e}+\frac{N_u}{N_d}+2 N_u\right]}^{-1}\nonumber\\
    & \mu_d=\frac{B-2 N_u \mu_u}{2 N_d}
\end{align}
where:
\begin{align}
    & B=\frac{12 \pi^2 g_{*S}}{45}M_{\tilde{B}}x Y_{\Delta B}\nonumber\\
    &  L=\frac{12 \pi^2 g_{*S}}{45}M_{\tilde{B}}x Y_{L}(T_{\rm ew})
\end{align}
while $N_{u,d,e}$ are the number of relativistic quark and lepton flavors.
As evident from eq. \ref{eq:system_BL}, a baryon asymmetry can be generated by both CP-asymmetric decays and annihilations of the Bino. It has, however, already been found in \cite{Arcadi:2015ffa} that annihilations give a subdominant contribution to the generation of the baryon asymmetry. In order to simplify numerical computation we will, hence, neglect, in eq. \ref{eq:system_BL} the terms related to CP asymmetric Bino annihilations.

Let's finally consider DM production. The corresponding equation is written as:
\begin{equation}
\label{eq:system_gravitino}
\frac{dY_{3/2}}{dx}=\frac{1}{H x} \sum_{\tilde{X}} \Gamma \left(\tilde{X} \rightarrow \tilde{\psi}_{3/2}\right)Y_{\tilde{X}}+\frac{\gamma_{\rm th}}{sHx}\,\,\,\,\,\,\,\,\tilde{X}=\tilde{B},\tilde{W},\tilde{G}
\end{equation}
The first term represents the production from decays of the superpartners and accounts for the freeze-in and superWIMP contributions illustrated in the previous sections. The sum runs over the gauginos since we assume that only the latter states were present in the Early Universe after reheating. 
The second term represents instead the production from thermal processes. As already pointed out when discussing analytical estimates, $\gamma_{\rm th}$ can be separated in two kind of contributions, namely: 
\begin{equation}
    \gamma_{\rm th}=\gamma_{\rm th}^{\rm MSSM}+\gamma_{\rm th}^{\rm SM}
\end{equation}
The first term accounts for processes which involve the exchange and/or the presence into initial and/or final states of Supersymmetric particles other than the DM candidate. It can be written as \cite{Ellis:2015jpg}:
\begin{equation}
    \gamma_{th}=\left(\langle \sigma_{\rm tot} v \rangle_{\rm gauge}+\langle \sigma_{\rm tot} v \rangle_{\rm top}\right)n_{\rm rad}^2
\end{equation}
where $n_{\rm rad}$ is the number density of the radiation, $n_{\rm rad}=\frac{\zeta{(3)}}{\pi}T^3$, while: 
\begin{equation}
    \langle \sigma v \rangle_{\rm gauge}=\sum_{i=1}^3 \frac{3 \pi c_i g_i^2}{16 \zeta(3) M_{Pl}^2}\left[1+\frac{M_{i}^2}{3 M_{\tilde{\Psi}_{3/2}}^2}\right]\log\left(\frac{k_i}{g_i}\right)
\end{equation}
and:
\begin{equation}
    \langle \sigma_{\rm tot} v \rangle_{\rm top}=1.29 \frac{|y_t|^2}{M_{Pl}^2}\left[1+\frac{A_t^2}{M_{\tilde{\Psi}_{3/2}}^2}\right]
\end{equation}
with $y_t$ being the top Yukawa couplings. For details about the computation of these rates we refer e.g. to \cite{Bolz:2000fu,Pradler:2006qh,Rychkov:2007uq}. Notice that, as already pointed out, our result slightly differs from these references since only the gauginos are assumed to be possibly present in the primordial plasma. 
$\gamma_{\rm th}^{\rm SM}$ accounts for $SM SM \rightarrow \tilde{\Psi}_{3/2} \tilde{\Psi}_{3/2}$ without the presence of other superpartners in the corresponding Feynman diagrams and can be written as:
\begin{equation}
    \gamma_{\rm th}^{SM}=x^5 R
\end{equation}
where \cite{Benakli:2017whb}:
\begin{equation}
    R\simeq 2.4 \frac{M_{\tilde{B}}^{12}}{M_{\tilde{\Psi}_{3/2}}^4 M_{\rm Pl}^4 x^{12}}
\end{equation}
In all the previous equations, the Hubble parameter $H$ and the entropy density are computed at $T=M_{\tilde{B}}/x$.

\noindent
Notice that the previous equations are written under the hypothesis that the generation of the baryon asymmetry occurs within a standard cosmological history. 
There is, however, the possibility that the Bino dominates the energy density of the Universe. 
In such a case the system of Boltzmann equations should be appropriately modified as proposed e.g.  in~\cite{Gelmini:2006pw,Gelmini:2006pq,Arcadi:2011ev,Kane:2015qea}. Leaving a detailed analysis of this scenario to future work, we will account, if appropriate, for a Bino dominated phase in the cosmological history of the Universe by applying to the baryon and DM abundances the dilution factor $d_S$ previously defined.

\noindent
We are now ready to illustrate the results of our numerical study. As already pointed out, a similar system of Boltzmann's equations has been solved already in \cite{Arcadi:2015ffa} assuming CP violation effects only from the Majorana masses of the gauginos and absence of flavor violation. This lead to a suppression the CP asymmetry as $\Delta \Gamma \propto M_{\tilde{G}}/M_{\tilde{B}}$. One of the main novelties of present work is the relaxation of such assumptions to possibly lift the suppression of $\Delta \Gamma$. On the other hand, this leads to the introduction to several additional parameters, corresponding to mixing in the flavor sector and additional CP phases. An extensive parameter scan would, consequently, be very numerically demanding. For such a reason we will focus on some specific relevant scenarios, illustrated in detail in the following subsections. 
\noindent
For definiteness we will first focus on the generation of the correct baryon asymmetry 
and add, at a second time, the requirement of a viable DM relic density. 

\subsection{Two flavor RH case} 

\noindent
Let's consider first the simplest case, in which the mixing involves only two right-handed squark generations. As will 
be evident in the following, the two flavour scenario is particularly useful since it allows for an analytical understanding of the results. 
In this framework the squark mixing matrix can be written as:
\begin{equation}
    {\mathcal{V}}^{D,U}_{Rij} \approx \left(
    \begin{array}{ccc}
        1 & 0 & 0  \\
        0 & \cos \theta_{\tilde{q}} e^{-i \phi_{\tilde{q}}/2} & \sin \theta_{\tilde{q}} e^{i \phi_{\tilde{q}}/2} \\
        0 & -\sin \theta_{\tilde{q}} e^{-i \phi_{\tilde{q}}/2} & \cos \theta_{\tilde{q}} e^{i \phi_{\tilde{q}}/2}
    \end{array}
    \right) \quad\quad\quad
     {\mathcal{V}}^{D,U}_{Lij} \approx 0
\end{equation}
where $ \tilde{q} = \tilde{d}, \tilde{u}$, 
$\theta_{\tilde{q}}$ is the mixing angle:
\begin{equation}
    \tan 2 \theta_{\tilde{q}}=\frac{2 |m_{\tilde{q}23}|^2}{m_{\tilde{q}_2}^2-m_{\tilde{q}_3}^2}
\end{equation}
while $\phi_{\tilde{q}}$ is a CP-violating phase.

The mass eigenstates can be written as:
\begin{align}
    & m_{\tilde{q}\,+}^2=\frac{1}{2}\left(m_{\tilde{q}_2}^2+m_{\tilde{q}_3}^2\right)+\frac{1}{2}\sqrt{{\left(m_{\tilde{q}_2}^2-m_{\tilde{q}_3}^2\right)}^2+4 |m_{\tilde{q}23}|^4} \nonumber\\
    & m_{\tilde{q}\,-}^2=\frac{1}{2}\left(m_{\tilde{q}_2}^2+m_{\tilde{q}_3}^2\right)-\frac{1}{2}\sqrt{{\left(m_{\tilde{q}_2}^2-m_{\tilde{q}_3}^2\right)}^2+4 |m_{\tilde{q}23}|^4}
\end{align}
leading to the average mass and relative mass difference
\begin{eqnarray}
 \overline{m}_{\tilde q}^2 &=& \frac{m_{\tilde{q}\,+}^2 + m_{\tilde{q}\,-}^2}{2}
 \quad\quad\quad
 \omega^2_{\tilde q} = \frac{m_{\tilde{q}\,+}^2 - m_{\tilde{q}\,-}^2}{2\overline{m}_{\tilde q}^2} 
\end{eqnarray}

In general in the asymmetries only particular combinations
of mixing matrices and masses appears, i.e. for the pure
RH mixing, we have
\begin{eqnarray}
({\cal M}_{\tilde q, RR}^{D,U} )_{ij} \!\! &=&  \!\!
\sum_\alpha {\mathcal{V}}^{D,U *}_{R \alpha i} 
\frac{\overline{m}_{\tilde q}^2}{m_{\tilde q_\alpha}^2} 
{\mathcal{V}}^{D,U}_{R \alpha j} \!
= \!
\frac{1}{1-\omega_{\tilde q}^4} \! \left(
    \begin{array}{ccc}
        r_{\tilde q}^2 (1 - \omega_{\tilde q}^4) & 0 & 0  \\
        0 & 1- \omega^2_{\tilde q} \cos 2 \theta_{\tilde{q}} 
        & - \omega^2_{\tilde q} \sin 2 \theta_{\tilde{q}} e^{i \phi_{\tilde{q}}} \\
        0 & - \omega^2_{\tilde q} \sin 2 \theta_{\tilde{q}} e^{-i \phi_{\tilde{q}}} & 1 + \omega^2_{\tilde q} \cos 2 \theta_{\tilde{q}} 
    \end{array}
    \right)
\end{eqnarray}
where $ r_{\tilde q} = \frac{\overline{m}_{\tilde q}^2}{m_{\tilde q_1}^2} $ is the mass ratio of the average $23$ mass with the non-mixed mass eigenstate. 
We see immediately that in the limit of either degenerate masses, $ \omega^2_{\tilde q} =0 $, or zero mixing $ \theta_{\tilde{q}} $, the matrix becomes real and diagonal.

At the same time the $\lambda_{ijk} $ flavour structure with
two antisymmetric RH down indices allows only for two independent complex couplings in the $2\times 2$ case, 
i.e. $\lambda_{332} = - \lambda_{323} $ and 
$\lambda_{223} = - \lambda_{232} $. 
We will consider here two different cases, either a universal 
real coupling $ \lambda $, and the ${\cal V}_R $ mixing given above, or a non-universal $ \lambda $  non-vanishing only 
in the $2, 3 $ directions. 
In the latter case there are 4 phases
possibly contributing to the CP asymmetry, i.e.
$ \phi_{\tilde d}, \phi_{\tilde u}, \phi_2, \phi_3 $,
where $ Arg[\lambda_{iij}] = \phi_i/2 $.

Considering $ \lambda_{kij} $ as an antisymmetric matrix in the down flavour space, we have then the following forms:
\begin{equation}
   \lambda_{kij} = (\lambda_k)_{ij} =
    \lambda_k \left(
    \begin{array}{ccc}
        0 & 1 & 1  \\
        -1 & 0 & 1 \\
        -1 & -1  & 0
    \end{array}
    \right) = \lambda {\cal E}^{(3)}_{ij}
\end{equation}
for the universal case and 
\begin{equation}
   \lambda_{kij} = (\lambda_k)_{ij} =
    \lambda_k \left(
    \begin{array}{ccc}
        0 & 0 & 0  \\
        0 & 0 & 1 \\
        0 & -1  & 0
    \end{array}
    \right) = \lambda_k {\cal E}^{(2)}_{ij}
\end{equation}
for the pure $2,3 $ case.

We see therefore that in the case of pure right-handed down
squark mixing, the CP asymmetries summed over internal and
final state quark indices are proportional to traces
of products of matrices $ {\cal M, E} $. We have indeed:

\begin{align}
   & \Delta \Gamma_{\tilde{d}T1L1} \propto
   \sum_k \Im \left[ | \lambda_k |^2 \Tr \left(
   {\cal M}^D {\cal M}^D {\cal E} ({\cal M}^D)^T {\cal E}^T
   \right) \right] \\
    & \Delta \Gamma_{\tilde{d}T1L3} \propto
   \sum_k \Im \left[ e^{2i (\phi_{\tilde{G}} - \phi_{\tilde{B}})} | \lambda_k |^2 \Tr \left(
   {\cal M}^D {\cal M}^D ({\cal M}^D) {\cal E} {\cal E}^T
   \right) \right] \\
     & \Delta \Gamma_{\tilde{d}T2L3} \propto
   \sum_k \Im \left[ e^{2i (\phi_{\tilde{G}} - \phi_{\tilde{B}})} | \lambda_k |^2 \Tr \left(
   {\cal M}^D {\cal M}^D {\cal E}^T ({\cal M}^D)^T {\cal E}^T
   \right) \right] \\
     & \Delta \Gamma_{\tilde{d}T1L5} \propto
   \sum_k \Im \left[ | \lambda_k |^2 \Tr \left(
   {\cal M}^D {\cal E} ({\cal M}^D)^T {\cal E}
   \right) \right] \\
     & \Delta \Gamma_{\tilde{d}T1L7} \propto
   \sum_k \Im \left[ e^{2i (\phi_{\tilde{G}} - \phi_{\tilde{B}})} | \lambda_k |^2 \Tr \left(
    {\cal E}^T ({\cal M}^D)^T {\cal E}
   \right) \right] \\
     & \Delta \Gamma_{\tilde{d}T2L7} \propto
   \sum_k \Im \left[ e^{2i (\phi_{\tilde{G}} - \phi_{\tilde{B}})} | \lambda_k |^2 \Tr \left(
    {\cal E} ({\cal M}^D)^T {\cal E}
   \right) \right] \\
      & \Delta \Gamma_{\tilde{d}T3L3} \propto
       \sum_k \Im \left[ e^{2i (\phi_{\tilde{G}} - \phi_{\tilde{B}})} | \lambda_k |^2 \Tr \left(
    {\cal E}^T {\cal M}^D {\cal M}^D {\cal E}^T
   \right) \right]
\end{align}

Here it is simple to see that all the traces lead to
a real quantity as the matrices ${\cal M} $ are hermitian,
$ ({\cal M}^D)^T = ({\cal M}^D)^* $, 
$ {\cal E}^T = - {\cal E}$ and the trace of a matrix
and its transposed are equal, i.e.
\begin{eqnarray}
\Tr \left({\cal M}^D {\cal M}^D {\cal E} ({\cal M}^D)^T {\cal E}^T \right) &=
\Tr \left(  {\cal E} {\cal M}^D  {\cal E}^T ({\cal M}^D)^T ({\cal M}^D)^T \right) = \\
\Tr \left(  {\cal E} (({\cal M}^D)^T)^*  {\cal E}^T ({\cal M}^D)^* ({\cal M}^D)^* \right) &=
\left(\Tr \left( {\cal M}^D {\cal M}^D  {\cal E} ({\cal M}^D)^T 
{\cal E}^T \right) \right)^* 
\end{eqnarray}
thanks also to the cyclicity of the trace. 
We see therefore that there is no contribution to the
asymmetry from the mixing phase $ \phi_{\tilde{d}} $, nor
from the phase of the RPV coupling, which appears always
as $ |\lambda_k |^2 $ for diagonal up squark mixing matrices. Combining together, with appropriate prefactors, the contributions described above we can arrive at the following expressions for the $\Delta \Gamma$:
\begin{align}
\label{eq:DeltaG2down}
    & \Delta \Gamma^{\rm down}=\frac{\lambda^2}{1048\pi^4}\mbox{Im}\left[e^{-2i (\phi_{\tilde{B}}-\phi_{\tilde{G}})}\right] M_{\tilde{B}}^7 \xi\left[\frac{12 |g_{\tilde{B,u}}^{RR}|^2 |g_{\tilde{G}}^{RR}|^2}{m_{\tilde{u}}^6}\left(1-8 \xi^2+8 \xi^6-\xi^8-24 \xi^4 \log \xi\right)\right.\nonumber\\
    &\left. -\frac{96}{m_{\tilde{d}^{-}}^2 m_{\tilde{d}^{+}}^2 m_{\tilde{u}}^4}|g_{\tilde{B},u}^{RR}||g_{\tilde{B},d}^{RR}||g_{\tilde{G}}^{RR}|^2(1-\xi^2)(1-\xi^4-4\xi^2 \log \xi)\left(2 m_{\tilde{d}^{-}}^2+m_{\tilde{d}^{+}}^2+\left(m_{\tilde{d}^{-}}^2-m_{\tilde{d}^{+}}^2\right)\cos\theta_{\tilde{d}} \sin\theta_{\tilde{d}} \cos \phi_{\tilde{d}}\right)\right.\nonumber\\
    &\left. +\frac{1}{m_{\tilde{d}^{-}}^6 m_{\tilde{d}^{+}}^6}|g_{\tilde{B},d}^{RR}|^2 |g_{\tilde{G},d}^{RR}|^2 \left(1-8\xi^2+8\xi^6 -\xi^8-24 \xi^4 \log \xi\right)\right.\nonumber\\
    & \left.\left(2 \left(5 m_{\tilde{d}^{-}}^6+m_{\tilde{d}^{-}}^4 m_{\tilde{d}^{+}}^2+m_{\tilde{d}^{-}}^2 m_{\tilde{d}^{+}}^4+2 m_{\tilde{d}^{+}}^6\right)+\left(m_{\tilde{d}^{-}}^2-m_{\tilde{d}^{+}}^2\right)\left(4 m_{\tilde{d}^{-}}^4+3 m_{\tilde{d}^{-}}^2 m_{\tilde{d}^{+}}^2+2m_{\tilde{d}^{+}}^4\right)\sin 2 \theta_{\tilde{d}}\cos \phi_{\tilde{d}}\right)\right]
\end{align}

\begin{align}
\label{eq:DeltaG2up}
    & \Delta \Gamma^{\rm up}=\frac{\lambda^2}{1048\pi^4}\mbox{Im}\left[e^{-2i (\phi_{\tilde{B}}-\phi_{\tilde{G}})}\right] M_{\tilde{B}}^7 \xi\left[\frac{9 |g_{\tilde{B,d}}^{RR}|^2 |g_{\tilde{G}}^{RR}|^2}{m_{\tilde{d}}^6}\left(1-8 \xi^2+8 \xi^6-\xi^8-24 \xi^4 \log \xi\right)\right.\nonumber\\
    &\left. -\frac{48}{m_{\tilde{u}^{-}}^2 m_{\tilde{u}^{+}}^2 m_{\tilde{d}}^4}|g_{\tilde{B},u}^{RR}||g_{\tilde{B},d}^{RR}||g_{\tilde{G}}^{RR}|^2(1-\xi^2)(1-\xi^4-4\xi^2 \log \xi)\left(2 m_{\tilde{u}^{-}}^2+m_{\tilde{u}^{+}}^2+\left(m_{\tilde{u}^{-}}^2-m_{\tilde{u}^{+}}^2\right)\cos\theta_{\tilde{u}} \sin\theta_{\tilde{u}} \cos \phi_{\tilde{u}}\right)\right.\nonumber\\
    &\left. +\frac{2}{m_{\tilde{u}^{-}}^6 m_{\tilde{u}^{+}}^6}|g_{\tilde{B},u}^{RR}|^2 |g_{\tilde{G},u}^{RR}|^2 \left(1-8\xi^2+8\xi^6 -\xi^8-24 \xi^4 \log \xi\right)\right.\nonumber\\
    & \left.\left(2 \left(5 m_{\tilde{u}^{-}}^6+m_{\tilde{u}^{-}}^4 m_{\tilde{u}^{+}}^2+m_{\tilde{u}^{-}}^2 m_{\tilde{u}^{+}}^4+2 m_{\tilde{u}^{+}}^6\right)+\left(m_{\tilde{u}^{-}}^2-m_{\tilde{u}^{+}}^2\right)\left(4 m_{\tilde{u}^{-}}^4+3 m_{\tilde{u}^{-}}^2 m_{\tilde{u}^{+}}^2+2m_{\tilde{u}^{+}}^4\right)\sin 2 \theta_{\tilde{u}}\cos \phi_{\tilde{u}}\right)\right]
\end{align}
These two expressions refer, respectively, to the cases of $2\times 2$ flavor mixing only in the down and the up right-handed squark sector. All the other non mixed states have been set to a common mass $m_{\tilde{u}}$ and $m_{\tilde{d}}$ respectively. Even if not directly responsible on the generation of a CP-asymmetry, the phase in the squark matrix can influence its overall size via the explicit dependence on $\cos\phi_{\tilde{u},\tilde{d}}$. Notice that we have not explicitly considered the case of left-right mixing in the squark sector. As will be clarified below, see nevertheless already \cite{Arcadi:2015ffa}, the correct amount of baryon asymmetry is produced for Bino decaying before the EW phase transition. Left-right mixing in the squark sector can occur only in presence of non zero Higgs vev (see e.g. \cite{Martin:1997ns} for a review); the latter can be consequently neglected for our purposes.

\begin{figure}
    \centering
    \subfloat{\includegraphics[width=0.4\linewidth]{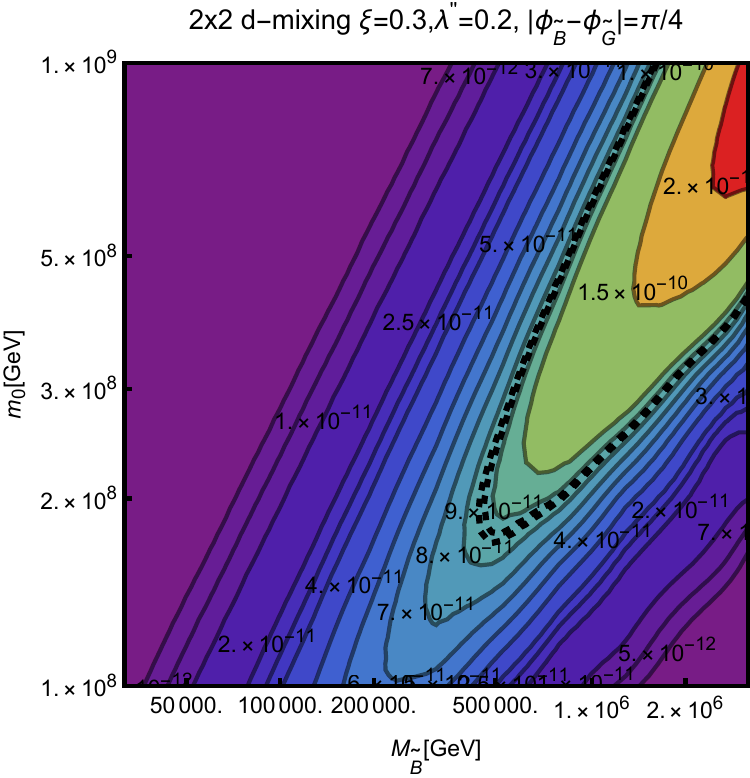}}
      \subfloat{\includegraphics[width=0.4\linewidth]{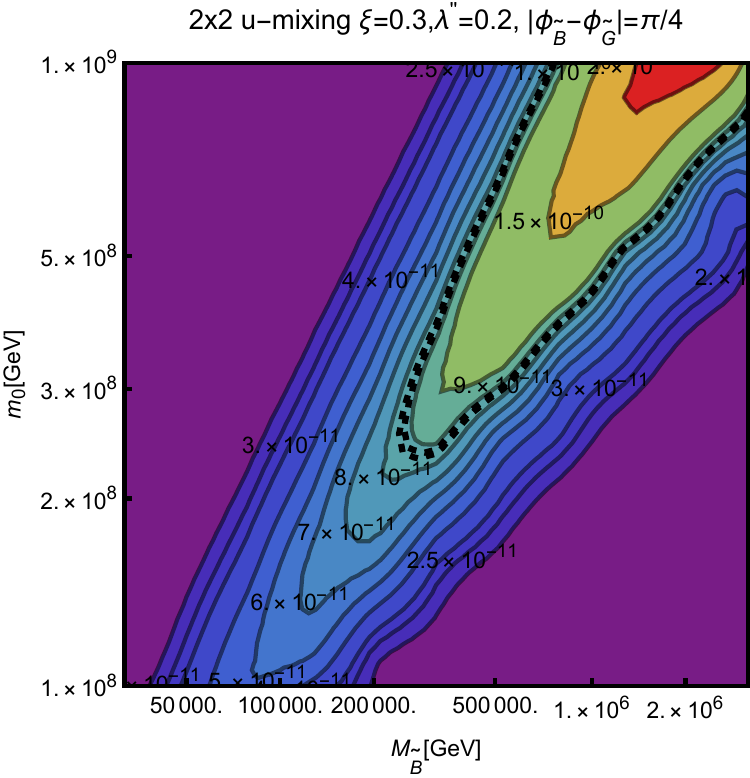}}
\\
    \subfloat{\includegraphics[width=0.42\linewidth]{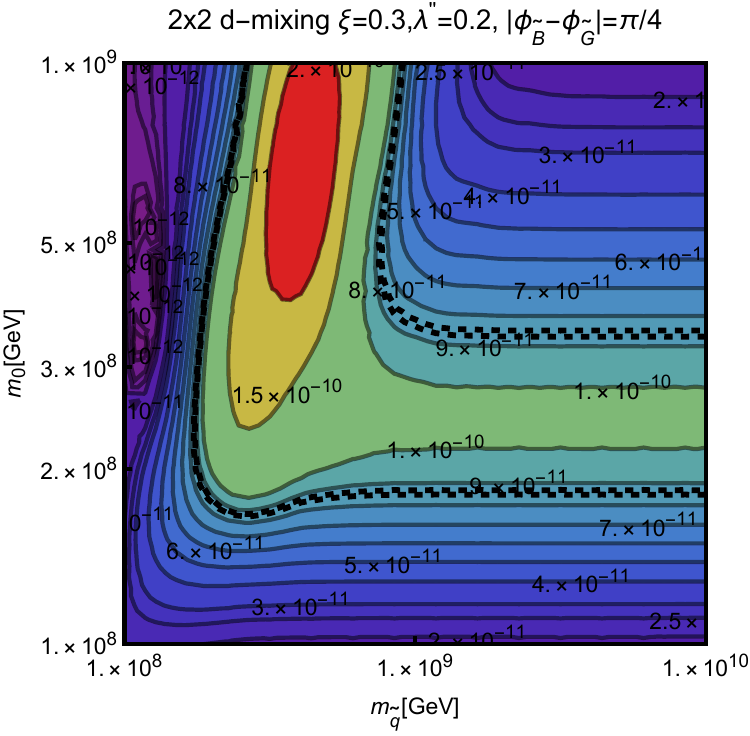}}
        \subfloat{\includegraphics[width=0.42\linewidth]{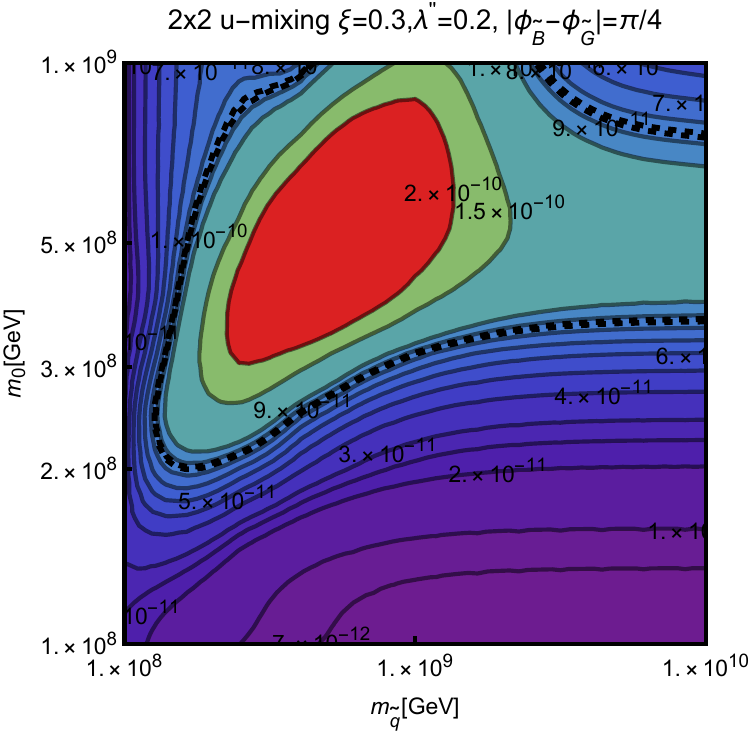}}
\\
    \subfloat{\includegraphics[width=0.4\linewidth]{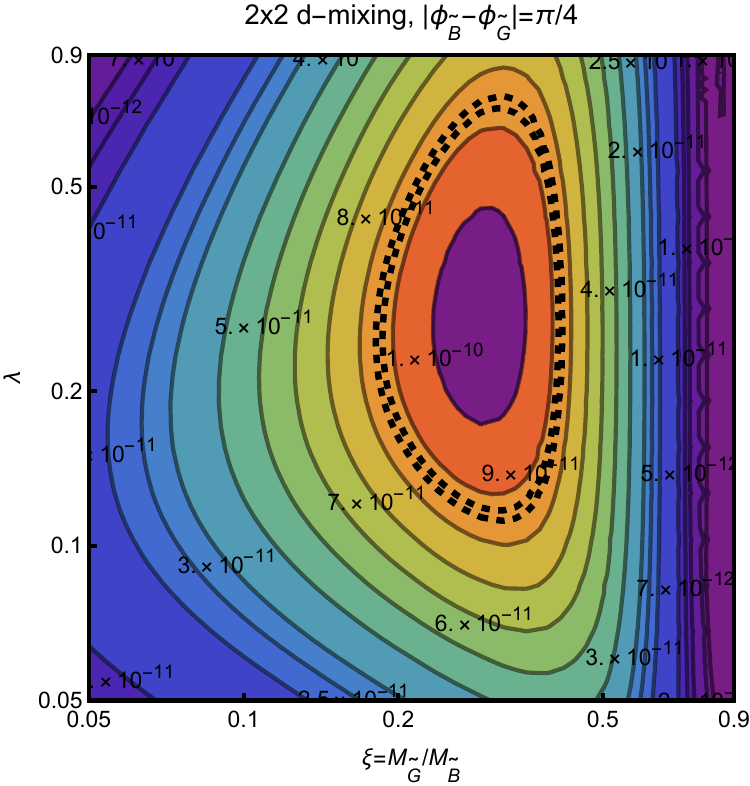}}
          \subfloat{\includegraphics[width=0.39\linewidth]{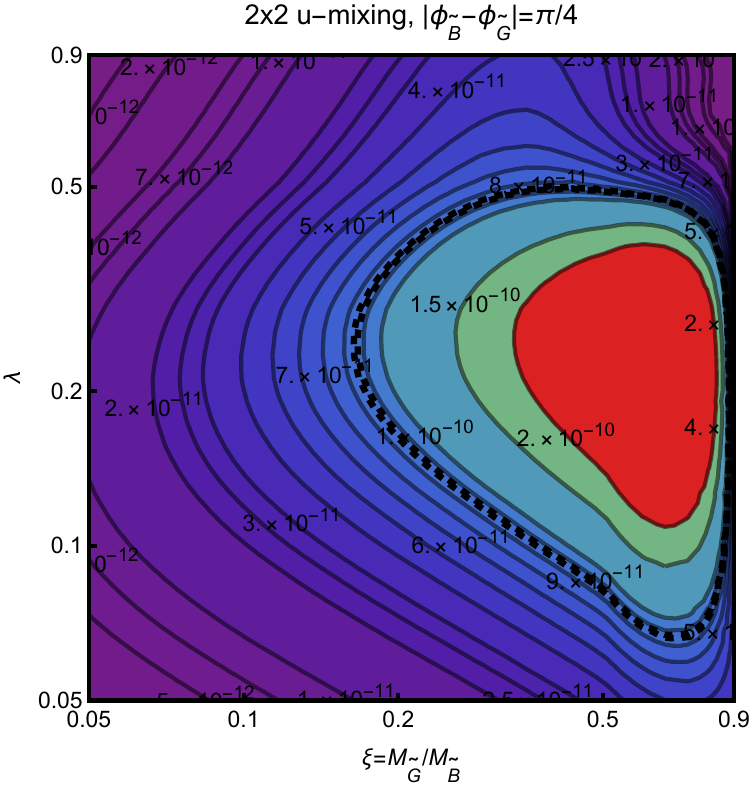}}
    \caption{\footnotesize{Isocontours of $Y_{\Delta B}$, in three bidimensional planes (the other relevant parameter have been fixed as reported on top of the panels): $(M_{\tilde{B}},m_0)$, $(m_{\tilde{q}},m_0)$, $(\xi,\lambda)$ assuming maximal CP violating phase in the gaugino sector and 
    $2x2$ mixing only in the right down squark sector (left panels) and only in the up squark sector (right panels).}}
    \label{fig:2fl_2DU}
\end{figure}

The latter expressions of the asymmetries in the decays of the Bino have been inserted in the system of Boltzmann equations. 
The viable parameter space for the baryon asymmetry is shown in fig.~\ref{fig:2fl_2DU} for, respectively, the cases of mixing in the down and up sectors
in the left and right panels. In all cases such mixing has been set to the maximal value, namely $\theta_{\tilde{u},\tilde{d}}=\pi/4$ and 
$m_{\tilde{q}_2}\simeq m_{\tilde{q}_3}=m_0 $. As further simplification, all the other squark masses have been set to a common value $m_{\tilde{q}}$.

Each panel of the latter figure show isocontours of the baryon abundance $Y_{\Delta B}$ in three bidimensional planes, namely $(M_{\tilde{B}},m_0)$, $(m_{\tilde{q}},m_0)$ and $(\xi=M_{\tilde{G}}/M_{\tilde{B}},\lambda)$. 
In each panel, the correct baryon abundance is reached in correspondence of the narrow black dashed bands. 
In agreement with the finding of \cite{Arcadi:2015ffa}, we see that the experimentally favored value of $Y_{\Delta B}$ suggests rather high scales for the 
superpartners (we will discuss this point in more detail below). We also show in the last row of fig.~\ref{fig:2fl_2DU}  the ($M_{\tilde{G}}/M_{\tilde{B}},\lambda$) bidimensional plane. The necessity of CP-violation in the gaugino sector implies a suppression of the $\epsilon$ parameter with the ratio $M_{\tilde{G}}/M_{\tilde{B}}$. A strong hierarchy between $M_{\tilde{G}}$ and $M_{\tilde{B}}$ would imply a suppression of the baryon abundance further emphasized by strong wash-out processes. The case $M_{\tilde{B}}\simeq M_{\tilde{G}}$ is disfavoured as well since the presence of a B-conserving decay channel of the Bino, $\tilde{B}\rightarrow \tilde{G}+\mbox{SM}$ is needed in order to do not violate Weinberg's theorem \cite{Rompineve:2013grm}. To this point we remark that, consistently with the latter theorem, $\Delta \Gamma^{\rm up,down}$ become exactly zero for $\xi=1$. The generation of the baryon asymmetry is, hence, maximally efficient for values of $\xi=M_{\tilde{G}}/M_{\tilde{B}}$ of the order of 0.3. The RPV coupling $\lambda$ features as well a non trivial interplay with the baryon abundance. This coupling indeed controls both the size of the asymmetry parameter $\epsilon$ and the rate of the wash-out processes. Consequently the viable baryon abundance is obtained for a somehow optimal assignation of $\lambda\sim 0.2$, not too suppressed but not of order 1 either.  

The contours in the two cases are different, both due to the different loop integrations and to the different traces.

\begin{figure}
    \centering
    \subfloat{\includegraphics[width=0.55\linewidth]{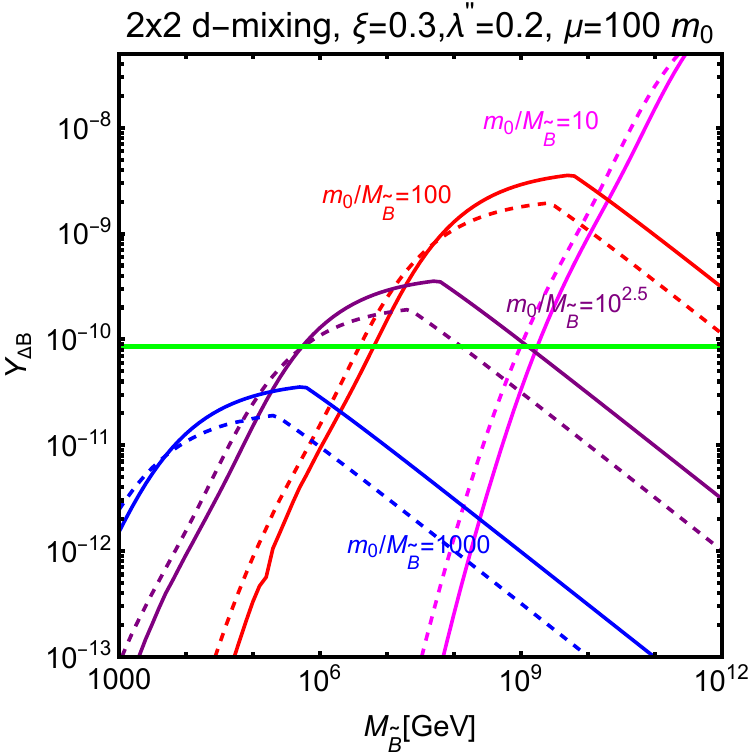}}
    \subfloat{\includegraphics[width=0.55\linewidth]{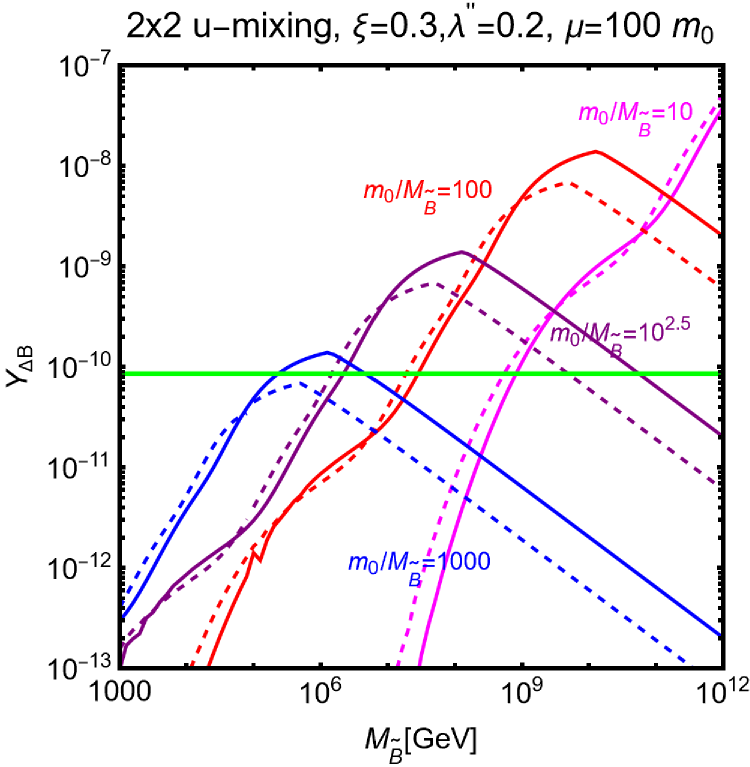}}
    \caption{\footnotesize{{\it Left Panel:} Baryon abundance $Y_{\Delta B}$ as function of $M_{\tilde{B}}$ for three values, namely $10^2$, $10^{2.5}$ and $10^3$ of the ratio $m_0/M_{\tilde{B}}$. The assignations of the other relevant parameters is shown on top of the panels. In each plot the solid curves correspond two maximal $2\times 2$ mixing in the right down squark sector, while the dashed curves correspond to absence of mixing scenarios. {\it Right Panel:} The same but for 2 flavour mixing in the up sector.}}
    \label{fig:2fdown_1D}
\end{figure}

In fig.~\ref{fig:2fdown_1D} we focus our study to the determination of the mass scale of the superpartners favored by baryogenesis, for the mechanism we have assumed. The two panels show the value of $Y_{\Delta B}$ as function of $M_{\tilde{B}}$ for three assignations of the ratio $m_0/M_{\tilde{B}}$, namely $10^2, 10^{2.5},10^3$. 

The shape of the curves can be explained as follows: on the left side of the plots the baryon abundance increases with the mass of the Bino. 
This is compatible with the analytical estimate of $\Omega_{\Delta B}$ in the regime of non-relativistic decoupling of the Bino, in which this exact behaviour, 
for fixed $\mu$ and $\xi$ is expected. By observing the analytical expression of the Bino annihilation cross-sections, it can be straightforwardly argued that for fixed value of $\frac{M_{\tilde{B}}^2}{m_0^2}$, the latter decrease with $M_{\tilde{B}}$. At higher Bino masses, we hence expected the transition from non-relativistic to relativistic decoupling. In such a limit, $\Omega_{\Delta B}$ is expected to become independent on the mass of the Bino, explaining the fact that the isocountours in fig.~\ref{fig:2fdown_1D} seem to reach an intermediate plateau. As $M_{\tilde{B}}$ increases further, the Bino will dominate the energy budget of the Universe and,  consequently, the baryon asymmetry is suppressed by the dilution factor $d_S$. This scenario correspond to the decreasing trend of the $Y_{\Delta B}$ curves in fig.~\ref{fig:2fdown_1D}. 

\noindent
The position shift and total height of the different curves depend on a combination of two competing effects. 
On one side the $\epsilon$ parameter, once all the phases and mixing angles are fixed, roughly scales as $\frac{M_{\tilde{B}}^2}{m_0^2}$, hence a higher value of $\frac{M_{\tilde{B}}^2}{m_0^2}$ would favour a comparatively higher value of the baryon asymmetry. This same ratio, however, also determines the size of the annihilation processes (both B-violating and B-conserving) of the Bino. In summary, the higher is  $\frac{M_{\tilde{B}}^2}{m_0^2}$, the lower would be $\Omega_{\rm \tilde{B}}$ suppressing, consequently, the value of $\Omega_{\Delta B}$. Combining this effect we see that the lower is $m_0/M_{\tilde{B}}$, the more the isocontours are shifted toward the right part of the plot, since higher values of $M_{\tilde{B}}$ are needed to have a sufficient suppression of the Bino annihilation cross-section to guarantee a sizable $\Omega_{\Delta B}$. The value $m_0/M_{\tilde{B}}=1000$, representing the maximal hierarchy between the Bino and squark masses chosen for the plot, corresponds to the maximal suppression of $\epsilon_B$ and, hence, the lowest height of the isocontours which, in the case of mixing in the d-squark sector, remains always below the experimentally favored value (the green line in the plot).  Generically, if the maximal baryon asymmetry possible is larger than the observed one, we obtain two possible viable solutions for every value of the
squark mass, on both sides of the peak value and the smallest viable Bino mass corresponds to the largest possible hierarchy between the squark and
Bino mass. The solution at large Bino mass is due to the presence of the dilution effect and pushes the superparticle masses to high scale.

\noindent
Notice that what said until now is valid since in the chosen interval of $m_0/M_{\tilde{B}}$ wash-out effects are marginal or even negligible. 
At lower values of the latter ratio, one would encounter a further suppression of $\Omega_{\Delta B}$ due to wash-out. 

\noindent
From fig.~\ref{fig:2fdown_1D} it is evident that, in the case of mixing in the down sector, the correct value of the baryon abundance, represented by the green 
line in the figure, requires a mass scale of the Bino close $10^6\,\mbox{GeV}$ and a ratio $m_0/M_{\tilde{B}}=10^{2.5}$. In the case that the baryon asymmetry emerges mostly from a 2 flavor mixed up squark sector it is possible to lower the value of $M_{\tilde{B}}$ close to $10^5$ and the ratio 
$M_{\tilde{B}}/m_0$ to $10^2$.
As last remark we notice that, for sake of comparison, we have also shown, as dashed lines, the curves of $Y_{\Delta B}$ obtained by setting to zero the mixing angle between the quark flavours. In agreement with the previous discussion, even if it cannot account alone for the generation of a CP-asymmetry, flavor mixing has nevertheless an impact by increasing its overall value.


\subsection{Three flavour case}

\noindent
In this subsection we are going to substantially repeat the study illustrated above but considering full mixing first among the three generation of right-handed up and down type squarks. 
As shown in \cite{Nir:1985te}, the most general way to describe arbitrary mixing and CP violation among three squark flavours is through 
three mixing angles and three phases. Adopting then the following expression for the squark mixing matrices:
\begin{equation}
\label{eq:mixmat1}
    \mathcal{V}_{R,ij}^{D,U}=\left(
    \begin{array}{ccc}
     c_{12} c_{13}    &  e^{i \psi_1} c_{13} s_{12} & e^{-i (\psi_D-\psi_2)} s_{13}  \\
    -c_{23}s_{12}-e^{i \psi_D} c_{12}s_{13} s_{23}     & e^{i \psi_1} \left(c_{12} c_{23}-e^{i \psi_D}s_{12} s_{13} s_{23}\right) & e^{i\psi_2} c_{13} s_{23} \\
        -e^{i \psi_D} c_{12} c_{23} s_{13}+s_{12} s_{23} &  -e^{i \psi_1} \left(e^{i \psi_D} c_{23} s_{13} s_{12}+c_{12}s_{23}\right) & e^{i \psi_2}c_{13} c_{23}
    \end{array}
    \right)
\end{equation}
\begin{equation}
\label{eq:mixmat2}
    \mathcal{V}_{R,i+3 j}^{D,U}=0
\end{equation}
with $s_{ij}=\sin \theta_{ij}$ and $c_{ij}=\cos \theta_{ij}$ and $\psi_{D,1,2}$ being the CP-violating phases and defining: \begin{eqnarray}
{\cal M}^{D,U}_{R(L)R(L)} = {\cal V}^{{D,U}^{\dagger}}_{R(L)} m^{-2}_{\tilde{q}_{\alpha}}
{\cal V}^{D,U}_{R(L)}
\end{eqnarray}
we can straightforwardly extend the calculation of the CP-asymmetry performed in the two flavour mixing case. Referring to appendix \ref{Appendix-delta-gamma} for the details of the latter computation we just state here the outcome leading qualitatively to the same conclusion as the 2 flavour mixing case: 
a non zero asymmetry can emerge only in presence of non-trivial phase difference in the gaugino sector. 
We remark again that we do not account for left-right mixing since we expect that the baryon asymmetry is produced above the EW phase transition.

\begin{figure}{h!}
    \centering
    \subfloat{\includegraphics[width=0.42\linewidth]{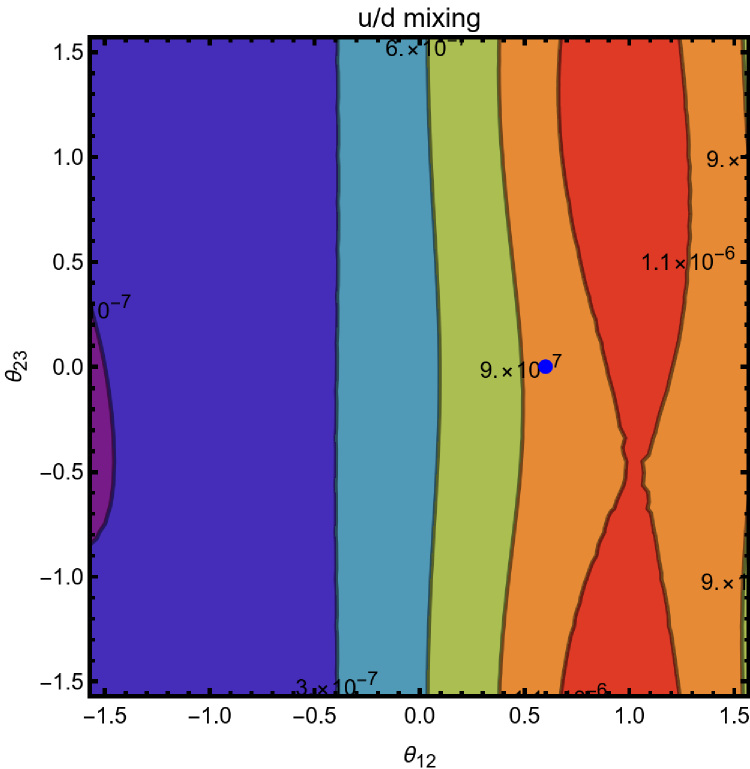}}
      \subfloat{\includegraphics[width=0.42\linewidth]{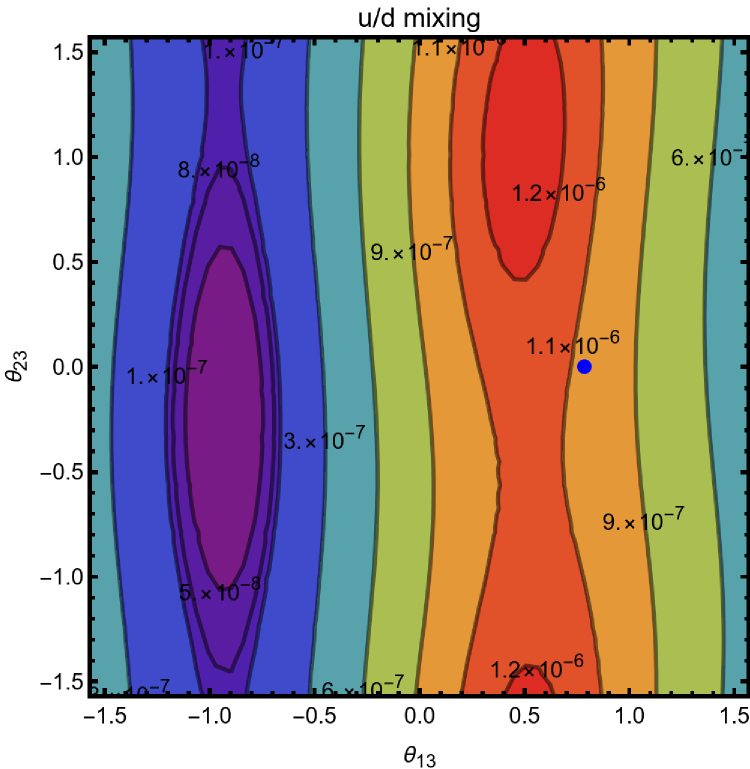}}
\\
    \subfloat{\includegraphics[width=0.42\linewidth]{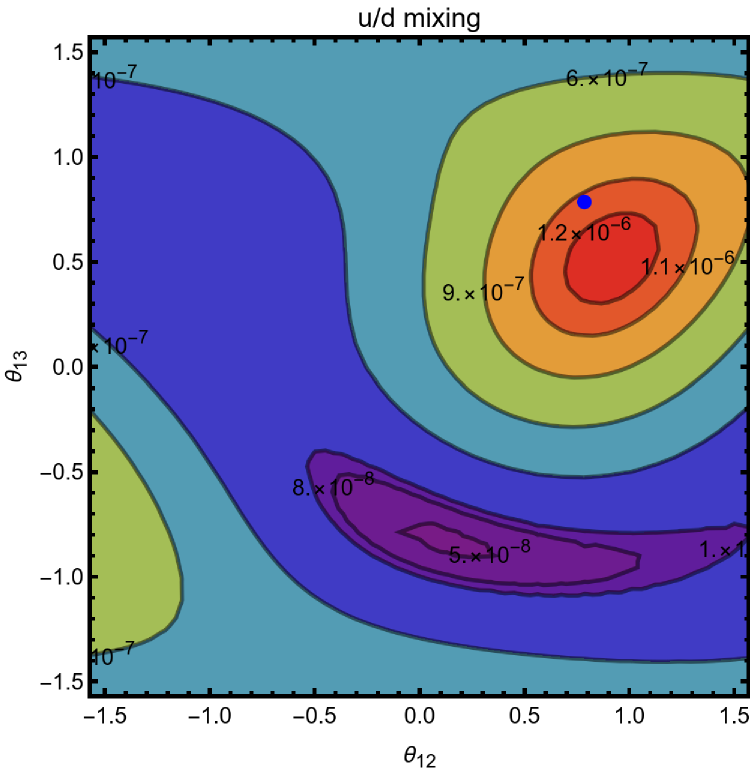}}
        \subfloat{\includegraphics[width=0.42\linewidth]{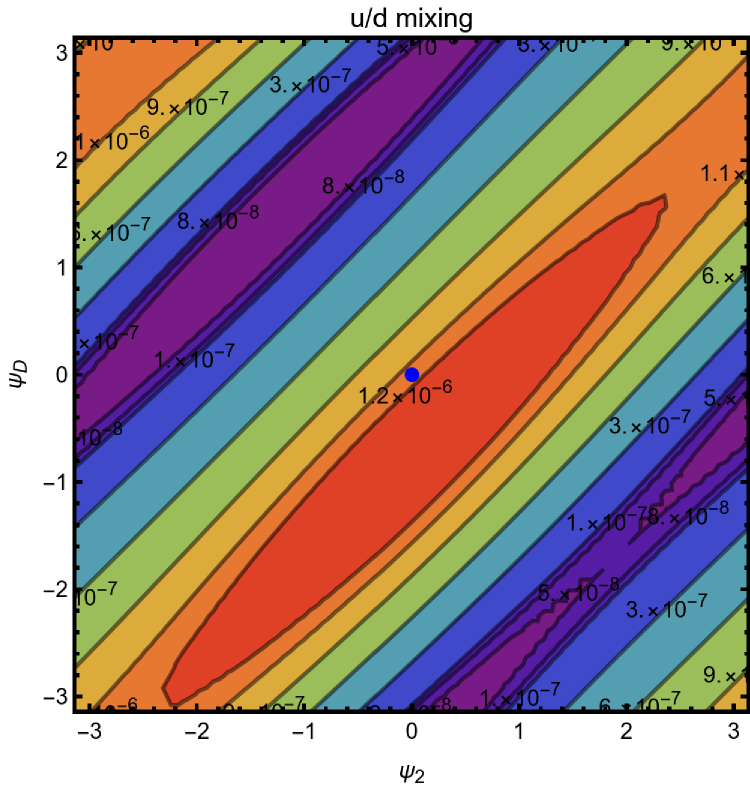}}
\\
    \subfloat{\includegraphics[width=0.42\linewidth]{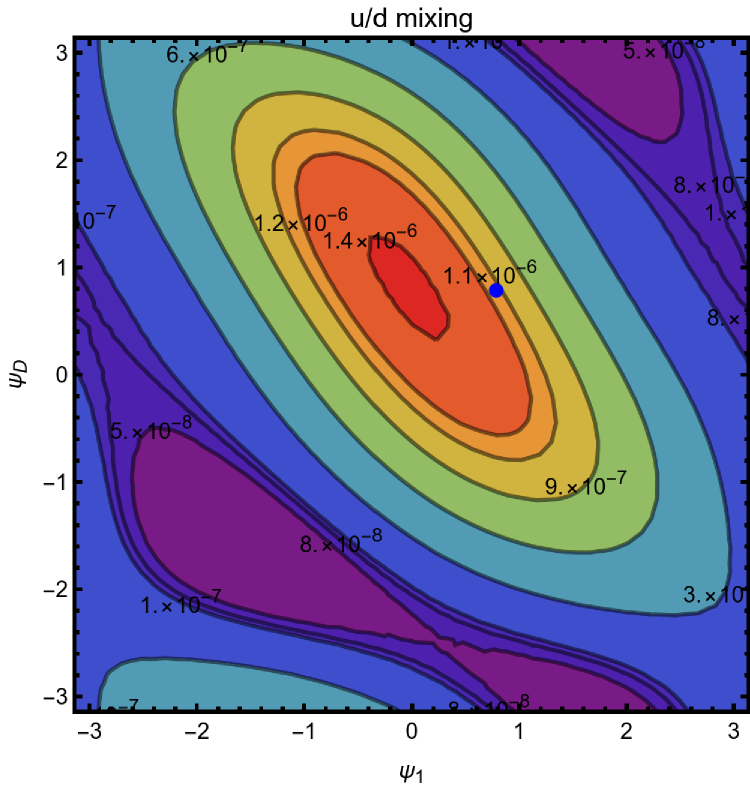}}
          \subfloat{\includegraphics[width=0.42\linewidth]{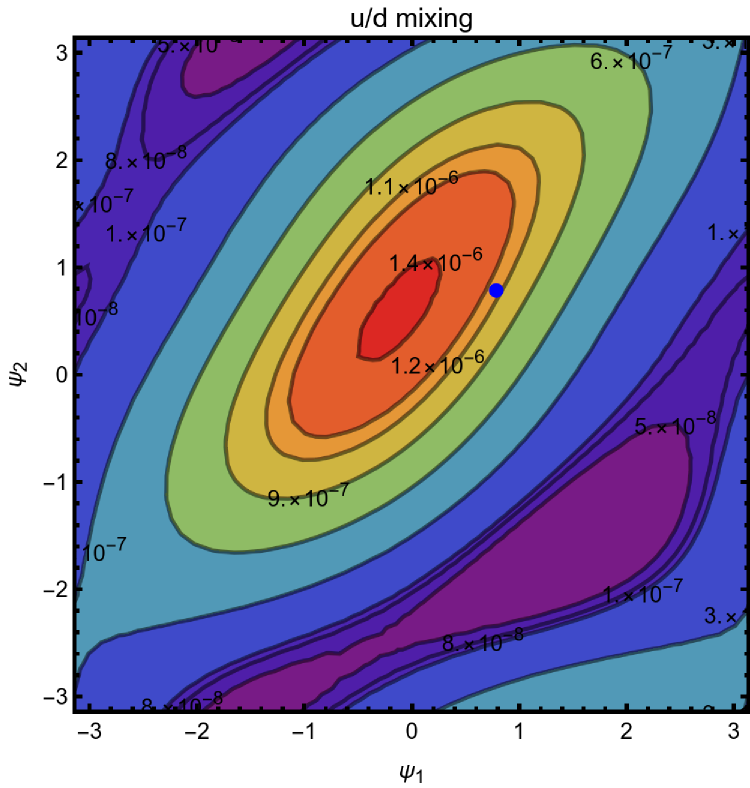}}
    \caption{\footnotesize{Isocontour plots of the asymmetry parameter $\epsilon_{CP}$ as a function of the three mixing angles
    $\theta_{12}$, $\theta_{13}$, $\theta_{23}$ and the phases $\psi_{1}$, $\psi_{2}$
    and $\psi_{D}$ in the three-flavour case. In generating the plots we have considered 
    $\phi_{\tilde{B}} - \phi_{\tilde{B}} = \frac{\pi}{4}$ and we kept the s-quark masses in the 
    order $m_{\tilde{q}} = (m_{0},2m_{0},3m_{0},5 m_{0},5m_{0},5m_{0})$ where $m_{0} = 10^{4.5}$ TeV, $m_{\tilde{B}} = 50$ TeV, 
    $\lambda = 0.2$ and $\xi = 0.3$. In generating the plots, we have
    considered mixing only in the right-handed counterpart of 
     up- and down-squark.}}
    \label{fig:3fl_contour_angles}
\end{figure}
Contrary to the previous section, we consider for simplicity, the case in which flavour mixing is present contemporary in both up and down squark sectors
and as in the 2 flavour scenario we expect the up quark mixing to dominate.
To reduce the number of parameters we assume that the mixing angle and phases assume the same numerical values in both sectors. 
Concerning the masses of the squarks, in the case $\mathcal{V}$ is non trivial, we will assign to the squark mass eigenstates masses 
$m_{1,2,3}$ with $m_1 < m_2 < m_3$ while we will assign a same value $m_{\tilde{q}}$ to the masses of the left-handed squarks. 
We remark again that left-right mixing is not expected to be relevant in the setup under consideration and it is hence neglected.

In Fig.~(\ref{fig:3fl_contour_angles}), we have shown the isocontours
of the asymmetry parameter $\epsilon_{CP}$ in different planes of the 
mixing angles $\theta_{12}$, $\theta_{13}$, $\theta_{23}$ and
phases $\psi_{1}$, $\psi_{2}$ and $\psi_{D}$. In generating the plots,
we have kept fixed $\phi_{\tilde{B}} - \phi_{\tilde{G}} = \frac{\pi}{4}$
and the other parameters are kept fixed as shown in the caption of the figure.
In generating the plots, we have considered mixing (as shown in Eq.~(\ref{eq:mixmat1})) in both
up and down squarks coming from the right-handed counterpart of the 
quarks.  
Our main motivation for these contour plots is to find the best
fit values of the mixing angles and phases so that we can obtain the maximal
value of $\epsilon_{CP}$. 
They are $\theta_{12} = \theta_{13} = 
\theta_{23} = \frac{\pi}{4}$ and $\psi_{1} = \psi_{2} = \psi_{D} = \frac{\pi}{4}$. 
So, in generating the plots we have two parameters among six angles and phases at a time
and kept others fixed at the aforementioned best fit values. 
The dependence of $\epsilon_{CP}$ on the mixing angles and phases are
complicated and difficult to understand analytically but we can
infer the following pieces of information from the figures. 
From the two plots in the first row, we can see that $\epsilon_{CP}$ does not depend on the $\theta_{23}$ angle and 
that could be related to the antisymmetry properties of the last two indices in $\lambda_{ijk}$. In the left plot
of the second row, we can see that $\epsilon_{CP}$ significantly depends on the mixing angles $\theta_{12}$ 
and $\theta_{13}$ and if we are away from the $\pi/4$ then the $\epsilon_{CP}$ values can drop significantly
as easily visible from the isocontours of $\epsilon_{CP}$. On the other hand from the RP of the second row, 
we see that the isocontours of $\epsilon_{CP}$ give a linear correlation among the phases $\psi_2$ and $\psi_{D}$. 
In this figure we see that the point of vanishing phases is very near to the maximal asymmetry parameter.
In the last two plots, we can see that the isocontours strongly depend
on the choice of the values of the phase in the planes 
$\psi_{1}-\psi_D$ and $\psi_{1}-\psi_2$. 
In the following we choose the values of the phases which maximize $\epsilon_{\rm CP}$ in our study.


\begin{figure}
    \centering
    \subfloat{\includegraphics[width=0.45\linewidth]{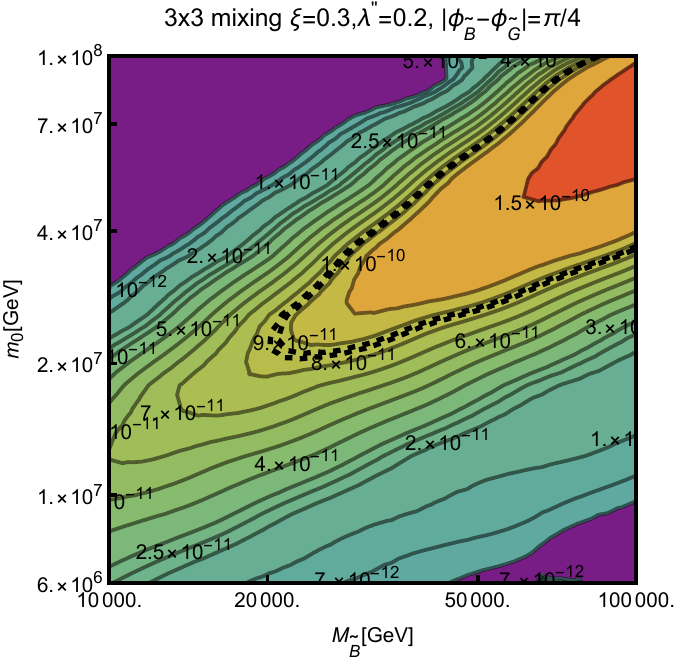}}
    \subfloat{\includegraphics[width=0.45\linewidth]{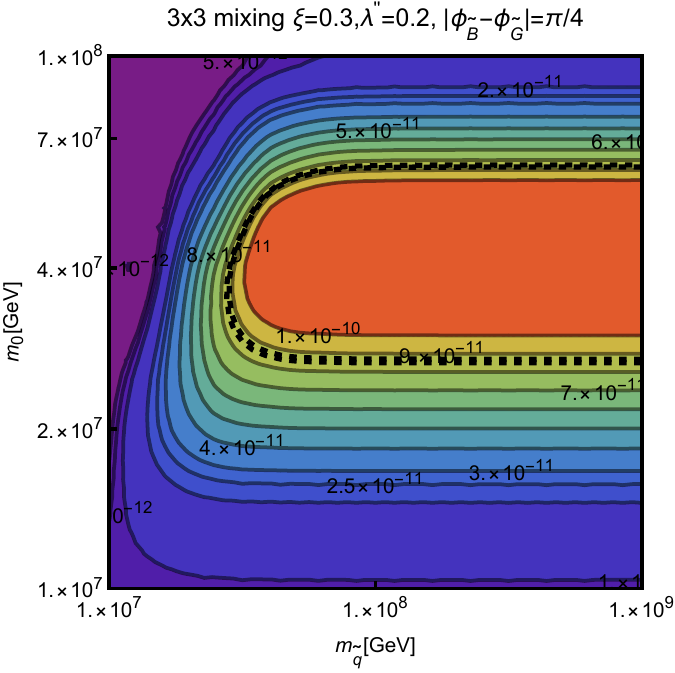}}
    \\
    \subfloat{\includegraphics[width=0.45\linewidth]{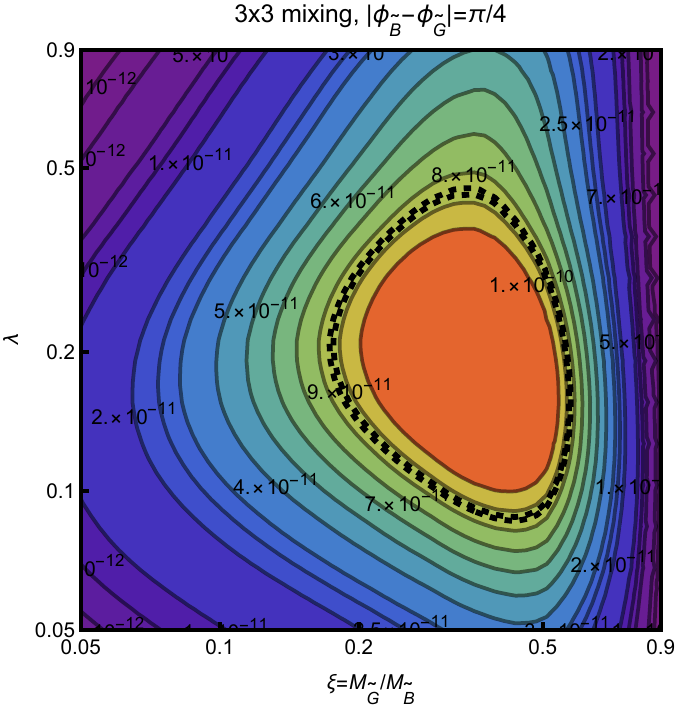}}
    \caption{\footnotesize{Same as fig.\ref{fig:2fl_2DU} but considering $3\times 3$ flavour mixing occurring both in up and down squark sectors.}}
    \label{fig:3f_2D}
\end{figure}
\begin{figure}
    \centering
    \includegraphics[width=0.55\linewidth]{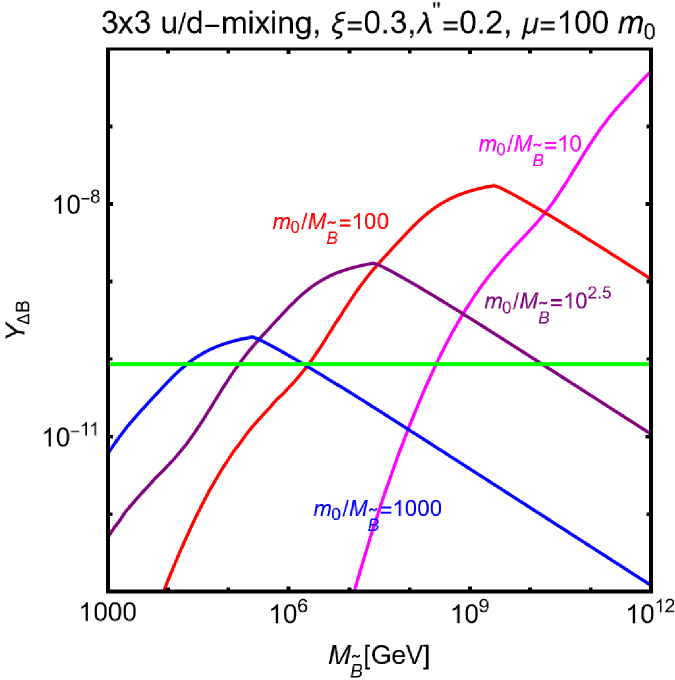}
    \caption{\footnotesize{Baryon abundance $Y_{\Delta B}$, in the scenario of three flavor mixing occurring both in the up and down right-handed squark sector, as function of $M_{\tilde{B}}$ for three values, namely $10^2$, $10^{2.5}$ and $10^3$ of the ratio $m_0/M_{\tilde{B}}$. The assignations of the other relevant parameters is shown on top of the panels.}}
    \label{fig:3f_1D}
\end{figure}

Figs. \ref{fig:3f_2D}-\ref{fig:3f_1D} show the outcome of our numerical analysis, conducted in analogous fashion as the two flavour case.
More specifically, fig.~\ref{fig:3f_2D} shows again the baryon abundance isocontours in the three marked bidimensional planes. 
Similar to the two flavour case we simplify our analysis by associating a single mass scale $m_0$ to the squarks mostly involved in the baryogenesis process. 
Here we choose $(m_1,m_2,m_3)=(m_0,2 m_0, 3 m_0)$. While the shape of the isocontours substantially coincide with the findings of the up two flavour case, 
we see that in this case there is no dependence on the scale of the left-handed squarks if they are heavier than $ m_0 $, as they are not necessary
for the generation of the baryon asymmetry. 
Another important difference is that, as visible from the first panel of the figure, considering three flavour mixing in the up and down squark sector 
allows to decrease the value of the mass scale of the superpartners compatible with the viable baryon asymmetry.

This result is further evidenced by fig.~\ref{fig:3f_1D} which shows that the correct value of the baryon abundance can be obtained for 
$M_{\tilde{B}}$ as low as $ \sim 10^4\,\mbox{GeV}$ for $m_0/M_{\tilde{B}}=10^3$.

\begin{figure}
    \centering
    \includegraphics[width=0.55\linewidth]{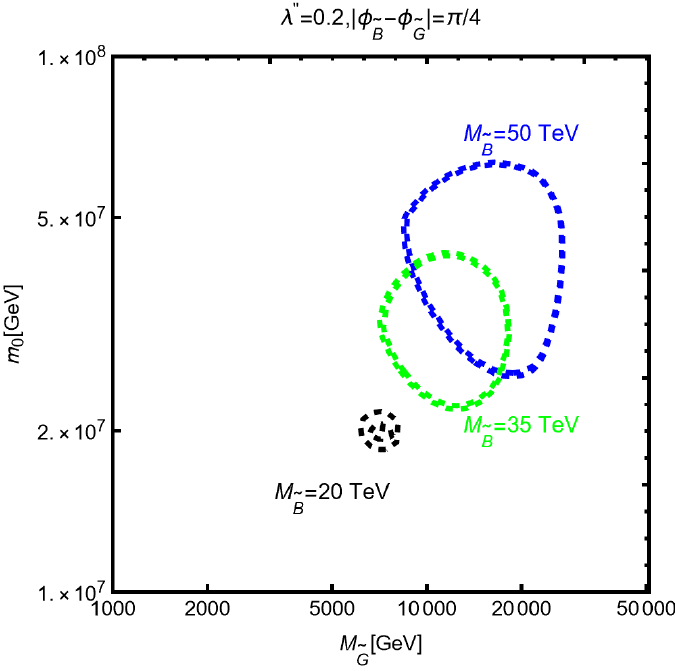}
    \caption{\footnotesize{Isocontours of the correct baryon abundance in the $(M_{\tilde{G}},m_0)$ bidimensional plane, for some fixed assignations of $M_{\tilde{B}}$, namely 20 TeV (black line), 35 TeV (green line) and 50 TeV (blue line).}}
    \label{fig:3f_gluino}
\end{figure}

It is interesting at this point to investigate whether the mass of the gluino, which we remark should be sensitively lighter than the 
Bino to ensure viable baryogenesis, can get to values within the reach of next run of LHC or, more probably, a next future higher energy collider. 
To answer this question we show in fig.~\ref{fig:3f_gluino} isocontours of the correct baryon abundance in the $(M_{\tilde{G}},m_0)$ bidimensional plane 
for fixed assignations of the mass of the Bino, namely 20, 35 and 50 TeV. The other parameters have been assigned to the values which maximize 
the baryon asymmetry (see discussion above). As can be seen we can achieve a mass of the gluino as low as 6-7 TeV, at the price of very specific 
assignations of the other model parameters. The most favored parameter space correspond nevertheless to mass of the gluino above 10 TeV. 
While these values are outside the reach of the LHC, masses of the gluino up to the order of 10 TeV could be probed by a 100 TeV 
collider \cite{Golling:2016gvc}. To our best knowledge there are no available studies which can be applied to the framework under consideration 
though. A definitive assessment on whether our scenario can be probed by a future collider requires further investigation.

\pagebreak

\section{Including DM relic density}

We have investigated, up to now, the viable parameter space for baryogenesis considering different scenarios of flavor mixing in the squark sector. We will now investigate whether it is possible to achieve, at the same time, the correct relic density for the gravitino DM candidate.

\begin{figure}
    \centering
    \subfloat{\includegraphics[width=0.5\linewidth]{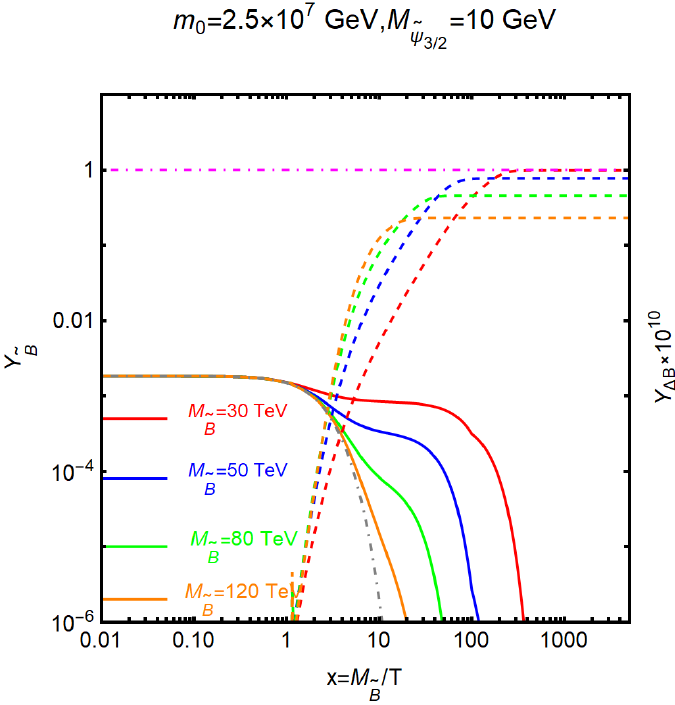}}
    \subfloat{\includegraphics[width=0.51\linewidth]{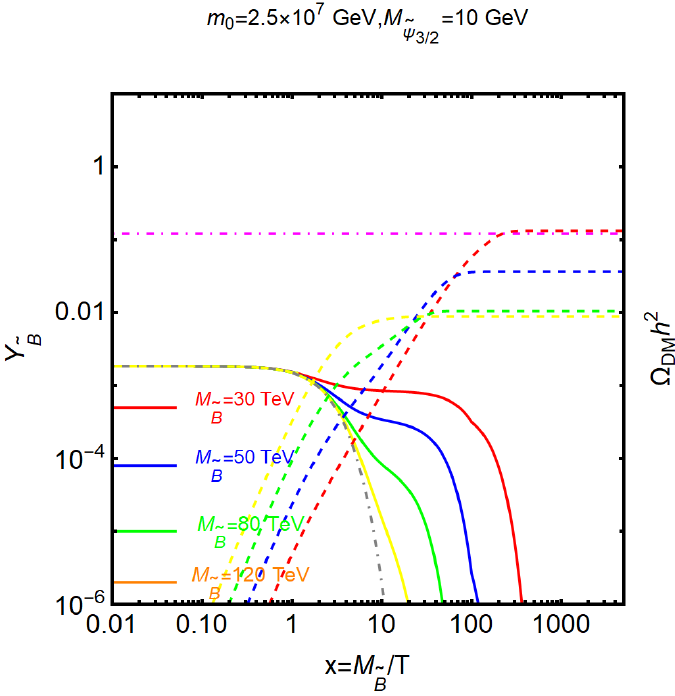}}\\
    \subfloat{\includegraphics[width=0.5\linewidth]{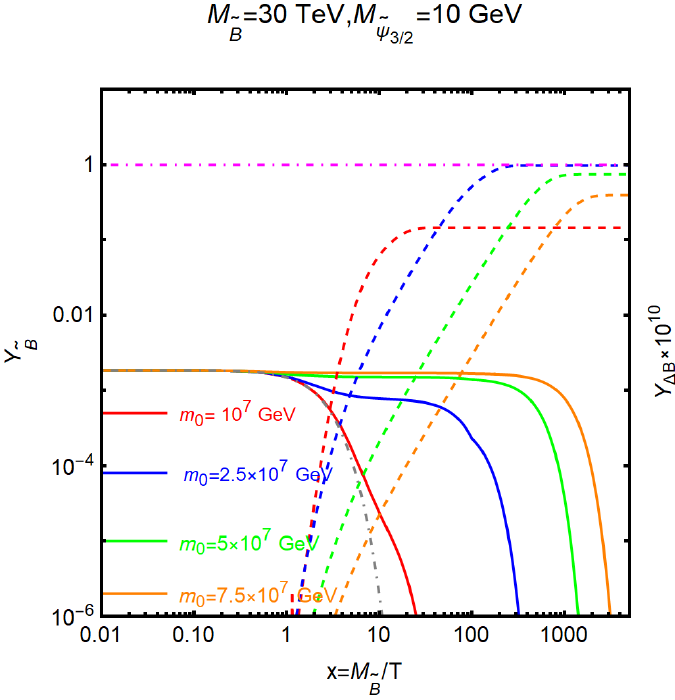}}
    \subfloat{\includegraphics[width=0.51\linewidth]{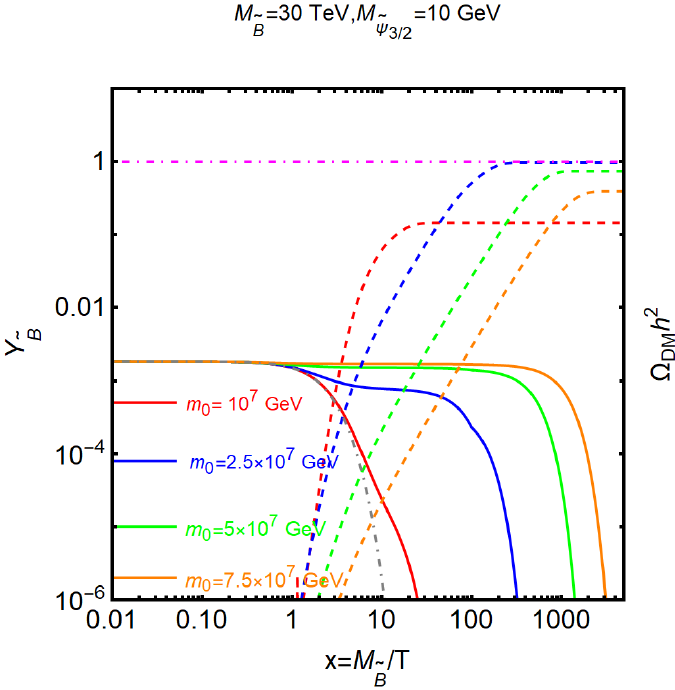}}
    \caption{\footnotesize{Illustrative examples of the solution of the Boltzmann equations including the evolution of the DM density. In the top panels the variation of the solution with $M_{\tilde{B}}$ is considered while in the bottom ones $m_0$ has been varied instead. The other relevant parameters have been fixed as shown on top of the panels. In all the plots the solid lines represent the yield of the Bino as function of $x=M_{\tilde{B}}/T$. The dashed lines represent $Y_{\Delta B}$ in the left plots and $\Omega_{DM}h^2$ in the right ones. The dot-dashed magenta lines represent the experimental expectations for the latter two observables.}}
    \label{fig:pDMbol}
\end{figure}

We begin our analysis by some illustrative examples of the solution of the system of Boltzmann's equations, including the DM. Fig.~\ref{fig:pDMbol} shows, in fact, the variation of the baryon asymmetry of the Universe (left column) and dark matter relic density (right column) with $x=\frac{M_{\tilde{B}}}{T}$ for some benchmark assignations of the model parameters. For simplicity, we have assumed that thermal scattering contributed to the DM relic density to a negligible extent. In each plot, the solid curves represent the yield $Y_{\tilde{B}}$ of the metastable bino while the dashed ones represent the baryon asymmetry (left panels), rescaled for convenience of illustration by a factor $10^{10}$, or the DM relic density (right panels) $\Omega_{\rm DM}h^2$.

In the first row the different curves differ for the assignation of $M_{\tilde{B}}$, ranging from 30 to 120 TeV, while the mass scale of the squarks has been kept 
fixed to $2 \times 10^7\,\mbox{GeV}$. In the bottom row, instead, a fixed assignation of $M_{\tilde{B}}$ has been considered, while four different values of 
$m_0$ has been considered. In all cases we have taken a value of 10 GeV for the DM mass while, for what concerns the other parameters, 
the customary assignations $\lambda=0.2$ and $M_{\tilde{G}}/M_{\tilde{B}}=0.3$.

\begin{figure}
    \centering
    \subfloat{\includegraphics[width=0.5\linewidth]{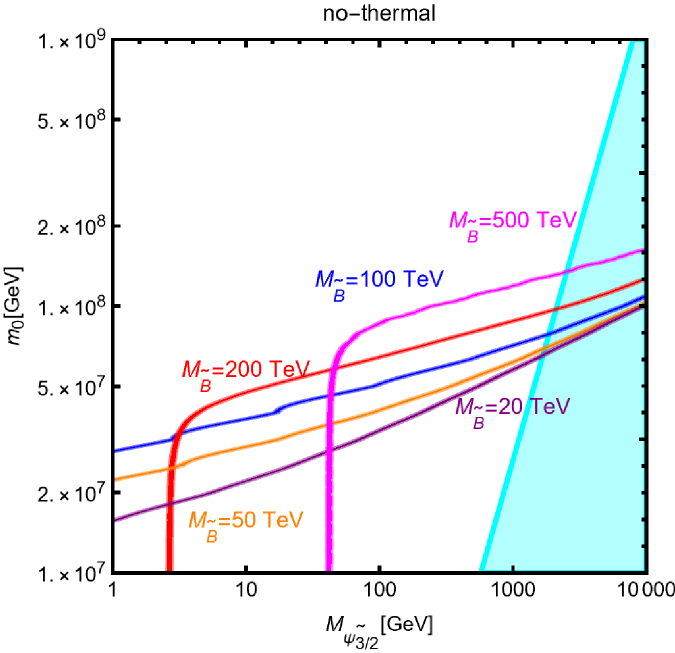}}
    \subfloat{\includegraphics[width=0.5\linewidth]{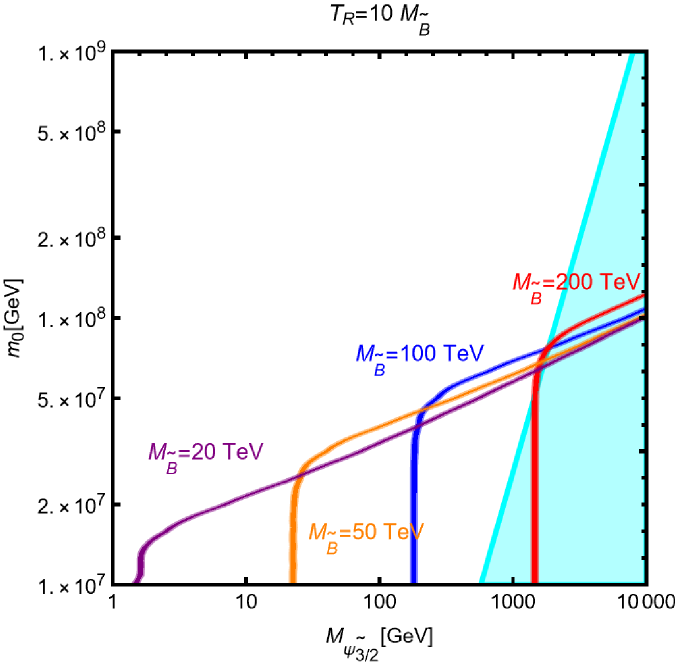}}
    \caption{\footnotesize{Isocontours of the DM relic density in the $(M_{\tilde{\Psi}_{3/2}},m_0)$ bidimensional plane for different assignations of $M_{\tilde{B}}$, indicated directly in the panels. The left panel corresponds to the hyphothesis case in which the contribution to the DM relic density from thermal scatterings is negligible.  The right column accounts, instead, for the inclusion of thermal scattering contribution setting $T_R=10 M_{\tilde{B}}$.}}
    \label{fig:pDMm32m0}
\end{figure}

After this general overview we focus on the parameter space compatible with the correct DM relic density. 

Fig.~\ref{fig:pDMm32m0} shows, indeed, isocontours of the correct DM relic density in the $(M_{\tilde{\Psi}_{3/2}},m_0)$ bidimensional plane for some fixed assignations (corresponding to the different colored curves) of $M_{\tilde{B}}$, ranging from 20 TeV to 500 TeV. The left panel of the figures consider the case in which the DM relic density is essentially determined, either by freeze-in or by the SuperWIMP mechanims, by the decays of the Bino. In the right panel the contribution of thermal scatterings, assuming $T_R=10 M_{\tilde{B}}$, is accounted for as well. In each panel the region marked in cyan is ruled out by the constraint from DM ID. The shape of the contours can be understood as follows. Starting for simplicity from the left panel, the vertical shapes in the contours correspond to the regime in which the DM relic density is mostly determined via freeze-in. In such a case, indeed, the DM relic density depends only on the Bino and the gravitino masses; independent from $m_0$, a fixed assignation of $M_{\tilde{B}}$ corresponds to a specific assignation of $M_{\tilde{\Psi}_{3/2}}$. By increasing the gravitino mass, at fixed $M_{\tilde{B}}$ the freeze-in contribution becomes suppressed. A suitable increase of $m_0$ would, at this point increase $\Omega_{\tilde{B}}^{\tau \rightarrow \infty}$ in order that the correct DM relic density can be achieved via the SuperWIMP mechanism. Moving to the right panel we see that the inclusion of thermal scatterings has a substantial impact on the parameter space requiring, for the same assignation of $(M_{\tilde{B}},m_0)$ a larger value of the DM mass.

\begin{figure}
    \centering
    \subfloat{\includegraphics[width=0.5\linewidth]{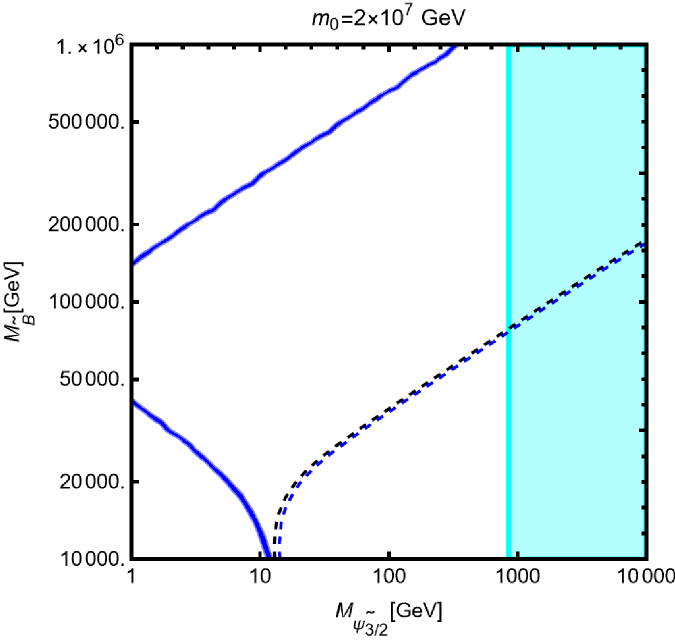}}
    \subfloat{\includegraphics[width=0.5\linewidth]{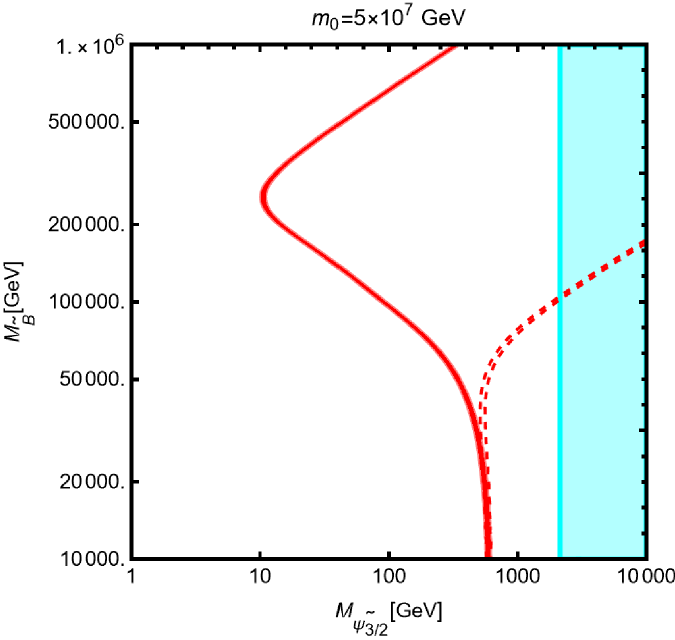}}\\
     \subfloat{\includegraphics[width=0.5\linewidth]{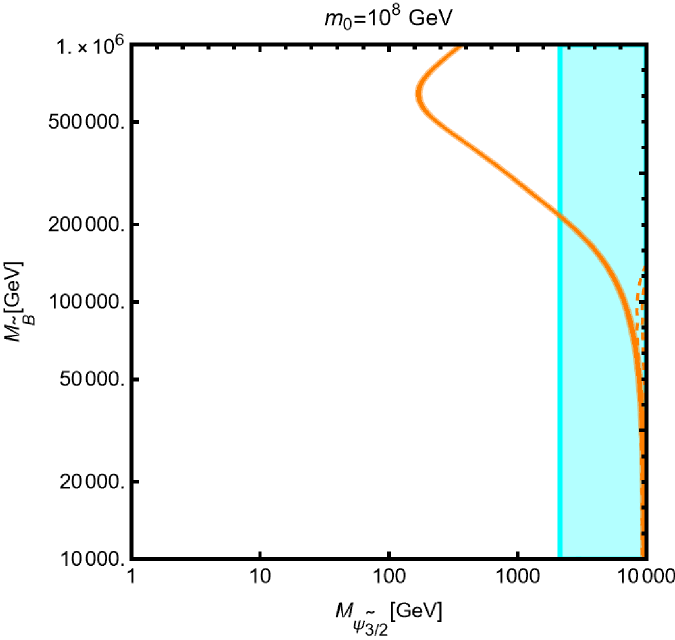}}
    \caption{\footnotesize{Isocontours of the DM relic density in the $(M_{\tilde{\Psi}_{3/2}},M_{\tilde{B}})$ bidimensional plane. The different panels refer to different assignations of $m_0$, namely $2 \times 10^7\,\mbox{GeV}$,$5 \times 10^7\,\mbox{GeV}$, $10^8\,\mbox{GeV}$. For each panel, the solid contour corresponds to the case in which thermal scatterings do not contribute significantly to the DM relic density, while the dashed contours correspond, instead, to the inclusion of contributions from thermal scatterings assuming $T_R=10 M_{\tilde{B}}$. The cyan regions represents, again, the expected exclusion from DM ID.}}
    \label{fig:pDMm32mB}
\end{figure}


Fig.~\ref{fig:pDMm32mB} illustrates, instead, the variation of the DM relic density in the $(M_{\tilde{\Psi}_{3/2}},M_{\tilde{B}})$ bidimensional plane. Again, we have considered multiple assignations, each one corresponding to a different panel, of the third relevant parameter, $m_0$. More precisely the values $m_0=2 \times 10^7, 5 \times 10^7, 10^8\,\mbox{GeV}$ have been considered. Each panels show contemporary the cases of presence and absence of contributions from thermal scattering to the DM relic density, identified, respectively, by dashed and solid lines. Similarly to the previous case, the high DM mass region, which we expect to be ruled out by Indirect Detection, has been marked in cyan. 
Let's investigate in more details the shape of the contours. Again, for simplicity, we start from the case in which thermal scatterings are not present. At low values of $M_{\tilde{B}}$, the DM relic density is almost independent on $M_{\tilde{B}}$. This corresponds to the case in which the DM relic density is mostly accounted by 
the SuperWIMP mechanism with Bino decoupling from the thermal bath while in the relativistic regime. From eq.~(\ref{superWimp-contribution-R})
we have indeed that:
\begin{equation}
    \Omega_{\rm DM} \simeq \frac{M_{\tilde{\Psi}_{3/2}}}{M_{\tilde{B}}}Br(\tilde{B}\rightarrow \tilde{\Psi}_{3/2}+\mbox{SM})\Omega_{\tilde{B}}^{\tau \rightarrow \infty}\propto \frac{1}{M_{\tilde{\Psi}_{3/2}}}m_0^4
\end{equation}
This occurs because in the relativistic case $\Omega_{\tilde{B}}^{\tau\rightarrow \infty} \propto M_{\tilde{B}}$, simplifying the $1/M_{\tilde{B}}$ factor in the relic density expression. In this regime the relic density has a very strong dependence on $m_0$; an order of magnitude variation of this parameter corresponds to DM masses ranging from 10 GeV to 1 TeV. By increasing the mass of the Bino the shape of the relic density isocontour changes substantially. The latter is due to the fact that 
the DM relic density is again dominated by SuperWIMP production but, this time, the Bino decouples in the non-relativistic regime. In such a case,
from eq.~(\ref{superWimp-contribution-NR}):
\begin{equation}
    \Omega_{\rm DM} \simeq \frac{M_{\tilde{\Psi}_{3/2}}}{M_{\tilde{B}}}Br(\tilde{B}\rightarrow \tilde{\Psi}_{3/2}+\mbox{SM})\Omega_{\tilde{B}}^{\tau \rightarrow \infty}\propto \frac{1}{M_{\tilde{\Psi}_{3/2}} M_{\tilde{B}}}m_0^6
\end{equation}
The stronger dependence on $m_0$ comes from the fact that in the non-relativistic regime:
\begin{equation}
    \Omega_{\tilde{B}}^{\tau \rightarrow \infty}\propto \frac{1}{\mu^2}\equiv \frac{1}{100 m_0^2}
\end{equation}
By further increasing the mass of the Bino, freeze-in becomes the dominant mechanism for the relic density. The shape of the curve is compatible with the $M_{\tilde{B}}^3/M_{\tilde{\Psi}_{3/2}}$ expected in this case. As already pointed, value of $m_0$ has a strong impact on the DM relic density. 

Even a slight increase in this value correspond to a substantial shift toward higher values of the DM mass. For $m_0 \geq 10^8\,\mbox{GeV}$ a substantial portion of the viable parameter space is expected to be excluded by ID. 
Let's now consider the case in which the DM relic density is also produced by thermal scatterings. As can be seen by the dashed contours the region at low $M_{\tilde{B}}$ dominated by relativistic SuperWIMP is still present with negligible impact from the additional DM production mechanism. As the value of $M_{\tilde{B}}$ increases, thermal production rapidly dominates over the other mechanisms. This implies, as already seen, the requirement of heavier values of the DM mass.


\begin{figure}
    \centering
 \subfloat{\includegraphics[width=0.32\linewidth]{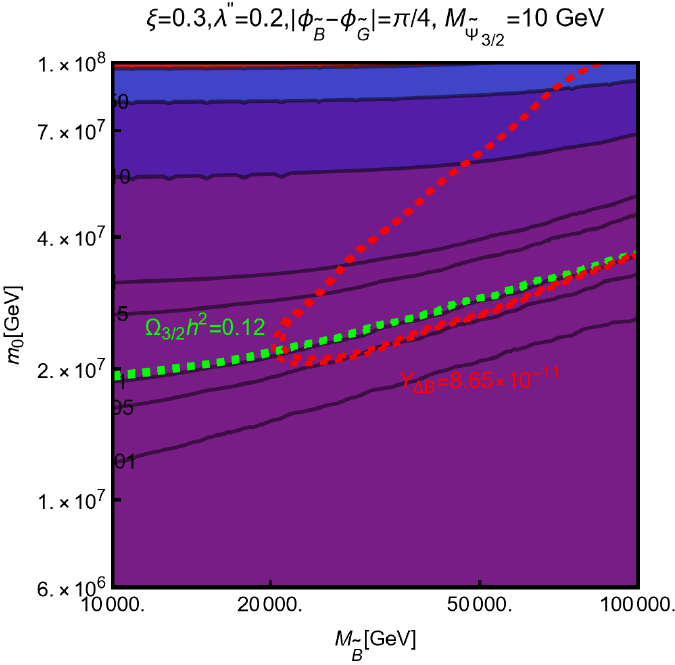}}
    \subfloat{\includegraphics[width=0.32\linewidth]{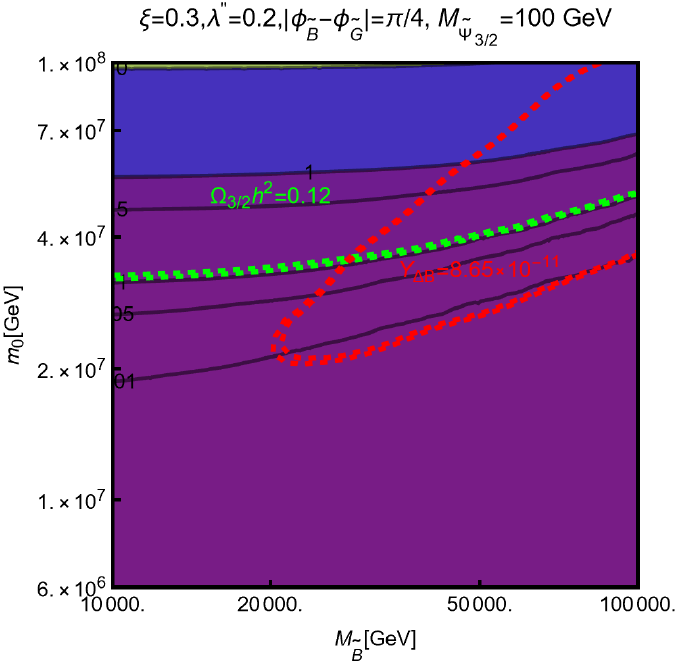}}
     \subfloat{\includegraphics[width=0.32\linewidth]{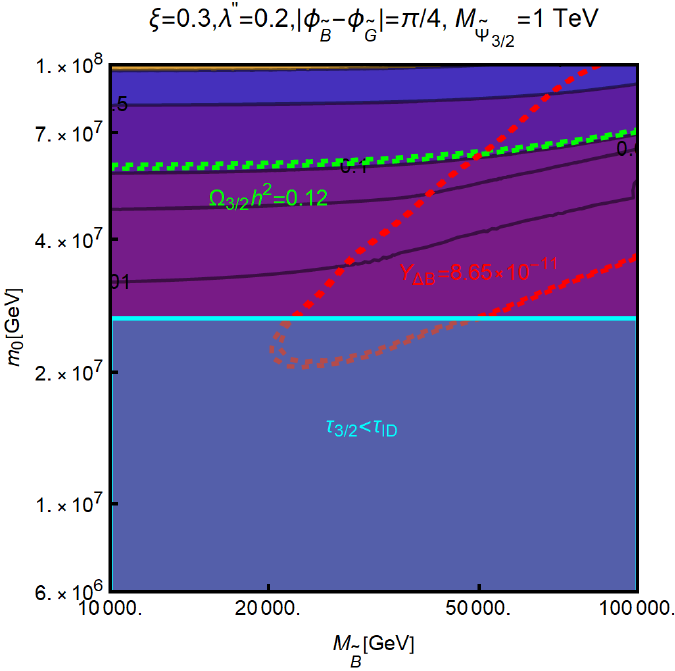}}\\
     \subfloat{\includegraphics[width=0.32\linewidth]{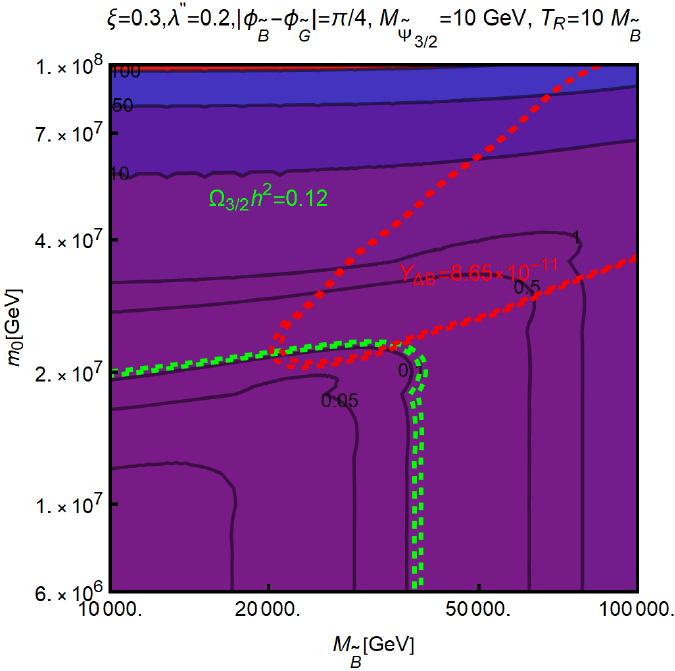}}
    \subfloat{\includegraphics[width=0.32\linewidth]{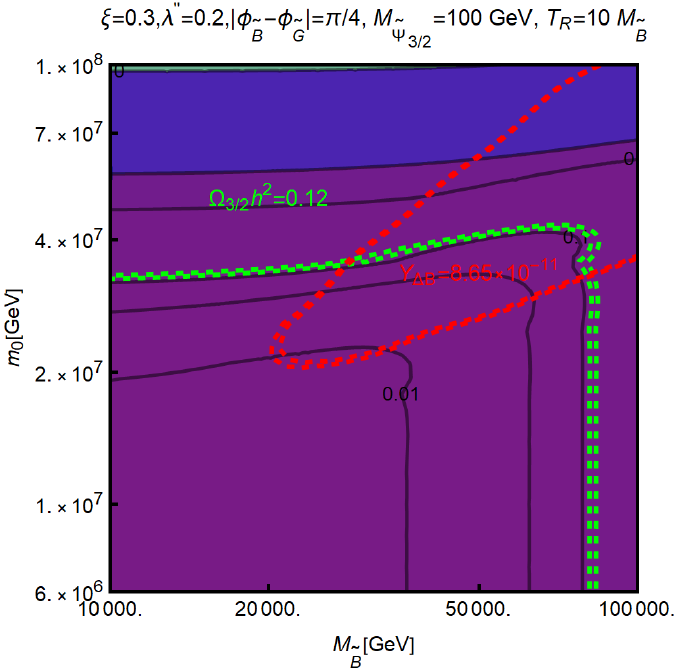}}
     \subfloat{\includegraphics[width=0.32\linewidth]{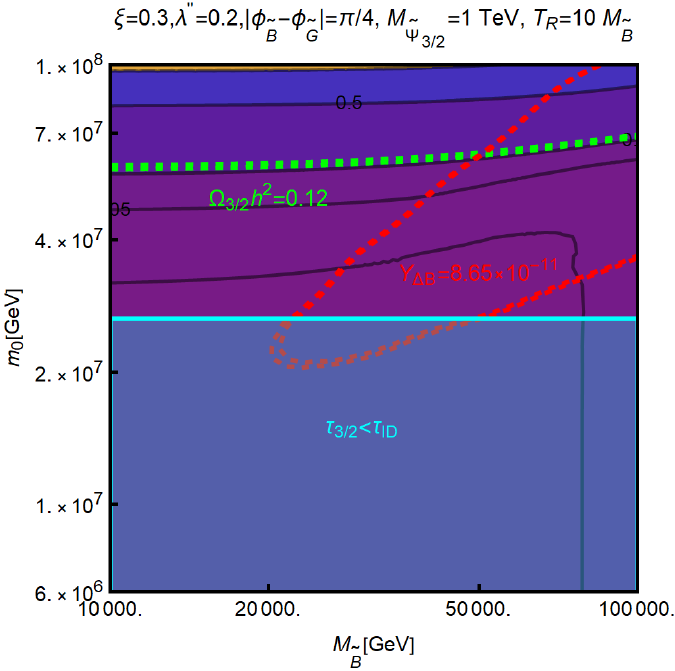}}
    \caption{\footnotesize{Isocontours of the DM relic density in the $(M_{\tilde{B}},m_0)$ bidimensional plane for three values, namely 10 GeV, 100 GeV and 1 TeV, of the DM mass. The value corresponding to experimental expectation has been, in each panel highlighted in green. For comparison the panels also show, in red, the isocontours corresponding to the value of the correct baryon asymmetry. Finally, the cyan region in the third panel correspond to a decay rate of the gravitino DM exceeding the reference value regarded as bound for ID.}}
    \label{fig:dmcontourplot2}
\end{figure}

We show, finally, in fig.~\ref{fig:dmcontourplot2} whether it is possible to contemporaneously achieve viable DM relic density and baryon abundance. The figure shows different panels in the $(M_{\tilde{B}},m_0)$ bidimensional plane. In each panel the isocontour corresponding to the viable baryon abundance is shown in red. The colored bands correspond to isocontours of the DM relic density, with the experimentally favored region being comprised between the dashed green contours. Again, we have considered, in two separate rows, the cases of $T_R=10 M_{\tilde{B}}$ and no thermal contributions to the gravitino relic density. The three columns correspond to three different values of the DM mass, namely 10 GeV, 100 GeV and 1 TeV. When appropriate, we have shown, in cyan, the region excluded by DM ID. For each parameter assignation considered in a given panel, the correct baryon and DM densities are achieved at the same time when there is an intersection between the red and the green contours.

Up to now we have considered the case that the Wino is extremely massive and hence not relevant for the production of the DM and of the baryon abundance. We will conclude our study by considering the presence, in the primordial plasma, of a Wino with mass heavier but not far from the mass of the Bino. 
Let's focus first on the DM relic density.

\begin{figure}
    \centering
    \includegraphics[width=0.6\linewidth]{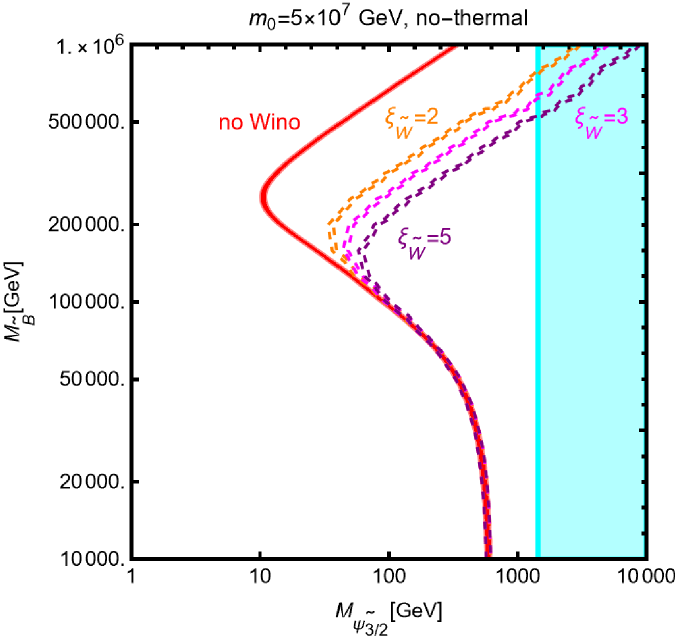}
    \caption{\footnotesize{Isocontours of the DM relic density in the $\left(M_{\tilde{\Psi}_{3/2}},M_{\tilde{B}}\right)$ bidimensional plane for different assignations of $\xi_{\Tilde{W}}$ reported directly in the plot. The solid red curve labelled "no Wino" correspond to the case in which no contribution to the relic density from the Wino is assumed. All the curves are drawn assuming no contributions from thermal scattering to the gravitino relic density.}}
    \label{fig:pDMWino}
\end{figure}

We have reconsidered, in fig.~\ref{fig:pDMWino}, the relic density contours in the $(M_{\tilde{\Psi}_{3/2}},m_0)$ bidimensional plane but including the presence of a Wino with different assignations, all of the greater than 1, of $\xi_{\tilde{W}}=M_{\tilde{W}}/M_{\tilde{B}}$. According to the previous discussion, the Wino influences the DM relic density mostly via freeze-in production. By looking at the contours shown in fig.~\ref{fig:pDMWino}, we easily notice that, by increasing the value of $\xi_{\tilde{W}}$ the contribution to the DM relic density from freeze-in becomes dominant with respect to the SuperWIMP contribution from non-relativistically decoupled Bino. 
For a given assignation of the DM mass, the correct DM relic density is achieved for lower values of $M_{\tilde{B}}$ with respect to the case in which the Wino is decoupled from the relevant phenomenology. The presence of the Wino does not influence the relic density in low $M_{\tilde{B}}$ range, where the SuperWIMP from relativistically decoupled Bino remains the main mechanism for the DM relic density.

 \section{Phenomenological consequences of the scenario}

Depending on the particular region of parameter space realised, different observable signals of the scenario could arise, i.e.
\begin{itemize}
    \item {\it Gravitino Dark Matter decay}: Since R-parity is not conserved, the gravitino as LSP is generally unstable and decays into three SM quarks 
    with a lifetime which can be estimated as:
    \begin{equation}
        \tau_{3/2}=\frac{4.6}{N_c}\times 10^{28}\,\mbox{s}{\left(\frac{\lambda}{0.2}\right)}^{-2}{\left(\frac{m_0}{10^{7.5}\,\mbox{GeV}}\right)}^4 {\left(\frac{M_{\tilde{\Psi}_{3/2}}}{1\,\mbox{TeV}}\right)}^{-7}
        \label{eq:Gamma3/2}
    \end{equation}
    where $N_c$ stands for the number of the kinematically accessible, for the given gravitino mass, decay channels.
    In order to ensure the cosmological stability of the DM such lifetime should largely exceed the lifetime of the Universe $\tau_U \sim 10^{17}\,\mbox{s}.$ 
   For the high values of the gravitino mass or smaller values of the squark masses, the gravitino could have a lifetime comparable to the present
   bounds around $10^{28}\,\mbox{s}$~\cite{Moreau:2001sr,Giesen:2015ufa,Hamaguchi:2015wga} and be detectable in Indirect Detection in the near future,
   especially in the antiproton and photon channels, if the gravitino is sufficiently heavy. Indeed the dependence on the gravitino mass in eq. (\ref{eq:Gamma3/2})
   is very strong and therefore just a small change in DM mass can give
   order of magnitudes change in its lifetime.

  \item {\it Colliders}: At colliders the most promising particle to observe is the Gluino, as it has the strongest interaction and it is the second lightest particle
  in our scenario. In the setup under scrutiny gluinos might be pair produced in proton collisions at LHC and then decay into quarks, via the RPV coupling \footnote{The decay of the gluino into a gluon and a gravitino would be possible as well, however the corresponding branching ratio would be very suppressed}, leading to multiple $(\geq 6$) jet signatures. However, for values of $\lambda$ and $m_0$ in the viable ballpark for baryogenesis, the lifetime of the gluino can be estimated as:
\begin{equation}
    \tau_{\tilde{G}}\approx 4 \times 10^{-10}\,\mbox{s}{\left(\frac{0.2}{\lambda}\right)}^2  {\left(\frac{m_0}{10^7\,\mbox{GeV}}\right)}^4 {\left(\frac{2\,\mbox{TeV}}{M_{\tilde{G}}}\right)}^5   
\end{equation}
corresponding to a large decay length, typical of the so-called displaced vertex signatures. The most recent searches \cite{CMS:2021tkn} provide a lower bound on the gluino mass of around 2.5 TeV. Fig.~\ref{fig:3f_gluino} shows that the correct baryon asymmetry is reached for values of the gluino mass above the current experimental reach.


If ever a hypothetical future collider would have a sufficiently large center-of-mass energy to produce as well the lightest neutralino, expected to be mostly Bino even after EW symmetry
breaking, due to the needed hierarchy in the neutralino sector $ \mu \gg M_{\tilde Wino} \gg M_{\tilde Bino} $ , it could probe the phase difference between the Bino and the Gluino as it would give rise to forward-backward asymmetries 
in the Bino R-parity conserving decay into gluino. Finally as $\lambda = 0.2 $ is not much larger than the QCD coupling, we expect that both the 
R-parity violating and R-parity conserving decays of the Bino could have comparable rates and be both observable.
So another signature of the model is the presence of different decays of the Bino with possible CP-asymmetry in the particle distributions, that
may be measurable in the future~\cite{Choi:1999cc,Kittel:2012jrm}.

\item {\it Neutron-antineutron oscillations:} 
The B-violating coupling responsible of the generation of the baryon asymmetry of the Universe generate as well neutron-antineutron oscillations (see e.g. \cite{Fridell:2021gag} for a recent study) 
as shown in Figure \ref{n-nbar} and the effective operator

\begin{figure}
\centering
\includegraphics[width=0.6\linewidth]{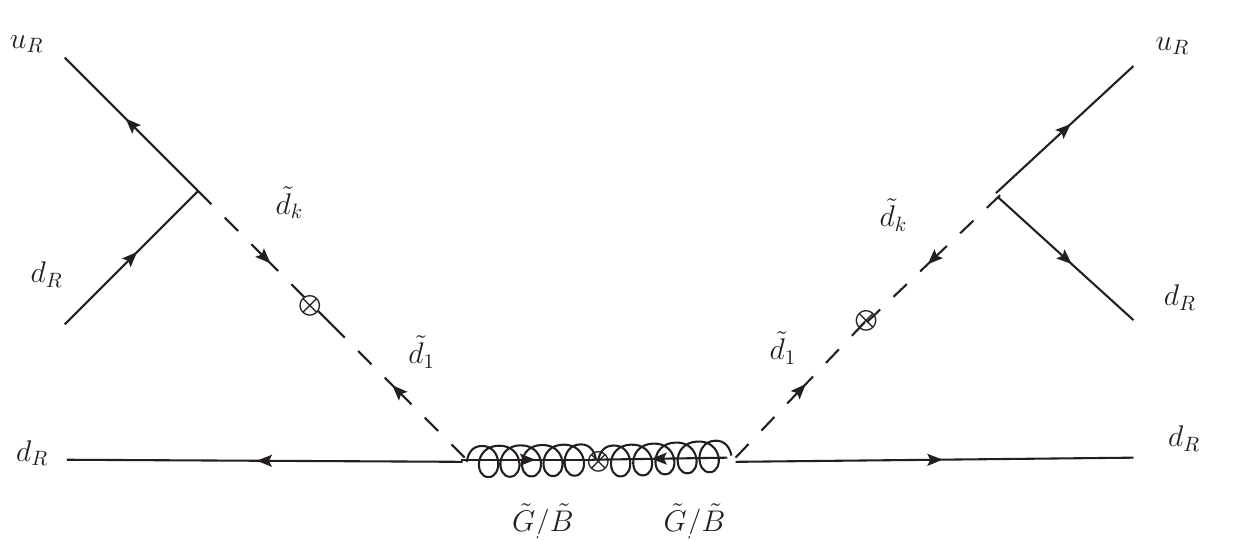}
\caption{One of the Zwirner diagrams representing the $n - \bar{n}$ oscillation for the present model. Similar diagrams are possible also with an
intermediate Wino instead.}      
\label{n-nbar}
\end{figure}

\begin{eqnarray}
W_{n\bar n}= \mathcal{C}_{n\bar{n}} 
\left( u_{R} d_{R} d_{R}\right)^{2} 
\end{eqnarray}   
where the coefficient $\mathcal{C}_{n\bar{n}}$ takes the following form,
\begin{eqnarray}
\mathcal{C}_{n\bar{n}} = \sum_{i, k} \frac{4}{3}
\frac{g^2_{i}}{M_i} \left| \frac{\lambda^{\prime \prime}_{11k} 
{\mathcal{V}}^{R}_{k1}}{\bar{m}^2_{0}} \right|^{2}\, ,
\end{eqnarray}
assuming universal squark masses. We see that  a non-trivial mixing among the down squarks is necessary, otherwise 
the R-parity breaking coupling vanishes.
Then the $n-\bar{n}$ oscillation time is given by
\begin{eqnarray}
t_{n\bar{n}} = \frac{1}{\mathcal{C}_{n\bar{n}} \langle \bar{n}| 
(u_{R} d_{R} d_{R})^{2}|n \rangle}\,
\approx  10^{12}\,\, {\rm s}\,\, 
\,\left( \frac{M_{\tilde{G}}}{3 \,\,{\rm TeV}} \right) \left(\frac{\bar{m}_0}{10^{7}\,\,{\rm GeV}} \right)^{4}
\left( \frac{0.2}{\lambda}  \right)^{2} \nonumber   \left( \frac{250\,\,{\rm MeV}}{\langle \bar{n}| 
(u_{R} d_{R} d_{R})^{2}|n \rangle} \right)\,.  
\end{eqnarray}
For $\langle \bar{n}|  (u_{R} d_{R} d_{R})^{2}|n \rangle$ we have adopted the value given in \cite{Csaki:2011ge}. 
Notice that it suffers an uncertainty of one order of magnitude though.  
The present bound on the $n-\bar{n}$ oscillation, given by SuperKamiokande \cite{Super-Kamiokande:2020bov}, is 
$t_{n\bar{n}} > 4.8 \times 10^{8}\,\mbox{s}$, so that an improvement of a few orders of magnitudes will be needed to
explore the viable region fully. Such improvements might be obtained by the DUNE experiment \cite{DUNE:2015lol} (expected limit $\tau_{n \bar n} \gtrsim 7 \times 10^8\,\mbox{s}$ and, especially, from the NNBAR experiment \cite{Addazi:2020nlz} which is expected to strengthen the experimental limit to $\tau_{n \bar n} \gtrsim 3 \times 10^9\,\mbox{s}$.
\end{itemize}

\section{Conclusions}

We have revisited baryogenesis via Bino decay in R-parity violating supersymmetry, including previously neglected contributions
to the CP asymmetry and exploring the effect of squark flavour mixing. 
The main result of the paper is that the up-squarks generically give the dominant contribution to the CP asymmetry and substantially
increase the baryon asymmetry that can be obtained in the scenario. On the other hand the qualitative features of the model
are not modified, as the additional CP violating phases in the squark mixing do not give additional CP sources, but they just
affect the size of the asymmetries. Indeed, in order to have a non-vanishing contribution to the asymmetry, a non-trivial phase
difference in the gaugino sector is needed and it generates the only imaginary term in the CP asymmetry parameter. 
For the two generation case, we give analytic expressions for the $ \epsilon $ in the Bino decay in terms of traces of 
the mixing matrices that are explicitly real and show that the effects of the phases and angles is only to change the
overall magnitude of the rates. We performed a full numerical study and obtained for every parameter point two possible
solutions for the baryon asymmetry, in the case of a sufficiently large $\epsilon $. One solution at lower Bino mass, but
still for quite large mass scale above 20 TeV, and one solution, driven by entropy dilution from the Bino decay, at even 
higher mass. In both cases a very strong hierarchy between the Bino and the squark masses is necessary for the 
out-of-equilibrium decay of the Bino and for suppressing washout processes. The gluino has to be lighter than the Bino, 
but not too light to avoid suppressing the CP violation.

In the same scenario we can obtain gravitino Dark Matter in substantial density from the SuperWIMP or the FIMP mechanism
and we can match the required DM energy density with a gravitino lighter than the gluino and sufficiently stable on
cosmological scale. In the Bino low mass region  we find parameters giving the correct baryon simultaneously and
Dark Matter densities and identify a promising window for supersymmetry not so far from the present bounds.
Of course, the parameter space does extend also to much heavier masses, but there it becomes more difficult to
arrange for the Dark Matter, as the gravitino becomes short-lived with the respect to the cosmological timescale.
Considering both the baryogenesis and Dark Matter production, we have therefore a constrained window of viable
parameter space with squark masses between $ 10^{7}- 10^8 $ GeV and gauginos much lighter at 5-100 TeV.

While such heavy Supersymmetry is beyond the present collider reach, it may be accessible to future observations
and it may be worth looking for, as it provides a simple unified solution to two cosmological puzzles at relatively low energy. 


\section{Acknowledgements}

This project has received funding from the European Union's Horizon 2020 research and innovation programme under the Marie 
Sklodowska -Curie grant agreement No 860881-HIDDeN.
This work used the Scientific Computer Cluster at GWDG, the joint data center of Max Planck Society for the 
Advancement of Science (MPG) and University of G\"{o}ttingen.

\appendix

\section{Annihilation rates of the Bino}

\noindent
We provide in the following the complete expressions of the scattering cross-sections and of the decay rates of the Bino/Gluino, including 
flavour mixing in the squark sector.

Since there are different particles in the initial and/or final states of the various annihilation processes, the thermally averaged cross-sections are given by the general expression~\cite{Edsjo:1997bg}:
\begin{align}
& \langle \sigma v \rangle \left(\chi_i \chi_j \rightarrow \chi_l \chi_k\right)=\frac{1}{8 m_i K_2 \left(\frac{m_i}{T}\right)m_j K_2 \left(\frac{m_j}{T}\right)}\int_{{\left(m_i+m_j\right)}^2}^{\infty} ds p_{ij} W_{ij} K_1\left(\frac{\sqrt{s}}{T}\right) \nonumber\\
& W_{ij}=\frac{p_{kl}}{64\pi^2 \sqrt{s}} \int d\Omega |M|^2 \nonumber\\
& p_{ij}=\frac{\sqrt{s-{\left(m_i-m_j\right)}^2}\sqrt{s-{\left(m_i+m_j\right)}^2}}{2\sqrt{s}}
\end{align}

\subsection{Single RPV annihilations of Bino and Gluino}

\noindent
This kind of processes contributes to the Bino relic density as well as to wash-out effects.

\begin{align}
&\langle \sigma v \rangle \left(\tilde{B}d_i \rightarrow \bar{u}_k \bar{d}_i\right) =\frac{3 M_{\tilde{B}}^2}{128\pi}\sum_{\alpha,\beta}\left\{\frac{1}{m_{\tilde{d}_\alpha}^2 m_{\tilde{d}_\beta}^2}\lambda_{klj}\lambda_{ksj}^{*}\left(|g_{\tilde{B},d}^{RR}|^2 \mathcal{V}_{R\alpha l}^D\mathcal{V}_{R\alpha i}^D \mathcal{V}_{R\beta i}^{D*}\mathcal{V}_{R\beta s}^{D*}+|g_{\tilde{B},d}^{LL}|^2 \mathcal{V}_{R\alpha l}^D\mathcal{V}_{L\alpha i}^D \mathcal{V}_{R\beta i}^{D*}\mathcal{V}_{L\beta s}^{D*}\right)S_{d,1}(x) \right.\nonumber\\
& \left. +\frac{1}{m_{\tilde{d}_\alpha}^2 m_{\tilde{d}_\beta}^2}\lambda_{kil}\lambda_{kis}^{*}\left(|g_{\tilde{B},d}^{RR}|^2 \mathcal{V}_{R\alpha l}^D\mathcal{V}_{R\alpha j}^D \mathcal{V}_{R\beta j}^{D*}\mathcal{V}_{R\beta s}^{D*}+|g_{\tilde{B},d}^{LL}|^2 \mathcal{V}_{R\alpha l}^D\mathcal{V}_{L\alpha j}^D \mathcal{V}_{R\beta j}^{D*}\mathcal{V}_{L\beta s}^{D*}\right)S_{d,2}(x) \right. \nonumber\\
& \left. +\frac{1}{m_{\tilde{u}_\alpha}^2 m_{\tilde{u}_\beta}^2}\lambda_{lij}\lambda_{sij}^{*}\left(|g_{\tilde{B},u}^{RR}|^2 \mathcal{V}_{R\alpha l}^U\mathcal{V}_{R\alpha k}^U \mathcal{V}_{R\beta k}^{U*}\mathcal{V}_{R\beta s}^{U*}+|g_{\tilde{B},u}^{LL}|^2 \mathcal{V}_{R\alpha l}^U\mathcal{V}_{L\alpha k}^U \mathcal{V}_{R\beta k}^{U*}\mathcal{V}_{L\beta s}^{U*}\right)S_{u}(x) \right. \nonumber\\
& \left. + \frac{1}{m_{\tilde{d}_\alpha}^2 m_{\tilde{d}_\beta}^2}\lambda_{klj}\lambda_{kis}^{*}|g_{\tilde{B},d}^{RR}|^2 \mathcal{V}_{R\alpha l}^D\mathcal{V}_{D\alpha i}^D \mathcal{V}_{R\beta j}^{D*}\mathcal{V}_{R\beta s}^{D*}S_{dd}(x) \right.\nonumber\\
& \left.  + \frac{1}{m_{\tilde{d}_\alpha}^2 m_{\tilde{u}_\beta}^2}\lambda_{klj}\lambda_{sij}^{*}Re\left[g_{\tilde{B},d}^{RR}g_{\tilde{B},u}^{RR}\right] \mathcal{V}_{R\alpha l}^D\mathcal{V}_{D\alpha i}^D \mathcal{V}_{R\beta k}^{U*}\mathcal{V}_{R\beta s}^{U*}S_{ud,1}(x) \right. \nonumber\\
& \left.  + \frac{1}{m_{\tilde{d}_\alpha}^2 m_{\tilde{u}_\beta}^2}\lambda_{kil}\lambda_{sij}^{*}Re\left[g_{\tilde{B},d}^{RR}g_{\tilde{B},u}^{RR}\right] \mathcal{V}_{R\alpha l}^D\mathcal{V}_{D\alpha j}^D \mathcal{V}_{R\beta k}^{U*}\mathcal{V}_{R\beta s}^{U*}S_{ud,2}(x) \right \}\nonumber\\
& S_{d,1}(x)=\frac{1}{8x^4 K_2(x)}\int_x^{\infty}dz z^2 (z^2-x^2)^2 K_1(z)\nonumber\\
& S_{d,2}(x)=\frac{1}{48 x^4 K_2(x)}\int_x^{\infty}dz (2 z^4-x^2 z^2 -x^4) (z^2-x^2) K_1(z)\nonumber\\
& S_u(x)=\frac{1}{48 x^4 K_2(x)}\int_x^{\infty}dz z^2 (z^2-x^2)^2 K_1(z)\nonumber\\
& S_{dd}(x)=\frac{1}{16 x^4 K_2(x)}\int_x^{\infty}dz z^2 (z^2-x^2)^2K_1(z)\nonumber\\
& S_{ud,1}(x)=\frac{1}{48 x^4 K_2(x)}\int_x^{\infty}dz z^2 (z^2-x^2)^2 K_1(z)\nonumber\\
& S_{ud,2}(x)=\frac{1}{48 x^4 K_2(x)}\int_x^{\infty}dz (z^2-x^2)^3 K_1(z)
\end{align}

\begin{align}
&\langle \sigma v \rangle \left(\tilde{B}u_k \rightarrow \bar{d}_i \bar{d}_j\right) =\frac{3 M_{\tilde{B}}^2}{128\pi}\sum_{\alpha,\beta}\left\{\frac{1}{m_{\tilde{u}_\alpha}^2 m_{\tilde{u}_\beta}^2}\lambda_{lij}\lambda_{sij}^{*}\left(|g_{\tilde{B},u}^{RR}|^2 \mathcal{V}_{R\alpha l}^U\mathcal{V}_{R\alpha k}^U \mathcal{V}_{R\beta k}^{U*}\mathcal{V}_{R\beta s}^{U*}+|g_{\tilde{B},u}^{LL}|^2 \mathcal{V}_{R\alpha l}^U\mathcal{V}_{L\alpha k}^U \mathcal{V}_{L\beta k}^{U*}\mathcal{V}_{R\beta s}^{U*}\right)T_{u}(x) \right.\nonumber\\
& \left. +\frac{1}{m_{\tilde{d}_\alpha}^2 m_{\tilde{d}_\beta}^2}\lambda_{klj}\lambda_{ksj}^{*}\left(|g_{\tilde{B},d}^{RR}|^2 \mathcal{V}_{R\alpha l}^D\mathcal{V}_{R\alpha i}^D \mathcal{V}_{R\beta i}^{D*}\mathcal{V}_{R\beta s}^{D*}+|g_{\tilde{B},d}^{LL}|^2 \mathcal{V}_{R\alpha l}^D\mathcal{V}_{L\alpha i}^D \mathcal{V}_{L\beta i}^{D*}\mathcal{V}_{R\beta s}^{D*}\right)T_{d,1}(x) \right. \nonumber\\
& \left. +\frac{1}{m_{\tilde{d}_\alpha}^2 m_{\tilde{d}_\beta}^2}\lambda_{kil}\lambda_{kis}^{*}\left(|g_{\tilde{B},d}^{RR}|^2 \mathcal{V}_{R\alpha l}^D\mathcal{V}_{R\alpha j}^D \mathcal{V}_{R\beta j}^{D*}\mathcal{V}_{R\beta s}^{D*}+|g_{\tilde{B},d}^{LL}|^2 \mathcal{V}_{R\alpha l}^D\mathcal{V}_{L\alpha j}^D \mathcal{V}_{L\beta j}^{D*}\mathcal{V}_{R\beta s}^{D*}\right)T_{d,2}(x) \right. \nonumber\\
& \left. + \frac{1}{m_{\tilde{u}_\alpha}^2 m_{\tilde{d}_\beta}^2}\lambda_{lij}\lambda_{ksj}^{*}Re\left[g_{\tilde{B},d}^{RR}g_{\tilde{B},u}^{RR}\right] \mathcal{V}_{R\alpha l}^U\mathcal{V}_{R\alpha k}^U \mathcal{V}_{R\beta i}^{D*}\mathcal{V}_{R\beta s}^{D*}T_{ud,1}(x) \right.\nonumber\\
& \left.  + \frac{1}{m_{\tilde{u}_\alpha}^2 m_{\tilde{d}_\beta}^2}\lambda_{lij}\lambda_{kis}^{*}Re\left[g_{\tilde{B},d}^{RR}g_{\tilde{B},u}^{RR}\right] \mathcal{V}_{R\alpha l}^U\mathcal{V}_{R\alpha k}^U \mathcal{V}_{R\beta i}^{D*}\mathcal{V}_{R\beta s}^{D*}T_{ud,1}(x) \right. \nonumber\\
& \left.  + \frac{1}{m_{\tilde{d}_\alpha}^2 m_{\tilde{d}_\beta}^2}\lambda_{klj}\lambda_{kis}^{*}|g_{\tilde{B},d}^{RR}|^2 \mathcal{V}_{R\alpha l}^D\mathcal{V}_{R\alpha i}^D \mathcal{V}_{R\beta j}^{D*}\mathcal{V}_{R\beta s}^{D*}T_{dd}(x) \right \}\nonumber\\
& T_{u}(x)=\frac{1}{8x^4 K_2(x)}\int_x^{\infty}dz z^2 (z^2-x^2)^2 K_1(z)\nonumber\\
& T_{d,1}(x)=\frac{1}{48 x^4 K_2(x)}\int_x^{\infty}dz (2 z^4-x^2 z^2 -x^4) (z^2-x^2) K_1(z)\nonumber\\
& T_{d,2}(x)=\frac{1}{48 x^4 K_2(x)}\int_x^{\infty}dz (2 z^4-x^2 z^2 -x^4) (z^2-x^2) K_1(z)\nonumber\\
& T_{ud,1}(x)=\frac{1}{16 x^4 K_2(x)}\int_x^{\infty}dz z^2 (z^2-x^2)^2K_1(z)\nonumber\\
& T_{ud,2}(x)=T_{ud,1}\nonumber\\
& T_{dd}(x)=\frac{1}{48 x^4 K_2(x)}\int_x^{\infty}dz (z^2-x^2)^3 K_1(z)
\end{align}

The rate of the analogous processes involving the gluino, relevant for the wash-out of the baryon asymmetry, are obtained by just replacing $g^{LL,RR}_{\tilde{B}}\rightarrow g^{LL,RR}_{\tilde{G}}$ and $x \rightarrow \frac{M_{\tilde{G}}}{M_{\tilde{B}}}x$.

\subsection{Bino-Gluino (RPC) coannihilation into SM states.}

\begin{align}
&\langle \sigma v \rangle \left(\tilde{B}\tilde{G} \rightarrow u \overline{u}+\tilde{B}\tilde{G} \rightarrow d \overline{d}\right) =\frac{M_{\tilde{B}}^4}{256 \pi M_{\tilde{G}}^2} \frac{1}{x^6 K_2(x) K_2\left(x \frac{m_{\tilde{G}}}{m_{\tilde{B}}}\right)} \int_{(x+y)}^\infty dz \sqrt{z^2-(x-y)^2}\sqrt{z^2-(x+y)^2}K_1(z) \nonumber\\ 
& \{\left[\left(2 z^4-(x^2+y^2) z^2 -(x^2-y^2)^2\right] \left(\mathcal{A}_{2,u}+\mathcal{A}_{2,d}\right)-\left[y^4+(z^2-x^2)^2-2 y^2 (x^2+z^2)\right] \left(\mathcal{A}_{3,u}+\mathcal{A}_{3,d}\right)\right. \nonumber\\
& \left. - 6 xyz^2 \left(\mathcal{A}_{4,u}+\mathcal{A}_{4,d}\right)\right \}\nonumber\\
& \mathcal{A}_{2,q}=\sum_{l} Re\left \{ |g_{\tilde{B}}^{\rm LL}|^2 |g_{\tilde{G}}^{\rm LL}|^2 |\frac{{\mathcal{V}}^{q\,*}_{Lli}{\mathcal{V}}^{q}_{Llj}}{m^2_{\tilde{q}_l}}|^2+|g_{\tilde{B}}^{\rm LL}|^2 |g_{\tilde{G}}^{\rm LL}|^2 |\frac{{\mathcal{V}}^{q\,*}_{Lli}{\mathcal{V}}^{q}_{Rlj}}{m^2_{\tilde{q}_l}}|^2+|g_{\tilde{B}}^{\rm LL}|^2 |g_{\tilde{G}}^{\rm RR}|^2 |\frac{{\mathcal{V}}^{q\,*}_{Rli}{\mathcal{V}}^{q}_{Llj}}{m^2_{\tilde{q}_l}}|^2+|g_{\tilde{B}}^{\rm RR}|^2 |g_{\tilde{G}}^{\rm RR}|^2 |\frac{{\mathcal{V}}^{q\,*}_{Rli}{\mathcal{V}}^{q}_{Rlj}}{m^2_{\tilde{q}_l}}|^2\right \}\nonumber\\
& \mathcal{A}_{3,q}=\sum_{l,p}\frac{1}{m^2_{\tilde{q}_l}}\frac{1}{m^2_{\tilde{q}_p}}  Re\left \{ \left(g^{\rm LL\,*}_{\tilde{B}}g^{\rm RR\,*}_{\tilde{B}}g^{\rm RR}_{\tilde{G}}g^{\rm LL}_{\tilde{G}}{\mathcal{V}}^{q\,*}_{\rm Lli}{\mathcal{V}}^{q}_{\rm Rpj}{\mathcal{V}}^{q\,*}_{\rm Rlj}{\mathcal{V}}^{q}_{\rm Lpi}+g^{\rm RR\,*}_{\tilde{B}}g^{\rm LL\,*}_{\tilde{B}}g^{\rm LL}_{\tilde{G}}g^{\rm RR}_{\tilde{G}}{\mathcal{V}}^{q\,*}_{\rm Rli}{\mathcal{V}}^{q}_{\rm Lpj}{\mathcal{V}}^{q\,*}_{\rm Llj}{\mathcal{V}}^{q}_{\rm Rpi}\right)\right \} \nonumber\\
& \mathcal{A}_{4,q}=\sum_{l,p}\frac{1}{m^2_{\tilde{q}_l}}\frac{1}{m^2_{\tilde{q}_p}}  Re\left \{ \left(g^{\rm LL\,*}_{\tilde{B}}g^{\rm LL\,*}_{\tilde{B}}g^{\rm LL}_{\tilde{G}}g^{\rm LL}_{\tilde{G}}{\mathcal{V}}^{q\,*}_{\rm Lli}{\mathcal{V}}^{q}_{\rm Lpj}{\mathcal{V}}^{q\,*}_{\rm Llj}{\mathcal{V}}^{q}_{\rm Lpi}+g^{\rm RR\,*}_{\tilde{B}}g^{\rm RR\,*}_{\tilde{B}}g^{\rm RR}_{\tilde{G}}g^{\rm RR}_{\tilde{G}}{\mathcal{V}}^{q\,*}_{\rm Rli}{\mathcal{V}}^{q}_{\rm Rpj}{\mathcal{V}}^{q\,*}_{\rm Rlj}{\mathcal{V}}^{q}_{\rm Rpi}\right)\right \},
\end{align} 
where $y = x \frac{M_{\tilde{G}}}{M_{\tilde{B}}}$,

\subsection{RPC single annihilation of the Bino into Gluino final state}

\begin{align}
& \langle \sigma v \rangle \left(\tilde{B}u \rightarrow \tilde{G} \overline{u}+\tilde{B}d \rightarrow \tilde{G} \overline{d}\right)=\frac{M_{\tilde{B}}^2}{1024\pi K_2(x) x^4}=\int_x^\infty dz \frac{z^2-y^2}{z^2}(z^2-x^2) K_1(z)\nonumber\\
&\left[\frac{(z^2-x^2)(z^2-y^2)\left(y^2 (2x^2+z^2)+z^2(8z^2+x^2)\right)}{z^4}\left(\mathcal{A}_{2,u}+\mathcal{A}_{2,d}\right)\right.\nonumber\\
& \left.+6 (x^2-z^2) (y^2-z^2) \left(\mathcal{A}_{5,u}+\mathcal{A}_{5,d}\right)-\frac{6xy(z^2-x^2)(z^2-y^2)}{z^2}\left(\mathcal{A}_{6,u}+\mathcal{A}_{6,d}\right) \right] \nonumber\\  
& \mathcal{A}_{5,q}=\sum_{l,p}\frac{1}{m^2_{\tilde{q}_l}}\frac{1}{m^2_{\tilde{q}_p}}  Re\left \{ \left(g^{\rm LL\,*}_{\tilde{B}}g^{\rm RR\,*}_{\tilde{B}}g^{\rm RR}_{\tilde{G}}g^{\rm LL}_{\tilde{G}}{\mathcal{V}}^{q\,*}_{\rm Llj}{\mathcal{V}}^{\,* q}_{\rm Rpi}{\mathcal{V}}^{q}_{\rm Rli}{\mathcal{V}}^{q}_{\rm Lpj}+g^{\rm RR}_{\tilde{B}}g^{\rm LL}_{\tilde{B}}g^{\rm LL}_{\tilde{B}}g^{\rm RR}_{\tilde{G}}{\mathcal{V}}^{q\,*}_{\rm Rlj}{\mathcal{V}}^{q\,*}_{\rm Lpi}{\mathcal{V}}^{q}_{\rm Lli}{\mathcal{V}}^{q}_{\rm Rpj}\right)\right \}\nonumber\\
& \mathcal{A}_{6,q}= \sum_{l,p}\frac{1}{m^2_{\tilde{q}_l}}\frac{1}{m^2_{\tilde{q}_p}}  Re\left \{ \left(g^{\rm LL\,*}_{\tilde{B}}g^{\rm LL\,*}_{\tilde{B}}g^{\rm LL}_{\tilde{G}}g^{\rm LL}_{\tilde{G}}{\mathcal{V}}^{q\,*}_{\rm Llj}{\mathcal{V}}^{q\,*}_{\rm Lpi}{\mathcal{V}}^{q}_{\rm Lli}{\mathcal{V}}^{q}_{\rm Lpj}+g^{\rm RR\,*}_{\tilde{B}}g^{\rm RR\,*}_{\tilde{B}}g^{\rm RR}_{\tilde{G}}g^{\rm RR}_{\tilde{G}}{\mathcal{V}}^{q\,*}_{\rm Rlj}{\mathcal{V}}^{q\,*}_{\rm Rpi}{\mathcal{V}}^{q}_{\rm Rli}{\mathcal{V}}^{q}_{\rm Rpj}\right)\right \},
\end{align}

\subsection{RPC pair annihilation of the Bino into SM states}

\begin{align}
& \langle \sigma v \rangle \left(\tilde{B}\tilde{B} \rightarrow q \overline{q}\right) =\frac{3 M_{\tilde{B}}^2}{32 \pi} \frac{1}{x^6 {\left[K_2(x)\right]}^2} \int_{2 x}^\infty dz z^3 (z^2-4 x^2)^{3/2}K_1(z)\nonumber\\ 
&\sum_l \left[ \left(|g^{LL}_{\tilde{B}}|^2 |g^{LL}_{\tilde{B}}|^2 |\frac{{\mathcal{V}}^{\,*q}_{Lli}{\mathcal{V}}^{\,*q}_{Llj}}{m_{\tilde{q}_l}^2}|^2+|g^{\rm RR}_{\tilde{B}}|^2 |g^{\rm RR}_{\tilde{B}}|^2 |\frac{{\mathcal{V}}^{\,*q}_{Rli}{\mathcal{V}}^{\,*q}_{Rlj}}{m_{\tilde{q}_l}^2}|^2\right)-|g^{\rm RR}_{\tilde{B}}|^2 g^{\rm LL}_{\tilde{B}}|^2 |\frac{{\mathcal{V}}^{\*q}_{Rli}{\mathcal{V}}^{\,*q}_{Llj}}{m_{\tilde{q}_l}^2}|^2\right].
\end{align}

\subsection{RPC pair annihilation of the Bino into Higgs final states}

The annihilation channel into two Higgs bosons can be computed through the conventional expression~\cite{Gondolo:1990dk}:
\begin{align}
& \left \langle \sigma_{HH} v \right \rangle = \frac{1}{8 m_{\tilde{B}}^4 T K_2^2(x)}{\int_{4 m^2_{\tilde{B}}}^{\infty} ds \sigma_{SS}(s) \left(s-4 M_{\tilde{B}}^2\right)\sqrt{s} K_1\left(\frac{\sqrt{s}}{T}\right)}
& \sigma_{HH}(s)=\frac{g_1^4}{32 \pi} \frac{s-4 M_{\tilde{B}}^2}{s \sqrt{1-4 \frac{M^2_{\tilde{B}}}{s}}} \frac{1}{\mu^2}
\end{align}
giving:
\begin{align}
& \left \langle \sigma_{HH} v \right \rangle =\frac{\pi \alpha_1^2}{8} \frac{1}{\mu^2} A(x) \nonumber
& A(x)=\frac{1}{x^4 K_2^2(x)} \int_{2x}^{\infty} dz z {\left(z^2-4x^2\right)}^{3/2}K_1(z)
\end{align}
where $x=M_{\tilde{B}}/T$ and we have performed the change of variables $\sqrt{s}=z T$.

\section{Tree-level decays of the Bino}

In the scenario under considerations the relevant decays of the Bino are three-body processes in three SM quarks (un up-type quark and two d-type quarks) or a gluino and a SM quark pair (the two body decay into DM is irrelevant for the generation of the baryon asymmetry). These processes are mediated by down and up type squarks. Their corresponding rates are given by:

\begin{align}
& \Gamma\left(\tilde{B}\rightarrow u_k d_i d_k+\tilde{B}\rightarrow \overline{u}_k \overline{d}_i \overline{d}_k\right)= \frac{1}{128 \pi^3} g_1^2 M_{\tilde{B}}^5\sum_{\alpha,\beta}\left\{\frac{1}{m_{\tilde{q}_\alpha}^4}|\lambda_{lij}|^2\left(Q_u^2|{\mathcal{V}}^U_{R\alpha i}{\mathcal{V}}^{U\,*}_{R\alpha l}|^2+(Q_u-T_3)^2 |{\mathcal{V}}^U_{L\alpha i}{\mathcal{V}}^{U\,*}_{R\alpha l}|^2\right)\right. \nonumber\\
&\left. \frac{1}{m_{\tilde{q}_\alpha}^4}|\lambda_{klj}|^2\left(Q_d^2|{\mathcal{V}}^D_{R\alpha i}{\mathcal{V}}^{D\,*}_{R\alpha l}|^2+(Q_d-T_3)^2 |{\mathcal{V}}^D_{L\alpha i}{\mathcal{V}}^{D\,*}_{R\alpha l}|^2\right)\right.\nonumber\\
& \left. +\frac{1}{m_{\tilde{q}_\beta}^4}|\lambda_{kil}|^2\left(Q_d^2|{\mathcal{V}}^D_{R\beta j}{\mathcal{V}}^{D\,*}_{R\beta l}|^2+(Q_d-T_3)^2 |{\mathcal{V}}^D_{L\beta j}{\mathcal{V}}^{D\,*}_{R\beta l}|^2\right)   \right. \nonumber \\
& \left. - \frac{1}{m_{\tilde{q}_\alpha}^2m_{\tilde{q}_\beta}^2}\lambda_{lij} \lambda_{kpj}^{*} Q_u Q_d\left({\mathcal{V}}^U_{R\alpha l}{\mathcal{V}}^{U\,*}_{R\alpha k}\right) \left({\mathcal{V}}^D_{R\beta p}{\mathcal{V}}^{D\,*}_{R\beta i}\right) \right.\nonumber\\
& \left. - \frac{1}{m_{\tilde{q}_\alpha}^2m_{\tilde{q}_\beta}^2}\lambda_{lij} \lambda_{kip}^{*} Q_u Q_d\left({\mathcal{V}}^U_{R\alpha l}{\mathcal{V}}^{U\,*}_{R\alpha k}\right) \left({\mathcal{V}}^D_{R\beta p}{\mathcal{V}}^{D\,*}_{R\beta j}\right) \right.\nonumber\\
& \left. - \frac{1}{m_{\tilde{q}_\alpha}^2m_{\tilde{q}_\beta}^2}\lambda_{kip} \lambda_{klj}^{*} Q_d^2\left({\mathcal{V}}^D_{R\alpha l}{\mathcal{V}}^{D\,*}_{R\alpha i}\right) \left({\mathcal{V}}^D_{R\beta p}{\mathcal{V}}^{D\,*}_{R\beta j}\right)\right] 
\end{align} 

and:
\begin{equation}
\Gamma\left(\tilde{B} \rightarrow \tilde{G} q \overline{q} \right)= \frac{M_{\tilde{B}}^5}{1024 \pi} \left[\left(\left(\mathcal{C}_{1,u}+\mathcal{C}_{1,d}\right)-1/2 \left(\mathcal{C}_{2,u}+\mathcal{C}_{2,d}\right)\right) f_2\left(\frac{M_{\tilde{G}}^2}{M_{\tilde{B}}^2}\right)+2 \frac{M_{\tilde{G}}}{M_{\tilde{B}}}\left(\mathcal{C}_{3,u}+\mathcal{C}_{3,d}\right)f_3\left(\frac{M_{\tilde{G}}^2}{M_{\tilde{B}}^2}\right)\right]
\end{equation}
where:
\begin{align}
& \mathcal{C}_{1,q}=\sum_{l} \left \{ |g_{\tilde{B}}^{\rm LL}|^2 |g_{\tilde{G}}^{\rm LL}|^2 |\frac{{\mathcal{V}}^{q\,*}_{Lli}{\mathcal{V}}^{q}_{Llj}}{m^2_{\tilde{q}_l}}|^2+|g_{\tilde{B}}^{\rm LL }|^2 |g_{\tilde{G}}^{\rm RR}|^2 |\frac{{\mathcal{V}}^{q\,*}_{Lli}{\mathcal{V}}^{q}_{Rlj}}{m^2_{\tilde{q}_l}}|^2+|g_{\tilde{B}}^{\rm RR}|^2 |g_{\tilde{G}}^{\rm LL}|^2 |\frac{{\mathcal{V}}^{q\,*}_{Rli}{\mathcal{V}}^{q}_{Llj}}{m^2_{\tilde{q}_l}}|^2+|g_{\tilde{B}}^{\rm RR}|^2 |g_{\tilde{G}}^{\rm RR}|^2 |\frac{{\mathcal{V}}^{q\,*}_{Rli}{\mathcal{V}}^{q}_{Rlj}}{m^2_{\tilde{q}_l}}|^2\right \}\nonumber\\
& \mathcal{C}_{2,q}=\sum_{l,p}\frac{1}{m^2_{\tilde{q}_l}}\frac{1}{m^2_{\tilde{q}_p}}  Re\left \{ \left(g^{\rm LL\,*}_{\tilde{B}}g^{\rm RR\,*}_{\tilde{B}}g^{\rm RR}_{\tilde{G}}g^{\rm LL}_{\tilde{G}}{\mathcal{V}}^{q\,*}_{\rm Llj}{\mathcal{V}}^{\,* q}_{\rm Rpi}{\mathcal{V}}^{q}_{\rm Rli}{\mathcal{V}}^{q}_{\rm Lpj}+g^{\rm RR\,*}_{\tilde{B}}g^{\rm LL\,*}_{\tilde{B}}g^{\rm LL}_{\tilde{G}}g^{\rm RR}_{\tilde{G}}{\mathcal{V}}^{q\,*}_{\rm Rlj}{\mathcal{V}}^{q\,*}_{\rm Lpi}{\mathcal{V}}^{q}_{\rm Lli}{\mathcal{V}}^{q}_{\rm Rpj}\right)\right \}\nonumber\\
& \mathcal{C}_{3,q}= \sum_{l,p}\frac{1}{m^2_{\tilde{q}_l}}\frac{1}{m^2_{\tilde{q}_p}}  Re\left \{ \left(g^{\rm LL\,*}_{\tilde{B}}g^{\rm LL\,*}_{\tilde{B}}g^{\rm LL}_{\tilde{G}}g^{\rm LL}_{\tilde{G}}{\mathcal{V}}^{q\,*}_{\rm Llj}{\mathcal{V}}^{q\,*}_{\rm Lpi}{\mathcal{V}}^{q}_{\rm Lli}{\mathcal{V}}^{q}_{\rm Lpj}+g^{\rm RR\,*}_{\tilde{B}}g^{\rm RR\,*}_{\tilde{B}}g^{\rm RR}_{\tilde{G}}g^{\rm RR}_{\tilde{G}}{\mathcal{V}}^{q\,*}_{\rm Rlj}{\mathcal{V}}^{q\,*}_{\rm Rpi}{\mathcal{V}}^{q}_{\rm Rli}{\mathcal{V}}^{q}_{\rm Rpj}\right)\right \}
\end{align}

\section{Asymmetry in the decay of the Bino}
\label{Appendix-delta-gamma}

We report below the analytical expressions of the different contributions to $\Delta \Gamma_{\rm dec}$ from the combination of the different diagram topologies shown in figs.\ref{n-nbar_d}-\ref{n-nbar_u}.
As discussed earlier in the case of heavy off-shell squarks,
the squark masses and mixings always appear in the combinations:

Define the combination of mixing matrix and the s-quark 
diagonal mass matrix as,
\begin{eqnarray}
{\cal M}^{D,U}_{R(L)R(L)} = {\cal V}^{{D,U}^{\dagger}}_{R(L)} m^{-2}_{\tilde{q}_{\alpha}}
{\cal V}^{D,U}_{R(L)}
\end{eqnarray}
and also defining $\lambda_{kij} = \lambda_{k} \epsilon_{ij}$ where
$\epsilon_{ij}$ is completely anti-symmetric matrix.
The above definitions will help us in understanding the explicit CP 
violation in $\Delta \Gamma$ terms which are superposition terms of 
tree level and loop level.





\begin{enumerate}
    \item T1L1: 
\begin{align}
& \Delta \Gamma_{\rm T1L1} = -\frac{1}{128 \pi^4}c_f \sum_{k} 
 Im \left[C_2 
|\lambda_{k}|^{2} \left(g^{RR\,*}_{\tilde{B}}g^{LL}_{\tilde{B}}g^{LL}_{\tilde{G}}g^{RR\,*}_{\tilde{G}} \Tr\left[{\cal M}^{D^{T}}_{RR} {\cal E}^{T} 
{\cal M}^{D}_{RL} {\cal M}^{D}_{RL} {\cal E}\right] \right. \right. \nonumber \\
& \left. \left. +g^{RR\,*}_{\tilde{B}}g^{RR}_{\tilde{B}}g^{RR}_{\tilde{G}}g^{RR\,*}_{\tilde{G}} \Re\left[ \Tr \left[{\cal M}^{D}_{RR} {\cal E} {\cal M}^{D^{T}}_{RR} {\cal E}^{T}
{\cal M}^{D}_{RR} \right] \right]  \right)\right] \frac{M_{\tilde{B}}^7}{120}f_1\left(\frac{M_{\tilde{G}}^2}{M_{\tilde{B}}^2}\right)
\end{align}

\item T2L1:

\begin{align}
& \Delta \Gamma_{T2L1}=-\frac{1}{128\pi^4}c_f \sum_{k} Im\left[
|\lambda_{k}|^{2} C_2 g^{RR}_{\tilde{B}} g^{RR\,*}_{\tilde{B}}g^{RR\,*}_{\tilde{G}}g^{RR}_{\tilde{G}}
\Re\left[ \Tr \left[{\cal M}^{D}_{RR} {\cal E} {\cal M}^{D^{T}}_{RR} {\cal E}^{T}
{\cal M}^{D}_{RR} \right]\right]\right]
 \frac{M_{\tilde{B}}^7}{480}f_1\left(\frac{M_{\tilde{G}}^2}{M_{\tilde{B}}^2}\right)
\end{align}

\item T1L3:

\begin{align}
& \Delta \Gamma_{\rm T1L3}=\frac{1}{128 \pi^4} c_f \sum_{k} Im\left[
|\lambda_{k}|^{2} C_2 \left(g^{LL\,*}_{\tilde{B}}g^{RR\,*}_{\tilde{B}}g^{LL}_{\tilde{G}}g^{RR}_{\tilde{G}}\Tr\left[{\cal M}^{D}_{RL} {\cal M}^{D^{\dagger}}_{RL} {\cal E} {\cal E}^{T}  {\cal M}^{D}_{RL} \right] \right. \right. \nonumber \\ 
& \left. \left. +g^{RR\,*}_{\tilde{B}}g^{LL\,*}_{\tilde{B}}g^{LL}_{\tilde{G}}g^{RR}_{\tilde{G}}\Tr\left[{\cal M}^{D}_{RR}  {\cal E} {\cal E}^{T}  {\cal M}^{D}_{RL} {\cal M}^{D^{\dagger}}_{RL} \right]\right)\right] \frac{m_{\tilde{B}}^7}{480}f_1\left(\frac{M_{\tilde{G}}^2}{M_{\tilde{B}}^2}\right) \nonumber \\
& + Im\left[|\lambda_{k}|^{2}C_2\left(g^{LL\,*}_{\tilde{B}}g^{LL\,*}_{\tilde{B}}g^{LL}_{\tilde{G}}g^{LL}_{\tilde{G}}\Tr\left[ {\cal E}^{T} {\cal M}^{D}_{RL} {\cal M}^{D^{T}}_{LL} {\cal M}^{D^{T}}_{RL} {\cal E}\right] \right. \right. \nonumber\\ 
& \left. \left. +g^{RR\,*}_{\tilde{B}}g^{RR\,*}_{\tilde{B}}g^{RR}_{\tilde{G}}g^{RR}_{\tilde{G}}\Re \left[{\cal M}^{D}_{RR} {\cal E} {\cal E}^{T} {\cal M}^{D}_{RR} {\cal M}^{D}_{RR} \right]\right)\right]  \frac{M_{\tilde{B}}^6 M_{\tilde{G}}}{192}f_2\left(\frac{M_{\tilde{G}}^2}{M_{\tilde{B}}^2}\right)
\end{align}

\item T2L3

\begin{align}
& \Delta \Gamma_{\rm T2L3}=-\frac{1}{128 \pi^4} c_f \sum_{k} Im\left[ |\lambda_{k}|^{2} C_2\left(
  g^{RR\,*}_{\tilde{B}}g^{LL\,*}_{\tilde{B}}g^{LL}_{\tilde{G}}g^{RR}_{\tilde{G}}\Tr \left[{\cal M}^{D}_{RR} {\cal E} {\cal M}^{D^{*}}_{RL} {\cal M}^{D^{T}}_{RL} {\cal E}\right]\right)\right]\frac{M_{\tilde{B}}^7}{960}f_1\left(\frac{M_{\tilde{G}}^2}{M_{\tilde{B}}^2}\right) \nonumber \\
& + Im\left[|\lambda_{k}|^{2} C_2\left(g^{RR\,*}_{\tilde{B}}g^{RR\,*}_{\tilde{B}}g^{RR}_{\tilde{G}}g^{RR}_{\tilde{G}} 
 \Re \left[ \Tr \left[  {\cal M}^{D}_{RR} {\cal E} {\cal M}^{D^{T}}_{RR} {\cal M}^{D^{T}}_{RR} {\cal E} \right]\right] \right)\right] \frac{M_{\tilde{B}}^6 M_{\tilde{G}}}{384}f_2\left(\frac{M_{\tilde{G}}^2}{M_{\tilde{B}}^2}\right)
\end{align}

\item T1L5:

\begin{align}
& \Delta \Gamma_{T1L5}=-\frac{1}{128\pi^4}c_f \sum_{lk}Im\left[C_2 g_{\tilde{B}}^{RR}(Q_d)g_{\tilde{B}}^{RR\,*}(Q_u) g^{RR}_{\tilde{G}}g^{RR\,*}_{\tilde{GG}} 
\Re \left[ \Tr \left[{\cal M}^{D}_{RR} {\cal E} {\cal M}^{D}_{RR} {\cal E}  \right]
 \left[ \left({\cal M}^{U}_{RR}\right)_{lk} \lambda_{k}^{*}\lambda_{l} \right] \right]
  \right]\nonumber\\
& \times \frac{M_{\tilde{B}}^7}{480}f_1 \left(\frac{M_{\tilde{G}}^2}{M_{\tilde{B}}^2}\right)     
\end{align}

\item T1L6:

\begin{align}
    & \Delta \Gamma_{T1L6}=-\frac{1}{128\pi^4}c_f \sum_{kl} Im \left[ C_2 g_{\tilde{B}}^{RR}(Q_d)g_{\tilde{B}}^{RR\,*}(Q_u)g_{\tilde{G}}^{RR}g_{\tilde{G}}^{RR\,*} \Re \left[ \Tr \left[{\cal M}^{D}_{RR} {\cal E} {\cal E}^{T} {\cal M}^{D}_{RR} \right]
 \left[ \left({\cal M}^{U}_{RR}\right)_{lk} \lambda_{k}^{*}\lambda_{l} \right] \right]    
       \right]\nonumber\\
    & \times \frac{M_{\tilde{B}}^7}{270} f_6\left(\frac{M_{\tilde{G}}^2}{M_{\tilde{B}}^2}\right)
\end{align}



\item T1L7:

\begin{align}
    & \Delta \Gamma_{T1L7}=-\frac{1}{128\pi^4}c_f \sum_{pk}Im \left[C_2 g_{\tilde{B}}^{RR\,*}(Q_d)g_{\tilde{B}}^{LL\,*}(Q_u)g_{\tilde{G}}^{LL}g_{\tilde{G}}^{RR} 
\Re \left[ \Tr \left[ {\cal M}^{D}_{RR} {\cal E} {\cal E}^{T} \right] 
 \left[ \lambda_{p}\lambda_{k}^{*} \left( {\cal M}^{U}_{RL}
{\cal M}^{U^{\dagger}}_{RL}\right)_{pk}  \right] \right]   
    \right]\nonumber\\
    & \times \frac{M_{\tilde{B}}^7}{432}f_4\left(\frac{M_{\tilde{G}}^2}{M_{\tilde{B}}^2}\right)\nonumber\\
    & +\frac{M_{\tilde{G}}}{M_{\tilde{B}}} Im \left[ C_2 g_{\tilde{B}}^{RR\,*}(Q_d)g_{\tilde{B}}^{RR\,*}(Q_u)g_{\tilde{G}}^{RR}g_{\tilde{G}}^{RR} \Re \left[ \Tr \left[ {\cal M}^{D}_{RR} {\cal E} {\cal E}^{T} \right]  \left[\lambda_{p}\lambda_{k}^{*} \left( {\cal M}^{U}_{RR} {\cal M}^{U}_{RR} \right)_{pk} \right] \right] \right] \nonumber\\
    & \times \frac{M_{\tilde{B}}^7}{16}f_5\left(\frac{M_{\tilde{G}}^2}{M_{\tilde{B}}^2}\right)
\end{align}

\item T2L7:

\begin{align}
    & \Delta \Gamma_{T2L7}=\frac{1}{128\pi^4}c_f \sum_{pk}Im \left[ C_2 \left(g_{\tilde{B}}^{RR\,*}(Q_d)g_{\tilde{B}}^{LL\,*}(Q_u)g_{\tilde{G}}^{LL}g_{\tilde{G}}^{RR} 
\Re \left[ \Tr \left[ {\cal M}^{D}_{RR} {\cal E} {\cal E} \right]
 \left[ \lambda_{p}\lambda_{k}^{*} \left( {\cal M}^{U}_{RL} {\cal M}^{U^{\dagger}}_{RL} \right)_{pk} \right] \right]    
    \right)\right]\nonumber\\
    & \times \frac{M_{\tilde{B}}^7}{432}f_4\left(\frac{M_{\tilde{G}}^2}{M_{\tilde{B}}^2}\right)\nonumber\\
    & +\frac{M_{\tilde{G}}}{M_{\tilde{B}}} Im\left[ C_2 g_{\tilde{B}}^{RR\,*}(Q_d)g_{\tilde{B}}^{RR\,*}(Q_u)g_{\tilde{G}}^{RR}g_{\tilde{G}}^{RR} \Re \left[{\cal M}^{D}_{RR} {\cal E} {\cal E} \right]  
     \left[\lambda_{p}\lambda_{k}^{*}  \left( {\cal M}^{U}_{RR} {\cal M}^{U}_{RR} \right)_{pk} \right]\right]  \frac{M_{\tilde{B}}^7}{16}f_5\left(\frac{M_{\tilde{G}}^2}{M_{\tilde{B}}^2}\right)
\end{align}

\item T1L8:

\begin{align}
    & \Delta \Gamma_{T1L8}=\frac{1}{128\pi^4}c_f \sum_{kp}Im\left[C_2  g_{\tilde{B}}^{RR\,*}(Q_d)g_{\tilde{B}}^{RR}(Q_d)g_{\tilde{G}}^{RR}g_{\tilde{G}}^{RR\,*} \Re\left[  \Tr \left[{\cal M}^{D}_{RR} 
    {\cal E} {\cal E}^{T} {\cal M}^{D}_{RR} \right] 
     \left[ \lambda_{k}^{*}\lambda_{p} {\cal M}^{U}_{RR\,\,pk} \right]\right] \right]\nonumber\\
    & \times \frac{M_{\tilde{B}}^7}{270}f_6 \left(\frac{M_{\tilde{G}}^2}{M_{\tilde{B}}^2}\right)
\end{align}

\item T1L9:
\begin{align}
    & \Delta \Gamma_{T1L9}=\frac{1}{128\pi^4}c_f \sum_{pk}Im \left[C_2  g_{\tilde{B}}^{RR\,*}(Q_d)g_{\tilde{B}}^{RR}(Q_d)g_{\tilde{G}}^{RR}g_{\tilde{G}}^{RR\,*}\Re \left[ \Tr \left[{\cal M}^{D}_{RR} 
    {\cal E} {\cal E}^{T} {\cal M}^{D}_{RR} \right] 
     \left[ \lambda_{k}^{*}\lambda_{p} {\cal M}^{U}_{RR\,\,pk} \right]\right] \right]\nonumber\\
    & \times \frac{M_{\tilde{B}}^7}{270}f_6 \left(\frac{M_{\tilde{G}}^2}{M_{\tilde{B}}^2}\right)
\end{align}

\item T3L1:

\begin{align}
    & \Delta \Gamma_{T3L1}=-\frac{1}{128\pi^4}c_f  \sum_{kn} Im \left[C_2 g_{\tilde{B}}^{RR}(Q_d)g_{\tilde{B}}^{RR\,*}(Q_u)g_{\tilde{G}}^{RR\,*}g_{\tilde{G}}^{RR} \Re\left[ \Tr
    \left[{\cal M}^{D}_{RR} {\cal E} {\cal M}^{D^{T}}_{RR} {\cal E}^{T} \right]  \left[ \lambda^{*}_{n}\lambda_{k} {\cal M}^{U}_{RR\,\,kn} \right] \right] \right]\nonumber\\
    & \times\frac{M_{\tilde{B}}^7}{480}f_1\left(\frac{M_{\tilde{G}}^2}{M_{\tilde{B}}^2}\right)
\end{align}

\item T3L2:

\begin{align}
    & \Delta \Gamma_{T3L2}=\frac{1}{128\pi^4}c_f  \sum_{nk} Im\left[C_2 g_{\tilde{B}}^{RR}(Q_d)g_{\tilde{B}}^{RR\,*}(Q_u)g_{\tilde{G}}^{RR\,*}g_{\tilde{G}}^{RR}
 \Re \left[ \Tr \left[ {\cal M}^{D}_{RR} {\cal E}^{T} {\cal M}^{D^{T}}_{RR} 
    {\cal E}^{T} \right] \left[\lambda^{*}_{n}\lambda_{k} {\cal M}^{U}_{kn} \right] \right] \right]\nonumber\\
    & \times\frac{M_{\tilde{B}}^7}{480}f_1\left(\frac{M_{\tilde{G}}^2}{M_{\tilde{B}}^2}\right)
\end{align}

\item T3L3:

\begin{align}
    & \Delta \Gamma_{T3L3}=\frac{1}{128\pi^4}c_f  \sum_{kn} Im \left[C_2  g_{\tilde{B}}^{RR}(Q_u)g_{\tilde{B}}^{LL\,*}(Q_d)g_{\tilde{G}}^{LL}g_{\tilde{G}}^{RR}
   \Re \left[ \Tr \left[{\cal M}^{D}_{RL} {\cal M}^{D^{\dagger}}_{RL} {\cal E}^{T}
    {\cal E}^{T} \right]  \left[\lambda^{*}_{n}\lambda_{k} {\cal M}^{U}_{kn} \right] \right]\right]\nonumber\\
    & \times\frac{M_{\tilde{B}}^7}{320}f_7\left(\frac{M_{\tilde{G}}^2}{M_{\tilde{B}}^2}\right)\nonumber\\
    & + Im\left[C_2 g_{\tilde{B}}^{RR\,*}(Q_u)g_{\tilde{B}}^{RR\,*}(Q_d)g_{\tilde{G}}^{RR}g_{\tilde{G}}^{RR}
 \Re \left[   \Tr \left[{\cal M}^{D}_{RR} {\cal M}^{D}_{RR} {\cal E}^{T} {\cal E}^{T}   \right]  \left[\lambda^{*}_{n}\lambda_{k} {\cal M}^{U}_{kn} \right] \right]\right]\nonumber\\
    & \times\frac{M_{\tilde{B}}^6 M_{\tilde{G}}}{320}f_8\left(\frac{M_{\tilde{G}}^2}{M_{\tilde{B}}^2}\right)
\end{align}

\item T3L4:

\begin{align}
    & \Delta \Gamma_{T3L4}=\frac{1}{128\pi^4}c_f  \sum_{kn} Im\left[C_2  g_{\tilde{B}}^{RR}(Q_u)g_{\tilde{B}}^{LL\,*}(Q_d)g_{\tilde{G}}^{LL}g_{\tilde{G}}^{RR}
    \Re \left[ \Tr\left[ {\cal M}^{D}_{RL} {\cal M}^{D^{\dagger}}_{RL}{\cal E} {\cal E}^{T} \right]  \left[ \lambda^{*}_{n}\lambda_{k} {\cal M}^{U}_{kn}\right] \right] \right]\nonumber\\
    & \times\frac{M_{\tilde{B}}^7}{320}f_7\left(\frac{M_{\tilde{G}}^2}{M_{\tilde{B}}^2}\right)\nonumber\\
    & + Im\left[C_2 g_{\tilde{B}}^{RR\,*}(Q_u)g_{\tilde{B}}^{RR\,*}(Q_d)g_{\tilde{G}}^{RR}g_{\tilde{G}}^{RR} \Re \left[ \Tr 
    \left[ {\cal M}^{D}_{RR} {\cal M}^{D}_{RR} {\cal E} {\cal E}^{T}   \right]
     \left[ \lambda^{*}_{n}\lambda_{k} {\cal M}^{U}_{kn} \right]\right] \right]\nonumber\\
    & \times\frac{M_{\tilde{B}}^6 M_{\tilde{G}}}{320}f_8\left(\frac{M_{\tilde{G}}^2}{M_{\tilde{B}}^2}\right)
\end{align}

\item T3L5:

\begin{align}
    & \Delta \Gamma_{T3L5}=\frac{1}{128\pi^4}c_f \sum_{ln}Im\left[C_2  \left(g_{\tilde{B}}^{LL\,*}(Q_u)g_{\tilde{B}}^{LL}(Q_u)g_{\tilde{G}}^{RR}g_{\tilde{G}}^{RR\,*}\Tr \left[{\cal E} {\cal M}^{D}_{RR} {\cal E} \right] 
     \left(\lambda_{n}^{*} \lambda_{l} \left( {\cal M}^{U}_{RL} {\cal M}^{U}_{RL} \right)_{ln}
      \right)\right. \right.\nonumber\\
    & \left. \left. +g_{\tilde{B}}^{RR\,*}(Q_u)g_{\tilde{B}}^{RR}(Q_u)g_{\tilde{G}}^{RR}g_{\tilde{G}}^{RR\,*}
    \Tr\left[ {\cal E} {\cal M}^{D}_{RR} {\cal E}\right] \Tr \left[ 
  \lambda_{n}^{*} \lambda_{l} \left({\cal M}^{U} {\cal M}^{U} \right)_{ln}  \right]\right) \right]\nonumber\\
  & \times\frac{M_{\tilde{B}}^7}{2560}f_9 \left(\frac{M_{\tilde{G}}^2}{M_{\tilde{B}}^2}\right)
\end{align}

\item T3L6:

\begin{align}
    & \Delta \Gamma_{T3L6}=-\frac{1}{128\pi^4}c_f \sum_{ln}Im\left[C_2  \left(g_{\tilde{B}}^{LL\,*}(Q_u)g_{\tilde{B}}^{LL}(Q_u)g_{\tilde{G}}^{RR}g_{\tilde{G}}^{RR\,*}\Tr \left[ {\cal E}^{T} {\cal M}^{D} {\cal E} \right] 
\left( \lambda_{n}^{*} \lambda_{l} \left( 
    {\cal M}^{U}_{RL} {\cal M}^{U}_{RL} \right)_{ln} \right)    
    \right. \right.\nonumber\\
    & \left. \left. +(g_{\tilde{B}}^{RR\,*}(Q_u)g_{\tilde{B}}^{RR}(Q_u)g_{\tilde{G}}^{RR}g_{\tilde{G}}^{RR\,*}\Tr \left[{\cal E}^{T} {\cal M}^{D}_{RR} {\cal E} \right] \Tr \left[\lambda_{n}^{*} \lambda_{l} \left({\cal M}^{U}_{RR} {\cal M}^{U}_{RR} \right)_{ln} \right]\right) \right]\nonumber\\
    & \times\frac{M_{\tilde{B}}^7}{2560}f_9 \left(\frac{M_{\tilde{G}}^2}{M_{\tilde{B}}^2}\right)
\end{align}

\item T3L7:

\begin{align}
    & \Delta \Gamma_{T3L7}=\frac{1}{128\pi^4}c_f \sum_{pn}\frac{1}{m_{\tilde{u}_\alpha}^2}\frac{1}{m_{\tilde{u}_\gamma}^2} Im\left[C_2 \lambda_{n}^{*}\lambda_{p} \left(g_{\tilde{B}}^{LL}(Q_u) g_{\tilde{B}}^{RR\,*}(Q_u) g_{\tilde{G}}^{LL}g_{\tilde{G}}^{RR\,*} \Tr\left[{\cal E}^{T} {\cal E} \right] 
\left( {\cal M}^{U}_{RR} {\cal M}^{U}_{RL} {\cal M}^{U^{\dagger}}_{RL}  \right)_{pn}    
     \right.\right.\nonumber\\
    &\left. \left. g_{\tilde{B}}^{RR}(Q_u) g_{\tilde{B}}^{LL\,*}(Q_u) g_{\tilde{G}}^{LL\,*}g_{\tilde{G}}^{RR} \Tr\left[{\cal E}^{T} {\cal E} \right] 
\left( {\cal M}^{U^{T}}_{RR} {\cal M}^{U}_{RL} {\cal M}^{U^{T}}_{RL}  \right)_{np}\right)\right]\times\frac{M_{\tilde{B}}^7}{480}f_1 \left(\frac{M_{\tilde{G}}^2}{M_{\tilde{B}}^2}\right)\nonumber\\
    & +Im\left[C_2 \left( \lambda_{n}^{*}\lambda_{p} g_{\tilde{B}}^{LL\,*}(Q_u)g_{\tilde{B}}^{LL\,*}(Q_u)g_{\tilde{G}}^{LL}g_{\tilde{G}}^{LL}
    \Tr\left[{\cal E}^{T} {\cal E} \right] 
\left( {\cal M}^{U}_{RL} {\cal M}^{U^{T}}_{LL} {\cal M}^{U^{T}}_{RL}  \right)_{np}
    \right.\right.\nonumber\\
    &\left. \left. +g_{\tilde{B}}^{RR\,*}(Q_u)g_{\tilde{B}}^{RR\,*}(Q_u)g_{\tilde{G}}^{RR}g_{\tilde{G}}^{RR}
\Tr\left[{\cal E}^{T} {\cal E}^{T} \right] 
 \left[ \lambda_{n}^{*}\lambda_{p} \left( {\cal M}^{U}_{RL} {\cal M}^{U^{T}}_{LL} {\cal M}^{U^{T}}_{RL}  \right)_{np}\right]    
    \right) \right]\times\frac{M_{\tilde{B}}^6 M_{\tilde{G}}}{192}f_2 \left(\frac{M_{\tilde{G}}^2}{M_{\tilde{B}}^2}\right)
\end{align}

\item T3L8:

\begin{align}
    & \Delta_{T3L8}=-\frac{1}{128\pi^4}c_f \sum_{pn}Im\left[C_2 g_{\tilde{B}}^{RR}(Q_d) g_{\tilde{B}}^{RR\,*}(Q_u)g_{\tilde{G}}^{RR\,*}g_{\tilde{G}}^{RR} \Re \left[ \Tr \left[  
 {\cal E}^{T} {\cal M}^{D}_{RR} {\cal E}^{T}   \right] 
 \left[ \lambda_{n}^{*}\lambda_{p} \left({\cal M}^{U^{T}}_{RR} {\cal M}^{U^{T}}_{RR} \right)_{np} \right] 
 \right] \right]\nonumber\\
    & \times\frac{M_{\tilde{B}}^7}{480}f_1 \left(\frac{M_{\tilde{G}}^2}{M_{\tilde{B}}^2}\right)
\end{align}

\item T3L9:

\begin{align}
    & \Delta \Gamma_{T3L9}=\frac{1}{128\pi^4}c_f \sum_{pn} Im\left[C_2 g^{RR}_{\tilde{B}}(Q_d) g^{RR\,*}_{\tilde{B}}(Q_u)g_{\tilde{G}}^{RR}g_{\tilde{G}}^{RR\,*}\Re \left[ \Tr \left[  
 {\cal E}^{T} {\cal M}^{D}_{RR} {\cal E}   \right] 
 \left[ \lambda_{n}^{*}\lambda_{p} \left({\cal M}^{U}_{RR} {\cal M}^{U}_{RR} \right)_{pn} \right] \right] \right] \nonumber\\
    & \times\frac{M_{\tilde{B}}^7}{480}f_1 \left(\frac{M_{\tilde{G}}^2}{M_{\tilde{B}}^2}\right)
\end{align}
\end{enumerate}

with $c_f=6$ being a color factor, $C_2=4/3$ a numerical factor associated to the color interaction of the gluino, while, finally, the functions $f_i$ are given by:
\begin{align}
    & f_1(x)=(1-x)^5 \nonumber\\
    & f_2(x)=1-8 x+8 x^3-x^4-12 x^2 \log (x) \nonumber\\
    & f_3(x)=1-6 x+3 x^2+2 x^3-6 x^2 \log(x) \nonumber\\
    & f_4(x)=(1-x)^3 \left(33+17 x-2 x^2\right)\nonumber\\
    & f_5(x)=(1-x)\left(1-x^2+2 x \log x\right)\nonumber\\
    & f_6(x)=(1-x)^3 \left(16-7 x+x^2\right)\nonumber\\
    & f_7(x)=\frac{1}{8}(1-175 x+100 x^2+80 x^3-5 x^4 - x^5 - 60 x (1 + 3 x)\log x)\nonumber\\
    & f_8(x)= \frac{1}{8}(13+75 x-60 x^2-25 x^3-3 x^4+60 x (1 + x) \log x)\nonumber\\
    & f_9(x)=(1-x)^4 \left(1+\frac{3}{2}x\right)\nonumber\\
    & f_{10}(x)=(1-x)^3 (2-31 x^2+49 x^3)
\end{align}

and are defined such that ({\bf $f_i\rightarrow 1$ for $x\rightarrow 0$}) $\rightarrow$  ({\bf $f_i\rightarrow 0$ for $x\rightarrow 1$}).


\bibliography{biblio}
\end{document}